\RequirePackage{fix-cm} %

\documentclass[11pt]{article}

\usepackage[T1]{fontenc}
\usepackage[british]{babel}
\usepackage{csquotes}
\usepackage{amsmath,amssymb}
\usepackage{dsfont} %
\usepackage{graphicx}
\usepackage{xcolor}
\usepackage{tikz}
\usetikzlibrary{arrows.meta,decorations.pathreplacing}
\usepackage{pgfplots} %
\def\figtokensloaded{}
\usetikzlibrary{arrows.meta,calc,backgrounds,decorations.pathreplacing}
\colorlet{figAccent}{blue!55!black}          %
\colorlet{figVouch}{red!75!orange!85!black}  %
\definecolor{figEve}{HTML}{7A2E8E}           %
\colorlet{figInk}{black!85}                  %
\colorlet{figMuted}{black!62}                %
\colorlet{figRule}{black!22}                 %
\colorlet{figArrow}{black!55}                %
\colorlet{figHead}{black!65}                 %
\colorlet{figPanel}{black!3}                 %
\colorlet{figAccentSoft}{figAccent!4}        %
\colorlet{figAccentTint}{figAccent!12}       %
\colorlet{figVouchSoft}{figVouch!8}
\colorlet{figUser}{teal!75!black}            %
\colorlet{figUserSoft}{figUser!7}
\colorlet{figSeries1}{figAccent}             %
\definecolor{figSeries2}{HTML}{D55E00}       %
\definecolor{figSeries3}{HTML}{56A8DC}       %
\definecolor{figSeries4}{HTML}{1A1A1A}       %
\colorlet{figReference}{black!38}            %
\colorlet{figLaneAlice}{figAccent}
\definecolor{figLaneBob}{HTML}{0E7C86}
\colorlet{figLanePublic}{black!60}
\colorlet{figLaneEve}{figEve}
\definecolor{figLaneSource}{HTML}{B85C00}
\def\figfamily{\fontfamily{FiraSans-TLF}}
\def\figmain{\figfamily\fontsize{7.5}{9.2}\selectfont}
\def\figsmall{\figfamily\fontsize{6.25}{7.6}\selectfont}
\let\figplot\figmain

\def\figradius{3.4pt}%
\tikzset{
  fig hair/.style={line width=0.4pt},
  fig line/.style={line width=0.6pt},
  fig flow/.style={line width=0.9pt, figArrow, -{Stealth[length=5pt]}},
  fig use/.style={line width=0.6pt, figArrow, -{Stealth[length=4pt]}},
  fig box/.style={draw=figInk!70, fig line, fill=white, rounded corners=\figradius},
  fig module/.style={draw=figAccent, fig line, fill=white, rounded corners=\figradius},
  fig tag/.style={font=\sffamily\figsmall\bfseries, inner sep=0pt, text=figMuted},
  fig chip/.style={fill=figAccent!9, text=figInk, rounded corners=1.5pt,
    inner xsep=2.2pt, inner ysep=1.2pt},
}
\newcommand{\figtickexp}[1]{\pgfmathtruncatemacro\figexp{round(#1/ln(10))}%
  \ifnum\figexp<0 \textendash\the\numexpr-\figexp\relax\else\figexp\fi}
\pgfplotsset{
  fig numbers/.style={
    xticklabel={\pgfmathprintnumber[assume math mode=true]{\tick}},
    yticklabel={\pgfmathprintnumber[assume math mode=true]{\tick}}},
  fig log y/.style={yticklabel={10\textsuperscript{\figtickexp{\tick}}}},
  fig log x/.style={xticklabel={10\textsuperscript{\figtickexp{\tick}}}},
  fig axis/.style={fig numbers, axis line style={figRule}, tick style={figRule},
    grid style={figRule!60, line width=0.3pt}, major grid style={figRule!70},
    tick label style={font=\sffamily\figsmall, text=figMuted},
    label style={font=\sffamily\figmain},
    legend style={font=\sffamily\figmain, draw=none, fill=none}},
}
\colorlet{cqAccent}{figAccent}\colorlet{cqData}{figAccent}\colorlet{cqOptical}{figAccent}
\colorlet{cqPositive}{figAccent}\colorlet{cqNegative}{figMuted}
\colorlet{cqInk}{figInk}\colorlet{cqDetector}{figInk}
\colorlet{cqMuted}{figMuted}\colorlet{cqRule}{figRule}\colorlet{cqCellRule}{figInk!50}
\colorlet{cqSeries1}{figSeries1}\colorlet{cqSeries2}{figSeries2}
\colorlet{cqSeries3}{figSeries3}\colorlet{cqSeries4}{figSeries4}
\colorlet{cqReference}{figReference}
\colorlet{cqLaneAlice}{figLaneAlice}\colorlet{cqLaneBob}{figLaneBob}
\colorlet{cqLanePublic}{figLanePublic}\colorlet{cqLaneEve}{figLaneEve}
\colorlet{cqLaneSource}{figLaneSource}
\usetikzlibrary{arrows.meta,calc}
\pgfplotsset{compat=1.18}
\ifdefined\figtokensloaded\else
\colorlet{cqAccent}{blue!55!black}
\colorlet{cqData}{cqAccent}
\colorlet{cqOptical}{cqAccent}
\colorlet{cqPositive}{cqAccent}
\colorlet{cqSeries1}{cqAccent}
\definecolor{cqSeries2}{HTML}{D55E00}
\definecolor{cqSeries3}{HTML}{56A8DC}
\definecolor{cqSeries4}{HTML}{1A1A1A}
\colorlet{cqReference}{black!38}
\colorlet{cqInk}{black!85}
\colorlet{cqDetector}{cqInk}
\colorlet{cqMuted}{black!62}
\colorlet{cqNegative}{cqMuted}
\colorlet{cqRule}{black!22}
\colorlet{cqCellRule}{black!42}
\colorlet{cqLaneAlice}{cqAccent}
\definecolor{cqLaneBob}{HTML}{0E7C86}
\colorlet{cqLanePublic}{black!60}
\definecolor{cqLaneEve}{HTML}{7A2E8E}
\definecolor{cqLaneSource}{HTML}{B85C00}
\def\figfamily{\fontfamily{FiraSans-TLF}}
\def\figmain{\figfamily\fontsize{7.5}{9.2}\selectfont}
\def\figsmall{\figfamily\fontsize{6.25}{7.6}\selectfont}
\let\figplot\figmain

\def\figradius{3.4pt}
\tikzset{fig hair/.style={line width=0.4pt}, fig line/.style={line width=0.6pt},
  fig flow/.style={line width=0.9pt, black!55, -{Stealth[length=5pt]}},
  fig use/.style={line width=0.6pt, black!55, -{Stealth[length=4pt]}},
  fig chip/.style={fill=cqAccent!9, text=cqInk, rounded corners=1.5pt,
    inner xsep=2.2pt, inner ysep=1.2pt}}
\newcommand{\figtickexp}[1]{\pgfmathtruncatemacro\figexp{round(#1/ln(10))}%
  \ifnum\figexp<0 \textendash\the\numexpr-\figexp\relax\else\figexp\fi}
\pgfplotsset{
  fig numbers/.style={
    xticklabel={\pgfmathprintnumber[assume math mode=true]{\tick}},
    yticklabel={\pgfmathprintnumber[assume math mode=true]{\tick}}},
  fig log y/.style={yticklabel={10\textsuperscript{\figtickexp{\tick}}}},
  fig log x/.style={xticklabel={10\textsuperscript{\figtickexp{\tick}}}},
  fig axis/.style={fig numbers, axis line style={cqRule}, tick style={cqRule},
    grid style={cqRule!60, line width=0.3pt}, major grid style={cqRule!70},
    tick label style={font=\sffamily\figsmall, text=cqMuted},
    label style={font=\sffamily\figmain},
    legend style={font=\sffamily\figmain, draw=none, fill=none}},
}
\fi
\usepackage{enumitem}
\usepackage{array,booktabs,longtable} %
\usepackage{comment}
\usepackage{fontawesome5} %
\usepackage[skins,breakable]{tcolorbox} %
\usepackage{dirtree} %

\colorlet{trackuser}{teal!75!black}
\colorlet{trackexpert}{blue!55!black}
\newcommand{\usericon}{\faIcon{sliders-h}}
\newcommand{\experticon}{\faIcon{cogs}}
\newcommand{\interfacelayer}{{\color{trackuser}\usericon\,\textsf{\bfseries INTERFACE}}}
\newcommand{\proofbackend}{{\color{trackexpert}\experticon\,\textsf{\bfseries PROOF BACKEND}}}

\newcommand{\trackpill}[3]{\hfill\tikz[baseline=(t.base)]\node[fill=#1!12, text=#1,
  rounded corners=5pt, inner xsep=5pt, inner ysep=2pt, font=\footnotesize\sffamily\bfseries]
  (t) {#2\ #3};}
\newcommand{\interfacepill}{\trackpill{trackuser}{\usericon}{INTERFACE}}
\newcommand{\backendpill}{\trackpill{trackexpert}{\experticon}{PROOF BACKEND}}
\newcommand{\captioninterface}{\interfacelayer\enspace}
\newcommand{\captionbackend}{\proofbackend\enspace}
\newtcolorbox{examplebox}[1]{enhanced, breakable, colback=white, colframe=black!20,
  boxrule=0.5pt, arc=1.5pt, left=3mm, right=3mm, top=2mm, bottom=2mm,
  fonttitle=\sffamily\small\bfseries, coltitle=black!75, colbacktitle=black!5,
  title={#1}, before skip=8pt, after skip=8pt}
\newtcolorbox{userprompt}{enhanced, colback=trackuser!6, colframe=trackuser!6,
  boxrule=0pt, arc=4pt, left=2.5mm, right=2.5mm, top=1.5mm, bottom=1.5mm,
  fontupper=\small, before upper={{\color{trackuser}\faIcon{user}\ \textsf{\textbf{You}}}\quad}}
\newif\ifphaserules
\phaserulestrue
\DeclareRobustCommand{\phasemeter}[2]{\tikz[baseline=-0.55ex]{%
  \draw[black!30, line width=0.6pt] (0,0) -- (0.56,0);
  \foreach \i in {1,2,3} {%
    \pgfmathsetmacro\x{(\i-1)*0.28}
    \ifnum\i=#1\relax
      \fill[black!70] (\x,0) circle (2.3pt);
    \else
      \fill[white] (\x,0) circle (1.7pt);
      \draw[black!45, line width=0.5pt] (\x,0) circle (1.7pt);
    \fi}}%
  \,{\scriptsize\sffamily\bfseries\color{black!70}#2}\enspace}
\makeatletter
\def\phase@pos@quo{1}\def\phase@pos@today{2}\def\phase@pos@future{3}
\def\phase@lab@quo{STATUS QUO}\def\phase@lab@today{CERTIQS-KEY TODAY}\def\phase@lab@future{FUTURE}
\tikzset{phase rule quo/.style={black!30}, phase rule today/.style={black!70},
  phase rule future/.style={black!70, dash pattern=on 3pt off 2pt}}
\newtcolorbox{phase@box}[1]{enhanced, breakable, parbox=false, frame hidden, colback=white,
  arc=0pt, boxrule=0pt, left=7pt, right=0pt, top=0pt, bottom=1pt,
  before skip=3.25ex plus 1ex minus .2ex, after skip=1.5ex plus .5ex,
  borderline west={1.2pt}{0pt}{phase rule #1}}
\newcommand{\phase@heading}[2]{\phasemeter{\csname phase@pos@#1\endcsname}%
  {\csname phase@lab@#1\endcsname}{\normalfont\normalsize\bfseries #2}}
\newcommand{\approach@glyph}[2]{\smash{\tikz[baseline={(0,0.03)}, black!75]{%
  \draw[line width=2pt, line cap=round] (-0.27,0.3) -- (0.27,0.3);
  \fill (0,-0.3) circle (2.4pt);
  \draw[line width=1.1pt, -{Stealth[length=5pt, width=5.5pt]}] (0,#1) -- (0,#2);}}}
\newcommand{\topdownglyph}{\approach@glyph{0.22}{-0.17}}
\newcommand{\bottomupglyph}{\approach@glyph{-0.19}{0.22}}
\gdef\phase@fntexts{}
\newcommand{\phase@footnote}[1]{\stepcounter{footnote}%
  \protected@xdef\@thefnmark{\thefootnote}\begin{NoHyper}\@footnotemark\end{NoHyper}%
  \xdef\phase@fntexts{\unexpanded\expandafter{\phase@fntexts}%
    \noexpand\footnotetext[\the\value{footnote}]{\unexpanded{#1}}}}
\newcommand{\phase@fnsetup}{\let\footnote\phase@footnote}
\newenvironment{phase}[2]{%
  \ifphaserules
    \def\phase@next{\begin{phase@box}{#1}\phase@fnsetup
      \noindent\phase@heading{#1}{#2}\hspace{1em}}%
  \else
    \def\phase@next{\paragraph[#2]{\phase@heading{#1}{#2}}}%
  \fi
  \phase@next\ignorespaces}{%
  \ifphaserules\def\phase@after{\end{phase@box}\phase@fntexts\gdef\phase@fntexts{}}%
  \else\let\phase@after\relax\fi
  \phase@after}
\makeatother
\usepackage[style=numeric-comp,sorting=none,backend=biber,maxcitenames=2]{biblatex}
\usepackage{hyperref}
\usepackage[capitalise,noabbrev]{cleveref}
\AddToHook{cmd/appendix/after}{\crefalias{section}{appendix}} %

\graphicspath{{figures/}}

\usepackage{geometry}
\makeatletter
\newcommand{\ck@sidemargin}{3.2cm}
\makeatother
\usepackage[scaled=0.96]{XCharter}
\usepackage[xcharter,vvarbb]{newtxmath}

\usepackage[final]{microtype}
\definecolor{linkcol}{HTML}{2B5C8A}
\hypersetup{colorlinks=true, linkcolor=linkcol, citecolor=linkcol, urlcolor=linkcol, filecolor=linkcol}
\usepackage[font=small, labelfont={bf,sf}, skip=6pt]{caption}

\setlist{itemsep=2pt, topsep=4pt}

\AtEveryBibitem{%
  \clearfield{urlyear}\clearfield{urlmonth}\clearfield{urlday}%
  \clearfield{issn}\clearfield{isbn}%
  \iffieldundef{doi}{}{\clearfield{url}}}
\DeclareSourcemap{\maps[datatype=bibtex]{
  \map{\step[fieldsource=journal, match=\regexp{\s*\(\d{4}\)\s*\Z}, replace={}]}
  \map{\step[fieldsource=entrykey, match=\regexp{\Awinick2018reliable\Z}, final]
       \step[fieldset=doi, fieldvalue={10.22331/q-2018-07-26-77}]}}}
\usepackage{titlesec}
\titleformat{\section}{\sffamily\Large\bfseries\color{figInk}}{{\color{figAccent}\thesection}}{0.7em}{}
\titleformat{\subsection}{\sffamily\large\bfseries\color{figInk}}{{\color{figAccent}\thesubsection}}{0.7em}{}
\titleformat{\subsubsection}{\sffamily\normalsize\bfseries\color{figInk}}{{\color{figAccent}\thesubsubsection}}{0.7em}{}
\titlespacing*{\section}{0pt}{3.0ex plus 1ex minus .2ex}{1.4ex plus .2ex}
\titlespacing*{\subsection}{0pt}{2.6ex plus 1ex minus .2ex}{1.0ex plus .2ex}
\titlespacing*{\subsubsection}{0pt}{2.2ex plus 1ex minus .2ex}{0.8ex plus .2ex}
\makeatletter
\newcommand{\affilmark}[1]{\raisebox{0.75ex}{\fontsize{7.5}{7.5}\selectfont#1}}
\newcommand{\ck@doclabel}{WHITEPAPER}
\newcommand{\ck@runhead}{CERTIQS-KEY whitepaper}
\ExplSyntaxOn
\seq_new:N \l__ck_title_seq
\NewDocumentCommand{\ckSplitTitle}{m}
  {
    \tl_set:No \l_tmpa_tl {#1}
    \exp_args:NNVV \seq_set_split:Nnn \l__ck_title_seq \c_colon_str \l_tmpa_tl
    \int_compare:nNnTF { \seq_count:N \l__ck_title_seq } > { 1 }
      {
        \seq_pop_left:NN \l__ck_title_seq \ckTitleMain
        \tl_set:Ne \ckTitleSub { \seq_use:Nn \l__ck_title_seq { \c_colon_str } }
        \tl_trim_spaces:N \ckTitleSub
      }
      { \tl_set_eq:NN \ckTitleMain \l_tmpa_tl \tl_clear:N \ckTitleSub }
  }
\ExplSyntaxOff
\renewcommand{\maketitle}{%
  \ifdefined\ck@thesupp
    \edef\ckTitleMain{\noexpand\supplementtitle{\ck@suppkey}}\let\ckTitleSub\@empty
  \else\ckSplitTitle{\@title}\fi
  \thispagestyle{plain}%
  \begingroup\raggedright
  {\sffamily\footnotesize\bfseries\color{figAccent}\ck@doclabel\par}
  \vspace{1.5mm}{\color{figAccent}\rule{\linewidth}{1.1pt}}\par\vspace{4mm}
  {\sffamily\fontsize{22}{26}\selectfont\bfseries\color{figInk}\ckTitleMain\par}
  \ifx\ckTitleSub\@empty\else
    \vspace{2mm}{\sffamily\fontsize{15}{19}\selectfont\color{figInk!85}\ckTitleSub\par}\fi
  \vspace{4mm}{\large\@author\par}
  \vspace{2mm}{\sffamily\small\color{figMuted}%
    \@date\enspace\textbullet\enspace CERTIQS-KEY \ckversion\enspace\textbullet\enspace
    \href{\ckrepo}{\texttt{github.com/fraunhofersg/certiqs-key}}\par}
  \vspace{4mm}\endgroup}
\renewenvironment{abstract}
  {\begin{tcolorbox}[enhanced, colback=figPanel, frame hidden, arc=0pt,
     borderline west={1.5pt}{0pt}{figAccent}, left=4mm, right=4mm, top=2.5mm, bottom=2.5mm,
     after skip=0pt, fontupper=\small]{\sffamily\bfseries\color{figAccent}Abstract\par}\vspace{1mm}}
  {\end{tcolorbox}}
\newenvironment{statusnotice}
  {\begin{tcolorbox}[enhanced, colback=figVouchSoft, frame hidden, arc=0pt,
     borderline west={1.5pt}{0pt}{figVouch}, left=4mm, right=4mm, top=2.5mm, bottom=2.5mm,
     before skip=0pt, fontupper=\small]{\sffamily\bfseries\color{figVouch}Status of CERTIQS-KEY.}\enspace\ignorespaces}
  {\end{tcolorbox}}
\newtcolorbox[auto counter, crefname={Box}{Boxes}]{wpbox}[2][]{enhanced, breakable,
  colback=figPanel, frame hidden, arc=0pt, left=4mm, right=4mm, top=2.5mm, bottom=2.5mm,
  before skip=10pt plus 2pt, after skip=10pt plus 2pt, fontupper=\small,
  coltitle=figInk, fonttitle=\sffamily\bfseries\small,
  title={Box~\thetcbcounter\enspace\textperiodcentered\enspace #2},
  attach title to upper={\par\vspace{1mm}}, #1}
\makeatother
\usepackage{tocloft}

\makeatletter
\AtBeginDocument{%
  \let\ck@tocinner\tableofcontents
  \renewcommand{\tableofcontents}{{\hypersetup{linkcolor=figInk}\ck@tocinner}}}
\makeatother
\usepackage{fancyhdr}
\fancypagestyle{plain}{\fancyhf{}%
  \fancyfoot[C]{\sffamily\footnotesize\color{figMuted}\thepage}}
\renewcommand{\sectionmark}[1]{\markboth{\ifnum\value{section}>0 \thesection\quad\fi #1}{}}

\newcommand{\ckversion}{v0.2.0}
\newcommand{\ckrepo}{https://github.com/fraunhofersg/certiqs-key}
\newcommand{\ckbase}{\ckrepo/blob/\ckversion/}
\newcommand{\ckpdfbase}{https://fraunhofersg.github.io/certiqs-key/\ckversion/}
\newcommand{\repolink}[2]{\if\relax\detokenize{#1}\relax\href{\ckrepo}{#2}\else\href{\ckbase#1}{#2}\fi}
\newcommand{\repopage}[2]{\href{\ckpdfbase#1}{#2}}
\ExplSyntaxOn
\seq_new:N \l__ck_parts_seq
\tl_new:N \l__ck_core_tl
\tl_new:N \l__ck_last_tl
\tl_new:N \l__ck_url_tl
\tl_new:N \l__ck_colon_tl
\NewDocumentCommand{\claim}{m}
  {
    \seq_set_split:Nnn \l__ck_parts_seq { / } {#1}
    \seq_get_left:NN \l__ck_parts_seq \l__ck_core_tl
    \seq_get_right:NN \l__ck_parts_seq \l__ck_last_tl
    \tl_set:Nx \l__ck_colon_tl { \c_colon_str }
    \exp_args:NNV \tl_replace_all:Nnn \l__ck_last_tl \l__ck_colon_tl
      { \l__ck_colon_tl \allowbreak }
    \tl_replace_all:Nnn \l__ck_last_tl { - } { - \allowbreak }
    \tl_set:Nx \l__ck_url_tl
            { \ckpdfbase spec/modules/ \l__ck_core_tl /contract.pdf \c_hash_str nameddest=claim- #1 }
    \exp_args:NV \href \l__ck_url_tl { \textsf { \l__ck_last_tl } }
  }
\NewDocumentCommand{\claimlink}{mm}
  {
    \seq_set_split:Nnn \l__ck_parts_seq { / } {#1}
    \seq_get_left:NN \l__ck_parts_seq \l__ck_core_tl
    \tl_set:Nx \l__ck_url_tl
            { \ckpdfbase spec/modules/ \l__ck_core_tl /contract.pdf \c_hash_str nameddest=claim- #1 }
    \exp_args:NV \href \l__ck_url_tl {#2}
  }
\NewDocumentCommand{\contractpdf}{mmm}
  {
    \tl_set:Nx \l__ck_url_tl { \ckpdfbase spec/modules/ #1 / #2 .pdf }
    \exp_args:NV \href \l__ck_url_tl {#3}
  }
\ExplSyntaxOff

\newcommand{\ve}{\varepsilon}

\title{Towards evaluation-ready QKD key rates: Lessons and open questions from an AI-developed QKD security proof and numerical key rate engine}
\author{Elias X.\ Huber\affilmark{1,2}, Becca Verghese\affilmark{2},
  Matthieu Croci\affilmark{2}, Michael Kasper\affilmark{1},
  Marco~Tomamichel\affilmark{2}, Ernest Y.-Z.~Tan\affilmark{3},
  Ian~George\affilmark{2}\\[1mm]
  {\footnotesize\affilmark{1}Fraunhofer Singapore Research Centre @ NTU, Campus for
  Research Excellence and Technological Enterprise (CREATE), 1 Create Way,
  Singapore 138602\\
  \affilmark{2}Centre for Quantum Technologies, National University of
  Singapore, 3 Science Drive 2, Singapore 117543\\
  \affilmark{3}Department of Physics, National University of Singapore,
  Singapore 117542\endgraf}}
\date{18 December 2026}
\hypersetup{pdftitle={Towards evaluation-ready QKD key rates: Lessons and open questions from an AI-developed QKD security proof and numerical key rate engine},
  pdfauthor={Elias X. Huber, Becca Verghese, Matthieu Croci, Michael Kasper, Marco Tomamichel, Ernest Y.-Z. Tan, Ian George}}

\begin{document}
\maketitle

\begin{abstract}
Certifying a quantum key distribution (QKD) system requires a key rate backed by a complete security proof accounting for device imperfections and finite-size effects, with assumptions mapped to and tested on the real implementation. European cybersecurity agencies have judged that these requirements are not yet met. This whitepaper explores ideas towards such key rates, and the lessons and open questions from one attempt to realise these ideas with AI agents.
We propose and implement three main design choices. First, the security proof and the code implementing its key rate are closely linked. Second, we track and then report all assumptions in a key rate report. Third, protocol and device models are treated as user inputs to, but separated from, the key rate calculation itself.
CERTIQS-KEY, an open-source key rate engine prototype drafted by AI agents, demonstrates these proposals.
It computes fixed-length, finite-size key rates for discrete-variable protocols, with implemented examples for BB84, decoy-state BB84 and BBM92. Its modular architecture uses the methods and formalism of the \href{https://github.com/Optical-Quantum-Communication-Theory/openQKDsecurity}{OpenQKDSecurity} framework and supports various device imperfections. The input format to the software aims to be accessible to QKD engineers with no background in security proofs.
For the current prototype presented in this whitepaper, human review has been limited and no formal verification has (yet) been implemented.
We discuss what trusting AI-developed security proofs would require, the role that remains for human expertise, and implications for certification and protocol standards. We thereby hope to stimulate discussion between QKD vendors and engineers, security evaluators and certification bodies, and security proof experts.
\end{abstract}

\begin{statusnotice}
This whitepaper describes ideas towards evaluation-ready QKD key rates, an experimental prototype (CERTIQS-KEY) that is one attempt at them, and what we believe are important lessons and open questions raised by its development. AI agents under human direction drafted, reviewed and tested the prototype's security proofs and code. Our own review has been very limited, and often relied on AI-written summaries. Nothing has been formally verified (at time of publication). Every guarantee of CERTIQS-KEY's output described here, from the security of a key rate to the completeness of its list of assumptions, holds only if its contracts and code are correct. Whether its development process can justify trust in them is open to debate, including among the authors. We invite readers to explore, test, critique and modify CERTIQS-KEY, but until it has undergone substantial further review by human experts, we do \emph{not} recommend its use in security-critical applications.
\end{statusnotice}

\tableofcontents

\section{Introduction}\label{sec:intro}

The deployment of quantum key distribution (QKD) in high-security environments comes with exceptional assurance demands.
QKD promises information-theoretic security, yet in a 2024 joint position paper, the national cybersecurity agencies of Germany, France, the Netherlands and Sweden assessed QKD as \enquote{not yet sufficiently mature from a security perspective} \parencite[1, 5]{bsi2024qkdposition}.
Two of the reasons given directly concern the security proof\footnote{The agencies also point to technological limitations: specialised hardware and high costs, distance limits that require trusted nodes, and the reliance on classical cryptography for authentication \parencite[3--4]{bsi2024qkdposition}. The UK's NCSC and the US NSA likewise do not (at the time their statements were published) support QKD for government or national security systems \parencite{ncsc2025quantum,nsaqkd}.}: (1) no security proof for a practically relevant protocol, in a realistic model that accounts for device imperfections and finite key sizes, has been written up in a cohesive and comprehensive way, and (2) no QKD protocol has been standardised with a matching proof that experts could scrutinise. A third reason is distinct from the security proof but bears on how its proof premises are established in an evaluation: recognised evaluation criteria and methodologies, which would establish that a concrete device implements the protocol correctly and resists physical attacks, are still to be developed \parencite[4--5]{bsi2024qkdposition}. For one protocol, decoy-state BB84, significant recent progress has begun to close the first gap (\cref{box:recent-proofs}).

For assurance in real-world QKD deployments, we must be able to provide bounds on the key rate that are supported by proofs which address these concerns. These key rate calculations must also be \emph{practical}, meaning the model we prove security for must include device imperfections and finite-size effects while resulting in a positive key rate when using currently existing optical devices over realistic distances.
In recent years, modular numerical frameworks have become a promising avenue to provide practical key rates \parencite{winick2018reliable,kamin2025renyi}, with open-source frameworks such as OpenQKDSecurity \parencite{burniston2024openqkd}, a modular software package that supports a broad class of device models and protocols (\cref{box:openqkd}), and dedicated solvers such as ConicQKD \parencite{gonzalezlorente2025conic,navarro2025conic}, which provides fast, general-purpose conic optimisation for asymptotic and finite-size key rates. Interior-point solvers such as \textcite{hu2022robust} and QICS \parencite{he2025qicsquantuminformationconic} also compute asymptotic key rates.

At present, however, existing numerical frameworks remain primarily useful for a small group of experts rather than bringing the deployment of QKD into high-security environments. They only partially address the proof-related concerns of cybersecurity agencies above, for three reasons.
First, to further develop these frameworks and compile general, practical security proofs with accompanying key rate calculation, one needs to incorporate scattered theoretical and numerical results; see e.g.~\parencite{tupkary2025survey}. Thus, the trustworthy development and modification of these frameworks are limited by fragmentation and the small number of experts in QKD security proofs.
Similarly, as made explicit in~\parencite[Section 1.1]{burniston-2024}, even \textit{using} these frameworks requires a background in quantum information theory, optimisation theory, and at least one programming language, as well as understanding how to combine these topics to numerically model quantum key distribution. This requires experts from multiple fields to collaborate and places high barriers to using these tools for non-domain experts, including QKD hardware experts. Finally, recent security certification and standardisation efforts \parencite{etsi2024qkd016,iso2023qkdrequirements,iso2023qkdevaluation} specify the need for key rate claims to come with explicit assumptions that can be mapped to concrete evaluation activities. To the best of our knowledge, this mapping and traceability requirement is not implemented at the level of the software for any existing framework. This limits their relevance for certification and evaluation.

\begin{wpbox}[label=box:certification]{What we mean by \enquote{certification}}
We use \enquote{certification} loosely in this whitepaper, for the processes by which an independent body assesses the security of a QKD product. In practice, distinctions exist between processes, for instance between the (e.g.\ Common Criteria) certification of a commercial product and certification for use with classified information. We do not attempt to neatly map the ideas in this whitepaper onto any one of these processes, rather referring broadly to the required inputs and assurances for an independent security assessment of practical QKD. (The term certification is further overloaded: In mathematics, a certified numerical bound comes with data from which its validity can be checked rigorously \parencite{naceur2025certified}; a formulation we briefly use in \cref{sec:software}, \enquote{Numerical rigour}.)
\end{wpbox}

We argue that general, deterministic (i.e.~no AI in the calculation) key rate calculation software could in principle address many of these concerns.
It would produce \enquote{evaluation-ready} key rates if it is backed by a rigorous security proof for its allowed input regime, outputs practical finite-size key rates computed from protocol and device descriptions close to the objects a QKD engineer works with, and traces the resulting key rates explicitly to the assumptions and security criterion they rest on.

The project underlying this whitepaper started from the perspective that, with recent progress in numerical security proofs, the required methods to realise such software are largely present in existing work \parencite{Coles_2016,tomamichel2016finite,winick2018reliable,lin2019asymptotic,zhang2021security,portmann2022security,nahar2024postselection,kamin2024improved,arqand2025meat,kamin2025renyi,nahar2025imperfect,tupkary2026decoy}, in particular in the approaches underlying the OpenQKDSecurity framework \parencite{burniston2024openqkd}.
However, while feasible in principle, implementing and checking such software end to end would in practice be limited by expert availability and economic incentives. CERTIQS-KEY, the open-source key rate engine presented in this whitepaper, is one attempt at realising such software with an AI-assisted workflow, testing whether AI agents can take on much of this expert work. We offer it as a concrete starting point for discussion rather than as a finished tool, although a usable tool is our medium-term aim.

CERTIQS-KEY in its current form relies on the following \emph{trust premise}: publicly available frontier large language models (LLMs) can derive correct mathematical proofs, identify mistakes, and implement code to specification at a level comparable to, or exceeding, that of human domain experts.
AI agents drafted, adversarially reviewed and implemented its security proofs and code under human supervision, generalising and extending existing work, in a draft-and-verify workflow: drafting agents write, separate verifier agents review, and a human accepts each batch (\cref{sec:workflow,sec:prior-work}).
Human review of the result has been partial, and nothing has been formally verified (\cref{sec:trust}). Every guarantee of CERTIQS-KEY's output, from the security of a key rate to the bound on numerical imprecision and the completeness of the listed assumptions, therefore holds only if its security proofs and code are correct. Whether the development process alone, which we call \emph{trust by process}, could ever justify relying on such AI-generated output is open to debate, including among the authors (\cref{sec:trust}).

CERTIQS-KEY implements the following ideas to address the requirements for evaluation-ready key rates mentioned above.
First, the security proof is kept alongside the code that implements it, split into small claims whose dependencies are declared, so that the assumptions beneath a result can be computed rather than reconstructed by hand. The repository consists of seven modules (see \cref{fig:architecture}), each with a software implementation and a \emph{contract}, a document of the mathematical \emph{claims} the implementation relies on. A claim links to the code that implements it, its dependencies and assumptions, and the proof that justifies it (see \cref{fig:claim-anatomy}).
Second, every key rate comes with a report of the security claim, the device model and the assumptions it depends on, intended as a document an evaluator can check against the real system.
Third, protocols and devices are treated as inputs to a proof-critical backend. The input format is meant to be general enough for generic entanglement-based and prepare-and-measure discrete-variable QKD protocols, so that a key rate user does not need to change the backend. So far we have explored BB84, decoy-state BB84 and BBM92. How general the interface is beyond these remains an open question (\cref{sec:standards}). While the input depends on each use case, the proof-critical backend could in principle undergo a thorough review and possibly a formal verification process once independently of later use cases. This has \emph{not} (yet) been done for CERTIQS-KEY (\cref{sec:trust}).
The two layers are kept strictly separate:
 \begin{itemize}
    \item \interfacelayer{}: The inputs and the key rate report, for people who interact with the software solely to input a description of their protocol and receive the key rate with its report.
    \item \proofbackend{}: The security proof and the key rate calculation itself, for people who may further develop both new and existing tools for establishing security of protocols.
\end{itemize}
We stress that CERTIQS-KEY and its proof-critical backend, while written by AI agents, are deterministic code that does not make use of any LLMs during key rate calculation.

In this whitepaper, we describe how CERTIQS-KEY is designed and developed and how its backend can be reviewed and extended (\Cref{sec:experiment}), how it is used to compute key rates (\Cref{sec:use}), and open a discussion with the broader QKD community on the role of AI-driven numerical key rate engines and implications for certification and standards (\Cref{sec:discussion}).
We hope to stimulate discussion between QKD vendors and hardware engineers, security evaluators and certification bodies, and security proof experts on the requirements and possibilities for practical security proofs going forward.
Below, we summarise which parts of this document we believe to be relevant to each of them.

\begin{figure}[!htb]
  \centering
  \newcommand{\figcaption}{\caption{Architecture of CERTIQS-KEY. A user declares an instance and run
  parameters, and starts
  a run. Each run outputs a key rate and a key rate report, including
  the assumptions the user must vouch for. Arrows show the simplified data
  flow, modules are blue boxes.}\label{fig:architecture}}
  \providecommand{\figcaption}{}
\def\kw#1{\\{\figsmall\itshape\color{figMuted}#1}}
\def\kwi#1{\enspace{\figsmall\itshape\color{figMuted}#1}}
\begin{tikzpicture}[
    font=\sffamily\figmain,
    every node/.style={inner xsep=2.5pt, inner ysep=2.5pt, align=center},
    kwn/.style={font=\sffamily\figsmall\itshape, text=figMuted},
    tag/.style={font=\sffamily\figsmall\bfseries, inner sep=0pt},
    bar/.style={path picture={\fill[#1] (path picture bounding box.north west)
      rectangle ([xshift=2.2pt]path picture bounding box.south west);}},
    mod/.style={fill=white, draw=none, rounded corners=\figradius, bar=figAccent},
    data/.style={fill=white, draw=none, rounded corners=\figradius, bar=figUser},
    adp/.style={data, rounded corners=\figradius, minimum height=0.62cm, text width=2.15cm},
    flow/.style={fig flow},
    use/.style={fig use},
    wire/.style={line width=0.6pt, figInk!76},
    label/.style={font=\sffamily\figsmall, inner sep=1.5pt, text=figMuted},
  ]

  \fill[figUserSoft, rounded corners=\figradius] (-0.1,1.75) rectangle (7.82,-2.0);
  \fill[figAccent!7, rounded corners=\figradius] (-0.1,-2.6) rectangle (7.82,-8.35);

  \node[tag, anchor=west, text=trackuser] at (0.1,1.4)
    {\interfacelayer};
  \node[data, rounded corners=\figradius, text width=4.0cm] (ai) at (5.6,1.2)
    {\textbf{Any coding agent}\kwi{custom protocol and device specs, honest statistics, \ldots}};

  \node[adp] (api) at (1.25,0) {\textbf{Python API}\kw{config, prepare, run}};
  \node[adp] (fe)  at (3.8,0)  {\textbf{Frontend}\kw{web demo (planned)}};
  \node[adp] (mcp) at (6.35,0) {\textbf{MCP server}\kw{tools for AI agents}};
  \draw[{Stealth[length=4pt]}-{Stealth[length=4pt]}, wire] (6.35,0 |- ai.south) -- (mcp.north);

  \foreach \x in {1.25, 3.8, 6.35} \draw[wire] (\x,-0.31) -- (\x,-0.62);
  \draw[wire] (1.25,-0.62) -- (6.35,-0.62);
  \node[label, fill=figUserSoft] at (2.5,-0.62) {run interface};

  \node[data, text width=4.7cm, minimum height=0.68cm] (inst) at (2.42,-1.4)
    {\textbf{Instance}\kwi{protocol, source, receiver optics,}\kw{channel, honest model, \ldots}};
  \node[data, text width=2.6cm, minimum height=0.68cm] (par) at (6.35,-1.4)
    {\textbf{Run parameters}\kw{rounds, $\varepsilon$, $\lambda_{\mathrm{EC}}$, \ldots}};
  \draw[use] (3.2,-0.62) -- (3.2,0 |- inst.north);
  \draw[use] (6.35,-0.62) -- (par.north);

  \node[tag, anchor=west, text=trackexpert] at (0.1,-8.08)
    {\proofbackend};
  \node[kwn, anchor=east, text=figAccent!80, inner sep=0pt] at (7.65,-8.08) {contracts and code};

  \node[mod, text width=2.4cm, minimum height=0.75cm] (tx) at (1.34,-3.45)
    {\textbf{Transmitter}\kw{source states, \ldots}};
  \node[mod, text width=4.42cm, minimum height=0.75cm] (rx) at (5.1,-3.45)
    {\textbf{Receiver}\kw{POVMs from optical graphs, \ldots}};
  \node[mod, text width=7.15cm, minimum height=0.55cm] (red) at (3.725,-4.55)
    {\textbf{Reductions}\kwi{squashing, source maps, \ldots}};
  \node[mod, text width=2.4cm, minimum height=0.75cm] (pc) at (1.34,-5.65)
    {\textbf{Protocol compiler}\kw{key map, sifting, \ldots}};
  \node[mod, text width=4.42cm, minimum height=0.75cm] (st) at (5.1,-5.65)
    {\textbf{Statistics}\kw{acceptance set, finite size, \ldots}};
  \node[mod, text width=7.15cm, minimum height=0.55cm] (meat) at (3.725,-6.75)
    {\textbf{MEAT core}\kwi{entropy accumulation, key length, objective \ldots}};
  \node[fill=figAccent, text=white, rounded corners=\figradius, minimum width=7.35cm,
    minimum height=0.38cm, inner sep=1pt] (fnd) at (3.725,-7.6)
    {\textbf{Foundations}\enspace{\figsmall\itshape\color{white!85}exact arithmetic, divergences, attack sets, \ldots}};

  \draw[use] (inst.south -| 1.34,0) -- (tx.north);
  \draw[use] (4.4,0 |- inst.south) -- (4.4,0 |- rx.north);
  \draw[use] (7.6,0 |- par.south) -- (7.6,-5.65) -- (st.east);
  \draw[use] (7.6,-5.65) -- (7.6,-6.62) -- (meat.east |- 0,-6.62);
  \fill[figInk!76] (7.6,-5.65) circle (0.9pt);

  \draw[flow] (tx.south) -- (tx.south |- red.north);
  \draw[flow] (rx.south) -- (rx.south |- red.north);
  \draw[flow] (red.south -| pc) -- (pc.north);
  \draw[flow] (pc.east) -- (pc.east -| st.west);
  \draw[flow] (pc.south) -- (pc.south |- meat.north);
  \draw[flow] (st.south) -- (st.south |- meat.north);

  \node[anchor=north west, text width=4.45cm, align=left, inner sep=0pt,
    font=\rmfamily\footnotesize] at (8.4,1.75)
    {\raggedright\let\normalsize\footnotesize\setlength{\abovecaptionskip}{0pt}%
     \setlength{\belowcaptionskip}{0pt}\figcaption};

  \fill[figUserSoft, rounded corners=\figradius] (8.4,-4.85) rectangle (12.9,-8.35);
  \draw[use] (meat.east |- 0,-6.88) -- (8.55,-6.88);
  \draw[use] (8.1,-6.88) -- (8.1,-5.35) -- (8.55,-5.35);
  \fill[figInk!76] (8.1,-6.88) circle (0.9pt);
  \node[label, fill=white, rotate=90] at (8.1,-6.1) {run record};

  \node[data, anchor=west, text width=2.3cm, minimum height=0.68cm] (rate) at (8.55,-5.35)
    {\textbf{Key rate}\kw{length $\ell$, rate $\ell/n$}};

  \begin{scope}[shift={(0.2,-1.25)}]
  \def\fold{0.25}
  \fill[white]
    (8.35,-6.95) -- (12.55,-6.95) -- (12.55,-5.0-\fold) -- (12.55-\fold,-5.0) -- (8.35,-5.0) -- cycle;
  \fill[figRule]
    (12.55-\fold,-5.0) -- (12.55-\fold,-5.0-\fold) -- (12.55,-5.0-\fold);
  \node[anchor=north west, inner sep=0pt] at (8.5,-5.15) {\textbf{Key rate report}};
  \foreach \y/\t in {-5.65/{summary: result, guarantee}, -5.92/{your setup, your inputs}, -6.46/{appendix: computation, claims}}
    \node[kwn, anchor=west, inner sep=0pt] at (8.5,\y) {\t};
  \node[font=\sffamily\figsmall\bfseries, text=figVouch, fill=figVouchSoft,
    rounded corners=1.5pt, anchor=west, inner xsep=1.5pt, inner ysep=1pt]
    at ([xshift=-1.5pt]8.5,-6.19) {assumptions to vouch for};
  \node[kwn, anchor=west, inner sep=0pt, text=figInk!53] at (8.5,-6.75) {as Markdown, HTML or JSON};
  \end{scope}
\end{tikzpicture}
\end{figure}
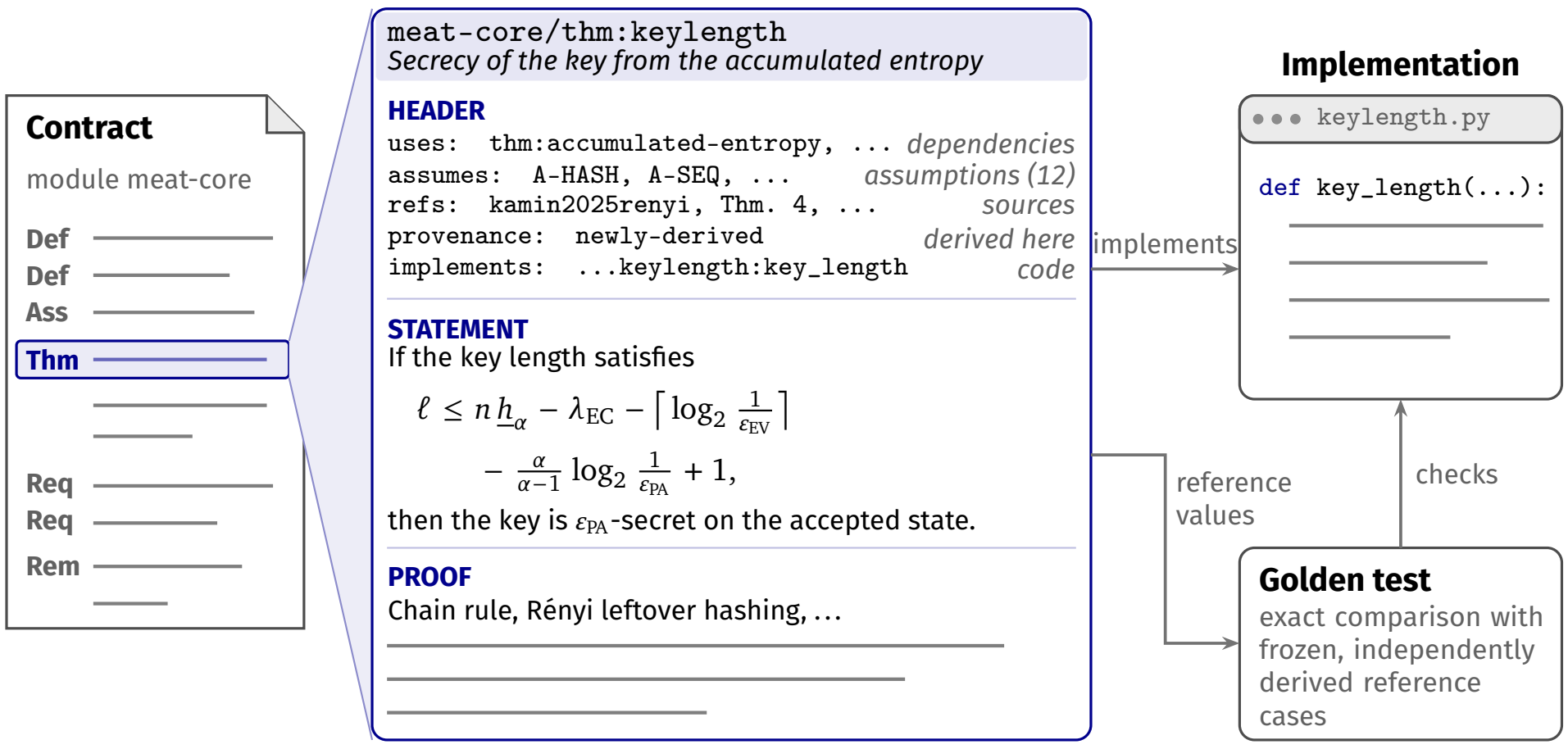
\begin{figure}[!htb]
  \centering
  \begin{tikzpicture}[
    font=\sffamily\figmain,
    every node/.style={inner sep=0pt},
    rule/.style={figInk!59, line width=0.8pt},
    kind/.style={anchor=west, text=figMuted, font=\sffamily\figsmall\bfseries},
    section/.style={anchor=west, text=figAccent, font=\sffamily\figsmall\bfseries},
    field/.style={anchor=west, font=\figsmall\ttfamily},
    gloss/.style={anchor=east, text=figMuted, font=\sffamily\figsmall\itshape},
    frame/.style={figInk!82, line width=0.6pt},
    flow/.style={fig use, line width=0.7pt},
    label/.style={font=\sffamily\figsmall, text=figMuted, align=center},
  ]

  \def\fold{0.3}
  \draw[frame, fill=white]
    (0,0.9) -- (2.4,0.9) -- (2.4,5.2-\fold) -- (2.4-\fold,5.2) -- (0,5.2) -- cycle;
  \draw[frame, fill=figInk!9]
    (2.4-\fold,5.2) -- (2.4-\fold,5.2-\fold) -- (2.4,5.2-\fold);
  \node[anchor=north west, font=\sffamily\figmain\bfseries] at (0.15,5.05) {Contract};
  \node[anchor=north west, text=figMuted, font=\sffamily\figsmall] at (0.15,4.62) {module meat-core};
  \foreach \y/\k/\len in {4.05/Def/2.15, 3.75/Def/1.8, 3.45/Ass/2.0} {
    \node[kind] at (0.15,\y) {\k};
    \draw[rule] (0.7,\y) -- (\len,\y);
  }
  \draw[figAccent, line width=0.6pt, fill=figAccent!8, rounded corners=1pt]
    (0.08,2.92) rectangle (2.28,3.22);
  \node[kind, text=figAccent] at (0.15,3.07) {Thm};
  \draw[figAccent!60, line width=0.8pt] (0.7,3.07) -- (2.1,3.07);
  \foreach \y/\k/\len in {2.7//2.1, 2.45//1.5, 2.05/Req/2.15, 1.75/Req/1.7, 1.4/Rem/1.9, 1.1//1.3} {
    \node[kind] at (0.15,\y) {\k};
    \draw[rule] (0.7,\y) -- (\len,\y);
  }

  \def\zl{2.95} \def\zr{8.75} \def\zt{5.9} \def\zb{0}
  \fill[figAccent!7] (2.28,3.22) -- (\zl,\zt) -- (\zl,\zb) -- (2.28,2.92) -- cycle;
  \draw[figAccent!45, line width=0.4pt] (2.28,3.22) -- (\zl,\zt) (2.28,2.92) -- (\zl,\zb);
  \draw[figAccent, line width=0.6pt, fill=white, rounded corners=\figradius]
    (\zl,\zb) rectangle (\zr,\zt);
  \fill[figAccent!10, rounded corners=1.2pt] (\zl+0.03,\zt-0.03) rectangle (\zr-0.03,\zt-0.58);
  \node[anchor=west, font=\figmain\ttfamily\bfseries] at (\zl+0.12,\zt-0.2) {meat-core/thm:keylength};
  \node[anchor=west, font=\sffamily\figsmall\itshape] at (\zl+0.12,\zt-0.43) {Secrecy of the key from the accumulated entropy};

  \node[section] at (\zl+0.12,5.08) {HEADER};
  \foreach \y/\f/\g in {
      4.8/{uses: thm:accumulated-entropy, \ldots}/dependencies,
      4.55/{assumes: A-HASH, A-SEQ, \ldots}/assumptions (12),
      4.3/{refs: kamin2025renyi, Thm.~4, \ldots}/sources,
      4.05/{provenance: newly-derived}/derived here,
      3.8/{implements: \ldots keylength:key\_length}/code} {
    \node[field] at (\zl+0.12,\y) {\f};
    \node[gloss] at (\zr-0.12,\y) {\g};
  }
  \draw[figAccent!25] (\zl+0.12,3.56) -- (\zr-0.12,3.56);

  \node[section] at (\zl+0.12,3.32) {STATEMENT};
  \node[anchor=west, font=\sffamily\figsmall] at (\zl+0.12,3.08) {If the key length satisfies};
  \node[anchor=west, font=\figmain] (eq) at (\zl+0.35,2.4)
    {$\begin{aligned}
       \ell\le{}& n\,\underline{h}_{\alpha}-\lambda_{\mathrm{EC}}
         -\big\lceil\log_2\tfrac{1}{\varepsilon_{\mathrm{EV}}}\big\rceil\\
       &-\tfrac{\alpha}{\alpha-1}\log_2\tfrac{1}{\varepsilon_{\mathrm{PA}}}+1,
     \end{aligned}$};
  \node[anchor=west, font=\sffamily\figsmall] at (\zl+0.12,1.76)
    {then the key is $\varepsilon_{\mathrm{PA}}$-secret on the accepted state.};
  \draw[figAccent!25] (\zl+0.12,1.55) -- (\zr-0.12,1.55);

  \node[section] at (\zl+0.12,1.32) {PROOF};
  \node[anchor=west, font=\sffamily\figsmall] at (\zl+0.12,1.04)
    {Chain rule, R\'enyi leftover hashing, \ldots};
  \foreach \y/\len in {0.76/5.1, 0.49/4.3, 0.22/2.7}
    \draw[rule] (\zl+0.12,\y) -- (\zl+\len,\y);

  \begin{scope}[xshift=9.95cm]
    \node[anchor=south, font=\sffamily\figmain\bfseries] at (1.3,5.3) {Implementation};
    \draw[frame, fill=white, rounded corners=\figradius] (0,2.75) rectangle (2.6,5.2);
    \draw[frame, fill=figInk!9, rounded corners=\figradius] (0,4.82) rectangle (2.6,5.2);
    \foreach \x in {0.15,0.3,0.45} \fill[figInk!53] (\x,5.01) circle (1.2pt);
    \node[anchor=west, font=\figsmall\ttfamily, text=figMuted] at (0.62,5.01) {keylength.py};
    \node[anchor=west, font=\figsmall\ttfamily] at (0.15,4.45) {\textcolor{figAccent}{def} key\_length(\ldots):};
    \foreach \y/\len in {4.15/2.45, 3.85/2.0, 3.55/2.5, 3.25/1.7}
      \draw[rule] (0.4,\y) -- (\len,\y);

    \draw[frame, fill=white, rounded corners=\figradius] (0,0) rectangle (2.6,1.55);
    \node[anchor=west, font=\sffamily\figmain\bfseries] at (0.15,1.3) {Golden test};
    \node[anchor=north west, font=\sffamily\figsmall, text=figMuted, text width=2.3cm,
      align=left] at (0.15,1.1) {exact comparison with frozen, independently derived reference cases};
  \end{scope}

  \draw[flow] (\zr,3.8) -- (9.95,3.8)
    node[label, anchor=south, midway, yshift=2pt] {implements};
  \draw[flow] (\zr,2.3) -- (9.35,2.3) |- (9.95,0.78);
  \node[label, anchor=west, align=left] at (9.43,1.95) {reference\\values};
  \draw[flow] (11.25,1.55) -- (11.25,2.75)
    node[label, anchor=west, midway, xshift=3pt] {checks};
\end{tikzpicture}
  \caption{\captionbackend{}Contract and implementation, with a sample claim enlarged: the header contains the function name of the implemented code. A test then checks the implemented code against reference values derived from the claim's statement.}
  \label{fig:claim-anatomy}
\end{figure}

\textbf{For QKD vendors, users, and experimentalists} (\interfacelayer), an important issue we discuss is accessibility of a key rate engine and the extent to which its user interface requires security-proof formalism. The interface of CERTIQS-KEY asks only for the protocol, the device models and the run parameters (\cref{sec:software}). \cref{sec:use} shows how it is used for practical key rate calculations.
For example, CERTIQS-KEY compiles an input description of a receiver built from linear optical elements and threshold detectors into the mathematical objects contemporary numerical security proofs require.
To further lower the barrier to entry, CERTIQS-KEY ships a Model Context Protocol (MCP) server, through which any MCP-capable AI coding agent, such as Claude Code, Codex, or Cursor, can edit protocol parameters, create new protocol instances, and run key rate calculations. We stress that the MCP server only wraps the input layer of CERTIQS-KEY: no LLM is called during a key rate calculation, and the agent does not change the proof-critical backend code.
Every result comes with a deterministically computed key rate report (see~\cref{fig:architecture,fig:report-excerpts}) which states the security claim, the inputs, and a compilation of the underlying assumptions that were recorded in the contracts during development. The human user has to check that the device model and each listed assumption hold for the actual device. Assuming a correct and trustworthy backend, checking the key rate report checks the agent's translation of the setup into an input, which is new on every use and which only someone who knows the device can judge (\cref{sec:use}). This separates the question \enquote{is this secure for my use case?} from the question of a correct security proof. The former needs to be answered for each use case, the latter only once for a static piece of software.

\textbf{For QKD security evaluators and cybersecurity agencies}, a question we discuss is what should accompany a key rate claim. CERTIQS-KEY's key rate reports are designed to answer the question an evaluator must decide: \enquote{Under what conditions is the claimed key rate secure for this real QKD system?}
At least two concerns remain.
The first is whether the AI-written proof and code are correct in the first place. Beyond the trust by process the prototype currently relies on, we believe that formal verification offers a promising future avenue (\cref{sec:trust}). We also discuss in \cref{sec:certification} how reducing what humans must review may allow a key rate engine to be reviewed once, so that the key rates and reports it computes could be accepted as evidence in the certification or approval of QKD products, easing insufficient availability of security proof expertise.
The second is linking formally stated assumptions and modelling decisions to realistic QKD devices. Here, we point to some standardisation gaps and opportunities in \cref{sec:standards}.

\textbf{For theoretical security proof experts} (\proofbackend), we expect the agentic workflow and how to review and extend the backend (\cref{sec:workflow,sec:backend}) as well as the discussions on trust and the role of human expertise (\cref{sec:trust,sec:expertise}) to be of timely interest.
Some parts of CERTIQS-KEY go beyond the results it builds on and may be of independent interest once reviewed.\footnote{Including squashing with constraints, POVM modelling, and the treatment of numerical imprecision.} Among these, we highlight the treatment of numerical and solver imprecision through a posteriori certification, which searches fast in floating point and then recomputes the result in interval arithmetic (see \cref{sec:software}, \enquote{Numerical rigour}). To the best of our knowledge, CERTIQS-KEY is the first finite-size QKD key rate calculation engine designed to bound the effect of floating-point imprecision on its key length end to end.
These results still await human review, and the AI-written \repolink{spec/modules/}{contracts} that state them are not easy to parse for a human reader.
Details will appear in a technical paper.

\paragraph{Code availability} The code for CERTIQS-KEY and the full mathematical derivations are publicly available on its \repolink{}{GitHub repository}.

\section{Background}\label{sec:background}
This section introduces some basic background and QKD security proof terminology used in the subsequent sections. Readers familiar with numerical QKD security proofs may wish to skip this section. We refer the reader to \textcite{tupkary2025survey} for more extensive background.

\subsection{Security in quantum key distribution}\label{sec:security-definition}
The goal of (fixed-length) quantum key distribution is to output a secret key. A secret key is uniformly random, perfectly correlated classical data shared between two users, Alice and Bob, that is independent of all other physical systems which could be available to an eavesdropper, Eve. This goal is achieved by the QKD protocol approximating -- up to a tolerated error, or security parameter, $\ve \in (0,1)$ -- an ideal process that either aborts or outputs a secret key of fixed length. As explained in detail in \cite{portmann2022security, tupkary2025survey}, this results in requiring that the output joint state $\rho$ of a QKD protocol always satisfies the equation
\begin{equation}\label{eq:security}
  \begin{tikzpicture}[
    baseline=(p1.base),
    piece/.style={inner sep=0pt, anchor=base west},
    note/.style={font=\sffamily\figmain, align=center, inner sep=1pt},
    brace/.style={decorate, decoration={brace, amplitude=3.5pt, raise=0pt}, line width=0.6pt},
  ]
  \node[piece] (p1) at (0,0) {$\Pr[\Omega_{\mathrm{acc}}]$};
  \node[piece] (p1b) at (p1.base east) {$\;\cdot\;$};
  \node[piece] (p2) at (p1b.base east) {$\dfrac12\Big\|\,$};
  \node[piece] (p3) at (p2.base east) {$\rho_{K_AK_BE\,|\,\Omega_{\mathrm{acc}}}$};
  \node[piece] (p4) at (p3.base east) {$\;-\;$};
  \node[piece] (p5) at (p4.base east) {$\tau_{K_AK_B}\otimes\rho_{E\,|\,\Omega_{\mathrm{acc}}}$};
  \node[piece] (p6) at (p5.base east) {$\,\Big\|_1$};
  \node[piece] (p7) at (p6.base east) {$\;\le\;$};
  \node[piece] (p8) at (p7.base east) {$\varepsilon$};
  \path (p2.north) ++(0,2pt) coordinate (top);
  \path (p2.south) ++(0,-2pt) coordinate (bot);
  \draw[brace, figInk!71] (p2.west |- top) -- (p6.east |- top)
    node[note, midway, above=4pt, text width=5.0cm, text=figInk!88]
    {\textbf{trace distance}: the bias between distinguishing the real and ideal output};
  \draw[brace, figInk!71] (p1.east |- bot) -- (p1.west |- bot)
    node[note, midway, below=4pt, text width=2.2cm, text=figInk!88]
    {\textbf{weight}: how often the execution does not abort};
  \draw[brace, figAccent] (p3.east |- bot) -- (p3.west |- bot)
    node[note, midway, below=4pt, text width=2.35cm, text=figAccent]
    {\textbf{real output}: the keys and everything Eve holds conditioned on acceptance};
  \draw[brace, figAccent] (p5.east |- bot) -- (p5.west |- bot)
    node[note, midway, below=4pt, text width=2.9cm, text=figAccent]
    {\textbf{ideal output}: uniform, correlated data ($\tau$),
    independent of ($\otimes$) everything Eve holds};
  \draw[brace, figInk!71] ([xshift=1pt]p8.east |- bot) -- ([xshift=-1pt]p8.west |- bot)
    node[note, midway, below=4pt, text width=1.45cm, text=figInk!88]
    {\textbf{security parameter}: small, fixed in advance};
\end{tikzpicture}
\end{equation}
where $K_{A}$ and $K_{B}$ are registers storing Alice and Bob's keys of $\ell$ bits, $E$ is a register storing all information available to an adversary, and $\Omega_{\mathrm{acc}}$ denotes the event that the protocol does not abort.

Assuming perfectly authenticated classical channels, the security parameter decomposes:
\begin{equation}\label{sec_parameter_formula}
    \varepsilon = \varepsilon_{\mathrm{PA}} + \varepsilon_{\mathrm{EV}} \ .
\end{equation}
Here $\varepsilon_{\mathrm{PA}}$ and $\varepsilon_{\mathrm{EV}}$ are identified as the secrecy and correctness parameters, respectively. The subscripts denote the steps of the protocol (privacy amplification and error verification) as described in \cref{sec:protocol-model}. The formulation of security in \eqref{sec_parameter_formula} is a standard result, cf.~\parencite[Thm.~2.1]{tupkary2025survey}.

A QKD security proof essentially derives a formula for the key length $\ell$, proving that whenever the key length used by the QKD system is equal to or less than this formula, the security condition \eqref{eq:security} holds for the resulting key. (Assuming the correct privacy amplification was implemented, see next subsection.)

\subsection{How a QKD protocol is modelled}\label{sec:protocol-model}
\begin{figure}[!htb]
  \centering
  \begin{tikzpicture}[
    font=\sffamily\figsmall,
    every node/.style={align=center},
    execute at begin node={\hyphenpenalty=10000 \exhyphenpenalty=10000 },
    op/.style={fig box, inner xsep=3pt, inner ysep=2.5pt, text width=#1, minimum height=0.58cm},
    op/.default=2.3cm,
    lanetitle/.style={font=\sffamily\figmain\bfseries, anchor=south, inner sep=1pt},
    steplab/.style={font=\sffamily\figsmall, anchor=east, align=right, text width=1.8cm, inner sep=0pt},
    bandtitle/.style={font=\sffamily\figmain\bfseries, text=figMuted, rotate=90, anchor=north, inner sep=0pt},
    flow/.style={fig use},
    spine/.style={fig line, figArrow},
    qch/.style={-{Stealth[length=5pt]}, line width=1.1pt, figInk!76},
    abort/.style={-{Stealth[length=3.5pt]}, line width=0.5pt, figInk!59},
    check/.style={op=#1, draw=figLanePublic!22, fill=figLanePublic!22},
    dot/.style={circle, fill=figArrow, inner sep=0pt, minimum size=2.6pt},
  ]
  \def\xA{3.55}\def\xP{7.35}\def\xB{11.15}
  \def\lw{1.40}\def\pw{2.25}
  \def\yA{-1.05}\def\yB{-2.15}\def\yC{-3.20}%
  \def\yD{-4.35}\def\yE{-5.30}\def\yF{-6.25}\def\yG{-7.20}\def\yH{-8.10}%
  \def\rtop{-0.30}\def\rbot{-3.68}\def\btop{-3.88}\def\bbot{-8.55}
  \foreach \x/\w/\lc/\t in {\xA/\lw/figLaneAlice/{Alice}, \xP/\pw/figLanePublic/{Channels (Eve listens)}, \xB/\lw/figLaneBob/{Bob}} {
    \fill[\lc!7, rounded corners=\figradius] (\x-\w,\rtop) rectangle (\x+\w,\rbot);
    \fill[\lc!7, rounded corners=\figradius] (\x-\w,\btop) rectangle (\x+\w,\bbot);
    \node[lanetitle, text=\lc] at (\x,\rtop+0.02) {\t};
  }
  \node[bandtitle] at (0.02,{(\rtop+\rbot)/2}) {In every round};
  \node[bandtitle] at (0.02,{(\btop+\bbot)/2}) {Once, after all rounds};
  \draw[figRule, line width=0.4pt, dash pattern=on 2pt off 1.5pt] (0.05,{(\rbot+\btop)/2}) -- (12.6,{(\rbot+\btop)/2});
  \foreach \y/\t in {\yA/{\textbf{1}\enspace Quantum\\communication}, \yB/{\textbf{2}\enspace Announce-\\ments}, \yC/{\textbf{3}\enspace Sifting \&\\statistics},
      \yD/{\textbf{4}\enspace Parameter\\estimation}, \yE/{\textbf{5}\enspace Error\\correction}, \yF/{\textbf{6}\enspace Error\\verification}, \yG/{\textbf{7}\enspace Privacy\\amplification}}
    \node[steplab] at (2.00,\y) {\t};
  \node[op] (send) at (\xA,\yA) {prepares a signal (P\&M) or measures (EB)};
  \node[draw=figEve, fig line, fill=figEve!8, rounded corners=\figradius, text width=2.9cm,
    minimum height=0.58cm, inner sep=2.5pt] (eve) at (\xP,\yA) {\textbf{\color{figEve}Eve} controls the quantum channel (EB: the source too)};
  \node[op] (meas) at (\xB,\yA) {measures};
  \draw[qch] ([yshift=3.5pt]send.east) -- node[above, inner sep=1pt, text=figMuted] {P\&M} ([yshift=3.5pt]eve.west);
  \draw[qch, dash pattern=on 3pt off 2pt] ([yshift=-3.5pt]eve.west) -- node[below, inner sep=1pt, text=figMuted] {EB} ([yshift=-3.5pt]send.east);
  \draw[qch] (eve) -- (meas);
  \node[op=2.9cm] (ann) at (\xP,\yB) {public announcements, e.g.\ basis choices; one or more messages};
  \node[op, draw=figLaneAlice] (sift) at (\xA,\yC) {sifting: kept for the key or discarded};
  \node[check=2.6cm] (stat) at (\xP,\yC) {statistics};
  \node[dot] (fork) at (\xP,{(\yB+\yC)/2}) {};
  \draw[spine] (ann) -- (fork);
  \draw[flow] (fork) -- (stat);
  \draw[flow] (fork) -| ([xshift=0.65cm]sift.north);
  \node[check=3.5cm] (test) at (\xP,\yD) {statistics within an acceptance set fixed beforehand?};
  \draw[abort] ([xshift=0.1cm]test.south) |- ++(0.25,-0.17) node[right, text=figMuted, inner sep=1pt] {if not, abort};
  \draw[flow] (stat) -- (test);
  \node[op=2.6cm] (ec) at (\xP,\yE) {error-correction data (one way)};
  \node[op] (ecB) at (\xB,\yE) {recovers Alice's key};
  \draw[flow] (ec) -- (ecB);
  \node[op=2.6cm] (ev) at (\xP,\yF) {short hash of Alice's key};
  \node[op] (evB) at (\xB,\yF) {same hash from his key?};
  \draw[flow] (ev) -- (evB);
  \draw[abort] ([xshift=-0.45cm]evB.south) |- ++(-0.25,-0.17) node[left, text=figMuted, inner sep=1pt] {if not, abort};
  \node[op=2.6cm] (pa) at (\xP,\yG) {randomly chosen hash function};
  \node[op] (paA) at (\xA,\yG) {hash};
  \node[op] (paB) at (\xB,\yG) {hash};
  \draw[flow] (pa) -- (paA); \draw[flow] (pa) -- (paB);
  \node[op, draw=figAccent, fill=figAccent, text=white] (kA) at (\xA,\yH) {secret key};
  \node[op, draw=figAccent, fill=figAccent, text=white] (kB) at (\xB,\yH) {the same secret key};
  \draw[spine] (send) -- (sift);
  \draw[spine] (sift) -- (paA);
  \draw[spine, -{Stealth[length=4pt]}] (paA) -- (kA);
  \node[dot] at (\xA,\yB) {}; \draw[flow] (\xA,\yB) -- (ann);
  \node[dot] at (\xA,\yE) {}; \draw[flow] (\xA,\yE) -- (ec);
  \node[dot] at (\xA,\yF) {}; \draw[flow] (\xA,\yF) -- (ev);
  \draw[spine, -{Stealth[length=4pt]}] (meas) -- (ecB);
  \draw[spine] (ecB) -- (evB);
  \draw[spine] (evB) -- (paB);
  \draw[spine, -{Stealth[length=4pt]}] (paB) -- (kB);
  \node[dot] at (\xB,\yB) {}; \draw[flow] (\xB,\yB) -- (ann);
\end{tikzpicture}
  \caption{The protocol structure CERTIQS-KEY accepts. The middle lane holds what is public: messages (white) and checks anyone can compute from them (grey); a step that uses a party's own data sits in that party's lane. The figure shows direct reconciliation (Bob error-corrects to Alice's key); CERTIQS-KEY also accepts reverse reconciliation.}
  \label{fig:protocol-model}
\end{figure}
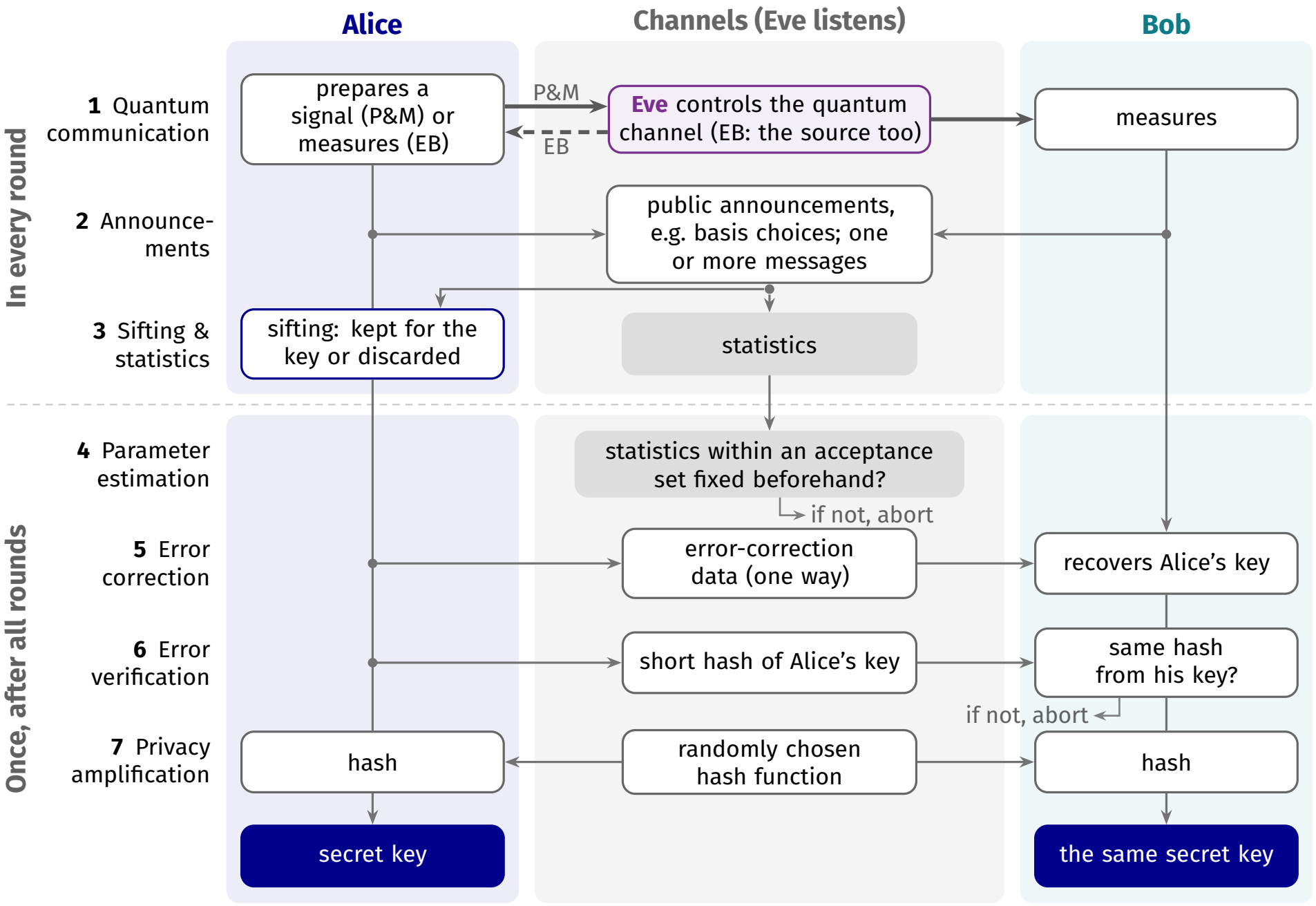

A QKD implementation performs a sequence of steps, including quantum measurements and classical post-processing, before outputting a key to Alice and Bob. In order for a numerical framework to apply to a given QKD implementation, some protocol structure has to be assumed. Unfortunately, to date, no international QKD protocol standard prescribes a fixed protocol structure, and practical implementations can differ. Recommendation ITU-T X.1711 of the International Telecommunication Union presents a framework of QKD protocols in QKD networks \parencite{itu2026x1711} and, while (unlike the efforts described in \cref{box:recent-proofs}) far too generic for a security proof, is likely the closest document to a published international QKD protocol standard at the time of publishing this whitepaper. %
The security-proof literature describes a similar generic structure \parencite[Sec.~3]{tupkary2025survey}. CERTIQS-KEY is compatible with both and supports generic entanglement-based (EB) and prepare-and-measure (P\&M) protocols
with the structure shown in \cref{fig:protocol-model}.

\begin{wpbox}[label=box:recent-proofs]{Recent self-contained protocol descriptions and proofs of decoy-state BB84}
Two recent efforts pair a clear protocol description of decoy-state BB84 with a self-contained security proof, with certification in view. In Japan, the Quantum Forum published a protocol description and security proof with an analytic key rate as a reference for Common Criteria certification of QKD modules, reviewed by an expert committee \parencite{qforum2025pspd,mizutani2025protocol}. \Textcite{tupkary2026decoy} wrote a rigorous and complete proof based on MEAT (which provided significant inspiration and intellectual input to CERTIQS-KEY) within a project commissioned by the German Federal Ministry of Finance, with feedback from the BSI on its drafts \parencite[Acknowledgments]{tupkary2026decoy}. \Textcite{wiesemann2026security} extend this proof to imperfect and imperfectly characterised sources and detectors. These efforts provide a basis for future standardisation (\cref{sec:standards}).
\end{wpbox}

\subsection{Numerical key rates}\label{sec:why-numerical}
In textbooks and introductory quantum information courses, QKD is often presented in significantly idealised settings that are further simplified. These idealisations and simplifications include: the number of sent signals tending towards infinity (`asymptotic rate'), Eve's attack being identical per round (`collective attacks'), and perfect single-photon sources and detectors. Often this results in an asymptotic key rate that is easy to compute and is a function of what is called the `quantum bit error rate' (QBER). However, all of these assumptions introduce significant gaps between what is implemented in the real world and the model of the protocol for which security is established.

With numerical key rates, these gaps can be largely resolved. First, security proofs can do finite-size analysis, which takes into account that the number of signals is finite and the statistical fluctuations that come with this. Second, security proofs can handle security against `coherent attacks', which means Eve can manipulate the signals arbitrarily, only bound by the laws of quantum physics. Finally, one can more accurately model the non-ideal optical devices used in practice. While there exist special cases where all of these relaxations can allow for analytic security proofs using only a few more parameters than QBER, e.g.~\parencite{Tupkary_2025}, generally it becomes intractable to analytically prove security while obtaining near-optimal rates. This holds true quite generically both in the asymptotic \parencite{Coles_2016,lin2019asymptotic} and finite-size \parencite{George_2021} regimes, which limits the practicality of analytic security proofs. For this reason, numerical methods for proving security of QKD \parencite{winick2018reliable, George_2021, kamin2025renyi,he2025qicsquantuminformationconic,navarro2025conic,navarro2026effective,kamin2026infinite} have become critical.

All of these numerical methods then follow the same high-level structure:
\begin{enumerate}
    \item privacy amplification results in a key that is $\varepsilon_{\mathrm{PA}}$-secret (the secrecy part of the security criterion of \Cref{sec:security-definition}) so long as the output key length $\ell$ is bounded above by a function proportional to a worst-case entropic quantity, and
    \item this worst-case entropic quantity can be reduced to an optimisation problem in terms of the single-round description (upper band of \cref{fig:protocol-model}) of the QKD protocol.
\end{enumerate}
Once these steps have been established, the main issue is guaranteeing that numerical methods provide a true lower bound on this optimisation problem. That numerical methods will provide a true lower bound is not a priori guaranteed \cite{Coles_2016,winick2018reliable}. However, if a true lower bound is guaranteed, then the output of the numerical security proof can be used to provide guarantees on the implemented protocol. It is upon this existing numerical approach (also see \cref{box:openqkd}) that CERTIQS-KEY is built.

\begin{wpbox}[label=box:openqkd]{OpenQKDSecurity}
OpenQKDSecurity \parencite{burniston2024openqkd} is an open-source MATLAB package that computes key rates with the numerical framework of \textcite{winick2018reliable}. It splits a numerical security proof into a preset, which sets the parameters and selects the modules, and modules that run in sequence: (1) a description module defines the protocol's measurements, announcements and key map, (2) a channel module produces the statistics, from simulation or from experimental data, (3) a key rate module implements proof techniques such as decoy-state analysis and squashing, and (4) a math solver module computes a lower bound on the relevant quantum relative entropy by convex optimisation. (5) An outer optimiser tunes protocol parameters to maximise the key rate \parencite[Sec.~2.1, Fig.~2.2, Table~2.1]{burniston-2024}. Each module calls for a different kind of expertise, so that \enquote{no single person must be an expert in all areas} \parencite[Ch.~1]{burniston-2024}. OpenQKDSecurity welcomes solver modules from others and, besides its own Frank--Wolfe implementation, already provides an interface to the interior-point solver of \textcite{hu2022robust}. In our view, OpenQKDSecurity was the only openly available general-purpose package covering this whole pipeline when the CERTIQS-KEY project underlying this whitepaper began. CERTIQS-KEY in many ways builds on its structure and approach (\cref{sec:prior-work}).
\end{wpbox}

\section{CERTIQS-KEY and the agentic workflow}\label{sec:experiment}

\subsection{Architecture and software features}\label{sec:software}

The idea behind the architecture is that a key rate engine can be both general and accessible if the protocol and devices are inputs, the proof is split into modules with stated inputs, outputs and assumptions, and every result lists the assumptions it depends on, as the contracts state them. This subsection describes how CERTIQS-KEY attempts this: what its code does, and what its module contracts state. Whether the contracts and code are correct is the open question of \cref{sec:trust}; this subsection reports what they claim. CERTIQS-KEY computes fixed-length, finite-size key rates based on the marginal-constrained entropy accumulation theorem (MEAT) of \textcite{arqand2025meat}.

\paragraph{Module structure and user$\leftrightarrow$backend separation}

CERTIQS-KEY is separated into seven modules as seen in \cref{fig:architecture}. Each consists of a contract, holding mathematical claims, and the code that
implements it.
Two modules describe the devices: the transmitter module models Alice's
source, and the receiver module turns a description of passive optics and threshold
detectors into the measurement (POVM) it performs, building on the description of passive optics of \textcite{kamin2024improved}. The reductions module replaces
these physical, infinite-dimensional devices with finite-dimensional models that may decrease the resulting key length but do not compromise security.\footnote{Concretely, it uses the flag-state squasher of \textcite{zhang2021security}, its weight-preserving variant by \textcite{nahar2024postselection}, and the noise channel of \textcite{nahar2025imperfect}.}
The protocol compiler combines the reduced devices with
the protocol's announcements, sifting and key map into one finite
description. The protocol structure, from the post-processing steps to source replacement and decoy-state tagging, follows the decoy-state BB84 proof of \textcite{tupkary2026decoy}. The statistics module builds the acceptance test (the parameter
estimation step of \cref{fig:protocol-model}) from the expected honest behaviour. The MEAT core turns the finite protocol description and the acceptance test into a key length, applying MEAT as in the decoy-state BB84 proof of \textcite{tupkary2026decoy} and evaluating the resulting bound with the numerical method of \textcite[Sec.~V]{kamin2025renyi}. (The foundations module provides the number model and the
quantum-information tools the others share.) Submodules, such as decoy
states, detector imperfections or one particular squasher, are self-contained
additions that a protocol uses only where it needs them.

We intentionally designed CERTIQS-KEY so that a key rate user never (accidentally) edits proof-critical code. A user of CERTIQS-KEY provides two things: an instance and the run parameters. The instance declares the protocol,
source, receivers, channel, and honest model. The run parameters include the number of rounds, the security parameters, and the error-correction leakage
$\lambda_{\mathrm{EC}}$. CERTIQS-KEY then provides a Python
interface and an MCP server (explained in \cref{sec:use}) to pass these specifications into the key rate calculation. Specifying the protocol is therefore meant to be an input step that does not require editing the proof-critical backend.
Here, \enquote{AI} plays two separate roles, neither of them inside the key rate calculation: development agents wrote and checked the backend (\cref{sec:workflow}), and a user may have their own coding agent fill in the input (\cref{sec:use}). The calculation itself is deterministic code, i.e.\ no LLM is called during a key rate calculation.

The CERTIQS-KEY backend, prior to a run, compiles the instance into a finite description
the MEAT core module reads: a short list of systems, measurements, announcements
and constraints, and checks a fixed set of admissibility conditions on it (\cref{fig:protocol-declaration}).
This is different from existing codebases where, even if the user were not to change the equivalent of the MEAT core module,
the functions of the protocol compiler, transmitter, receiver and reductions modules would largely have to be performed by hand prior to obtaining key rates --- while there are ongoing efforts to add such features to e.g.~OpenQKDSecurity, progress on this front thus far has been partial.

We structured CERTIQS-KEY with future formal verification in mind. The claim files of the module contracts provide an informal blueprint in the style of past Lean formalisation
projects \parencite{massot2021leanblueprint}. Each already has a (currently empty) header field for a formal counterpart (e.g.\ a Lean formalisation). The structure is meant to ease later formal verification, which would shrink what a human has to
review to the interfaces and the key rate report (\cref{sec:certification}).

\paragraph{Features}

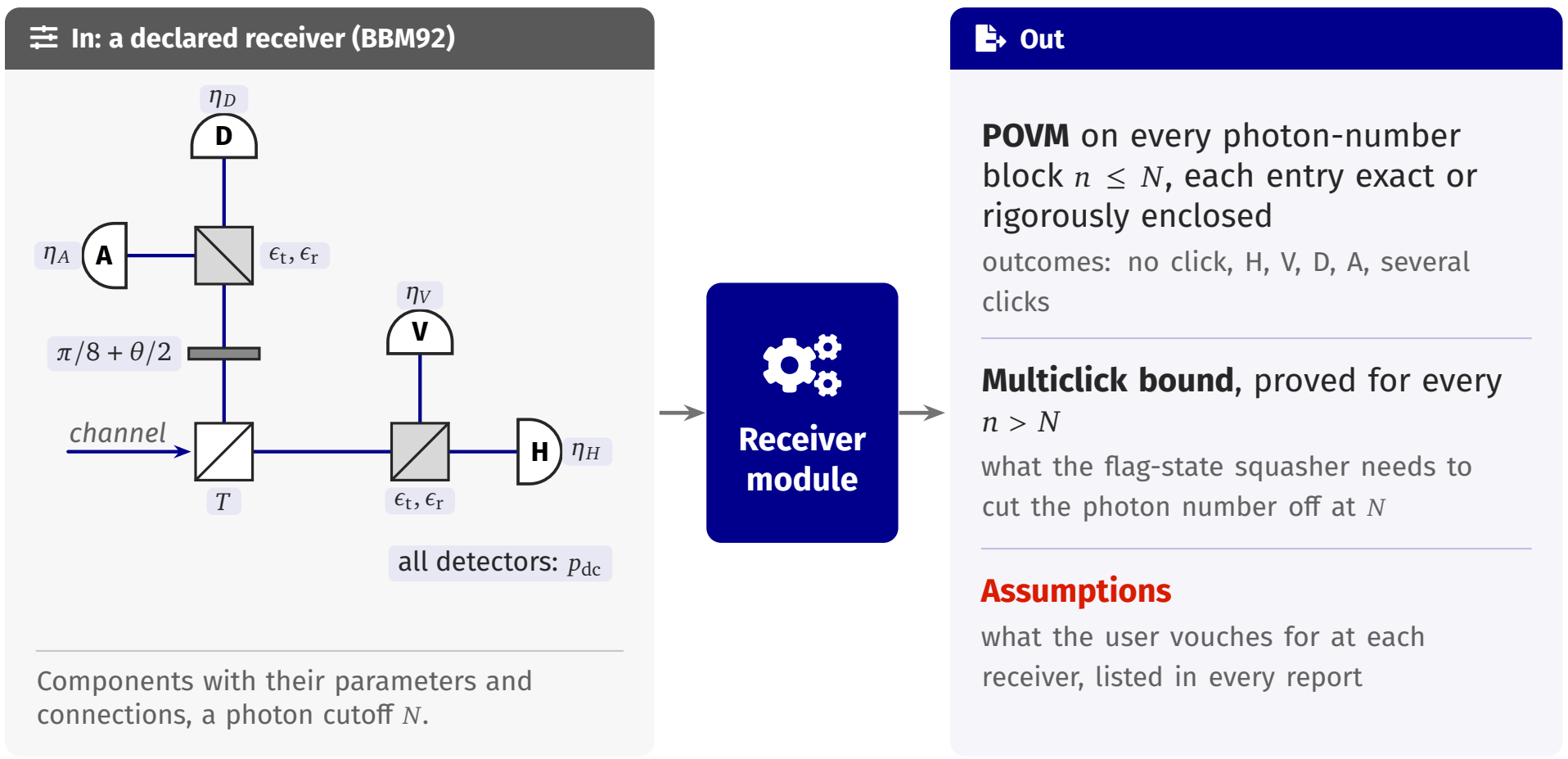
\begin{figure}[!htb]
  \centering
  \newsavebox{\rxoptics}%
\sbox{\rxoptics}{\begin{tikzpicture}[x=0.72cm, y=0.72cm, font=\sffamily\figsmall, line cap=round,
    beam/.style={figAccent, line width=0.8pt},
    comp/.style={draw=figInk, line width=0.6pt},
  ]
  \def\sym{0.46}%
  \def\det{0.26}%
  \draw[beam, -{Stealth[length=4pt]}] (-1.75,0) -- ([xshift=-\sym cm/2-1pt]0,0);
  \draw[beam] (0,0) -- (3.3,0);
  \draw[beam] (0,0) -- (0,3.3);
  \draw[beam] (2.2,0) -- (2.2,1.1);
  \draw[beam] (0,2.2) -- (-1.1,2.2);
  \node[anchor=south west, inner xsep=0pt, inner ysep=2pt, font=\sffamily\figsmall\itshape,
    text=figMuted] at (-1.75,0) {channel};
  \foreach \p/\f/\d in {{0,0}/white/1, {2.2,0}/figInk!18/1, {0,2.2}/figInk!18/2} {
    \filldraw[comp, fill=\f] ($(\p)+(-\sym cm/2,-\sym cm/2)$) rectangle ($(\p)+(\sym cm/2,\sym cm/2)$);
    \ifnum\d=1 \draw[comp] ($(\p)+(-\sym cm/2,-\sym cm/2)$) -- ($(\p)+(\sym cm/2,\sym cm/2)$);
    \else \draw[comp] ($(\p)+(-\sym cm/2,\sym cm/2)$) -- ($(\p)+(\sym cm/2,-\sym cm/2)$);\fi}
  \filldraw[comp, fill=figInk!55] ($(0,1.1)+(-\sym cm*0.62,-0.045cm)$) rectangle ($(0,1.1)+(\sym cm*0.62,0.045cm)$);
  \foreach \p/\r/\l in {{3.3,0}/0/H, {2.2,1.1}/90/V, {0,3.3}/90/D, {-1.1,2.2}/180/A} {
    \begin{scope}[shift={(\p)}, rotate=\r]
      \filldraw[draw=figInk, line width=0.7pt, fill=white] (0,-\det cm) -- (0.35*\det cm,-\det cm)
        arc[start angle=-90, end angle=90, radius=\det cm] -- (0,\det cm) -- cycle;
      \node[inner sep=0pt, font=\sffamily\figsmall\bfseries] at (0.68*\det cm,0) {\l};
    \end{scope}}
  \node[fig chip, anchor=west] (tH) at ($(3.3,0)+(1.35*\det cm,0)$) {$\eta_H$};
  \node[fig chip, anchor=south] at ($(2.2,1.1)+(0,1.35*\det cm)$) {$\eta_V$};
  \node[fig chip, anchor=south] at ($(0,3.3)+(0,1.35*\det cm)$) {$\eta_D$};
  \node[fig chip, anchor=east] at ($(-1.1,2.2)+(-1.35*\det cm,0)$) {$\eta_A$};
  \node[fig chip, anchor=north] at ($(0,0)+(0,-\sym cm/2-1.5pt)$) {$T$};
  \node[fig chip, anchor=north] at ($(2.2,0)+(0,-\sym cm/2-1.5pt)$) {$\epsilon_{\mathrm{t}}, \epsilon_{\mathrm{r}}$};
  \node[fig chip, anchor=west] at ($(0,2.2)+(\sym cm/2+1.5pt,0)$) {$\epsilon_{\mathrm{t}}, \epsilon_{\mathrm{r}}$};
  \node[fig chip, anchor=east] at ($(0,1.1)+(-\sym cm*0.62-1.5pt,0)$) {$\pi/8+\theta/2$};
  \node[fig chip, anchor=north east] at ([yshift=-\sym cm/2-0.52cm]tH.east |- 0,0)
    {all detectors: $p_{\mathrm{dc}}$};
\end{tikzpicture}}%
\def\wIn{5.25}\def\gapA{0.42}\def\wMod{1.55}\def\wOut{4.95}\def\hC{5.6}\def\band{0.5}
\pgfmathsetmacro\xMod{\wIn+\gapA}
\pgfmathsetmacro\xOut{\wIn+2*\gapA+\wMod}
\pgfmathsetmacro\xEnd{\xOut+\wOut}
\begin{tikzpicture}[font=\sffamily\figmain, text=figInk,
    every node/.style={execute at begin node={\hyphenpenalty=10000}},
    head/.style={font=\sffamily\figsmall\bfseries, anchor=west, inner sep=0pt, text=white},
    item/.style={align=left, text width=\wOut cm-0.75cm, inner sep=0pt, anchor=north west},
    sub/.style={font=\sffamily\figsmall, text=figMuted},
  ]
  \node[item] (o1) at (\xOut+0.25,-\band-0.42)
    {\textbf{POVM} on every photon-number block $n\le N$, each entry exact or rigorously enclosed\\[1pt]
     {\figsmall\color{figMuted}outcomes: no click, H, V, D, A, several clicks}};
  \node[item] (o2) at ([yshift=-0.42cm]o1.south west)
    {\textbf{Multiclick bound}, proved for every \mbox{$n>N$}\\[1pt]
     {\figsmall\color{figMuted}what the flag-state squasher needs to cut the photon number off at $N$}};
  \node[item] (o3) at ([yshift=-0.42cm]o2.south west)
    {{\color{figVouch}\textbf{Assumptions}}\\[1pt]
     {\figsmall\color{figMuted}what the user vouches for at each receiver, listed in every report}};
  \foreach \o in {o1,o2} \draw[figAccent!25, fig hair] ([yshift=-0.21cm]\o.south west) -- ++(\wOut-0.5,0);
  \node[inner sep=0pt, anchor=north] (opt) at (\wIn/2,-\band-0.12) {\usebox{\rxoptics}};
  \node[sub, align=left, text width=\wIn cm-0.5cm, anchor=north west, inner sep=0pt,
    text opacity=0] (foot0) at ([yshift=-0.4cm]0.25,0 |- opt.south)
    {Components from a catalogue, with their parameters and connections; a photon cutoff $N$.};
  \path let \p1=(o3.south), \p2=(foot0.south) in
    \pgfextra{\pgfmathsetmacro\yb{min(-\hC*28.45274, min(\y1, \y2) - 8)}\global\let\yb\yb};
  \begin{pgfonlayer}{background}
    \fill[figPanel, rounded corners=\figradius] (0,0) rectangle (\wIn,\yb pt);
    \fill[figAccentSoft, rounded corners=\figradius] (\xOut,0) rectangle (\xEnd,\yb pt);
    \begin{scope}
      \clip (0,0) rectangle (\xEnd,-\band);
      \fill[figHead, rounded corners=\figradius] (0,0) rectangle (\wIn,-\band-0.3);
      \fill[figAccent, rounded corners=\figradius] (\xOut,0) rectangle (\xEnd,-\band-0.3);
    \end{scope}
  \end{pgfonlayer}
  \node[head] at (0.2,-\band/2) {\faSlidersH\enspace In: a declared receiver (BBM92)};
  \node[head] at (\xOut+0.2,-\band/2) {\faFileExport\enspace Out};
  \node[sub, align=left, text width=\wIn cm-0.5cm, anchor=south west, inner sep=0pt] (foot)
    at (0.25,\yb pt+6pt)
    {Components with their parameters and connections, a photon cutoff $N$.};
  \draw[figRule, fig hair] (0.25,0 |- foot.north) ++(0,0.14) -- ++(\wIn-0.5,0);
  \coordinate (mc) at ({\xMod+\wMod/2}, {(\yb pt - \band cm)/2});
  \node[fill=figAccent, text=white, rounded corners=\figradius, minimum width=\wMod cm,
    minimum height=2.1cm, align=center, font=\sffamily\figmain\bfseries] (mod) at (mc)
    {{\Large\faCogs}\\[5pt]Receiver\\module};
  \draw[fig flow] (\wIn+0.04,0 |- mc) -- (mod.west);
  \draw[fig flow] (mod.east) -- (\xOut-0.04,0 |- mc);
\end{tikzpicture}
  \caption{\captionbackend{}The receiver module applied to one receiver of the BBM92 example. Left: the input, a
  receiver declared by its optics, with symbols of its parameters (for Alice, the
  half-wave plate error $\theta=0$). Right: the output of the module.}
  \label{fig:receiver-module}
\end{figure}

The aim is an interface (see use-flow in \cref{fig:use-flow}) that covers generic discrete-variable protocols without the user ever editing proof-critical backend code and mathematics.
Today, it covers the protocols we have incorporated: polarisation-encoded BBM92, BB84 and decoy-state BB84 with weak coherent pulses, with the receiver either modelled as perfect or made up of generic passive optical elements and threshold detectors similar to \cref{fig:receiver-module}. The MEAT core module is protocol agnostic within the limits of its input format (\cref{fig:protocol-declaration}). The receiver, transmitter, reductions and protocol compiler modules, by contrast, would likely need new claims and code for protocols that differ significantly from those already integrated.
The deep dive into the receiver module below provides more details on what measurement models CERTIQS-KEY currently supports.

\begin{examplebox}{Module deep dive: the receiver}
\setlength{\parskip}{4pt}%
For a concrete example, we consider the receiver module in more detail.
The receiver is one place where a vendor's device data would enter the proof. The general structure of the receiver module is the same as all other modules: declared inputs,
outputs with stated guarantees, and a list of assumptions required for the
outputs and their guarantees to hold.

\textit{Inputs:} Instead of having to supply the matrices (\enquote{POVMs}) that model the quantum measurements as inputs, CERTIQS-KEY allows users to input a graph of the passive linear optics and threshold
detectors on the receiver's side. For the passive linear optics, the supported \claimlink{receiver/component-catalogue/def:catalogue-entries}{\emph{catalogue}} is: beamsplitters, polarising beamsplitters, wave plates, rotators,
mirrors, phase shifters, loss, polarisers, mode routing, and user-provided custom elements. Each threshold detector must also be specified in terms of its efficiency and a
dark-click probability. For example, for our implementation of BBM92 (\cref{fig:receiver-module}), the input is a graph of a beamsplitter, a half-wave plate, two polarising beamsplitters, and four threshold detectors. Alternatively, a user who has characterised a device can input a custom matrix representing its linear optics (building on \textcite[Sec.~VII\,D]{kamin2024improved}).

\textit{Outputs:} Extending the mode-transformation description and multiclick bounds of \textcite[Sec.~VII]{kamin2024improved} to a general framework, the receiver module computes the POVM elements for each click pattern (no click, a single click in H, V,
D or A, or several clicks) on every photon-number block up to a specified
cutoff $N$. Above the cutoff, it
calculates a lower bound on the probability that several detectors click, which is needed in the reductions module to cut off at a lower photon number without compromising security (through constructions called \emph{flag-state squashers} \parencite{zhang2021security}).

Due to the modular structure of CERTIQS-KEY, a knowledgeable user could in principle bypass this module, do the receiver POVM calculations and reductions themselves, and then directly start at the protocol compiler module.

\textit{Assumptions:} The output of the receiver module depends on multiple assumptions which a user of CERTIQS-KEY must vouch for, among them:
\begin{itemize}[nosep]
  \item \claimlink{receiver/ass:trust}{\textbf{Trusted receiver}}: the declared receiver
    describes the physical one exactly and is under the party's control;
  \item \claimlink{receiver/ass:exact}{\textbf{Exact characterisation}}: every parameter is
    exact, without an error bar (a problematic current limitation, see~\cref{sec:limitations});
  \item \claimlink{receiver/ass:passive}{\textbf{Passive optics}}: the optics are
    passive and linear;
  \item \claimlink{receiver/ass:modes}{\textbf{Declared optical modes}}: every optical path
    into a detector is a declared mode (which, for example,
    wavelength-shifted attacks violate in practice);
  \item \claimlink{receiver/ass:thresh}{\textbf{Ideal threshold detectors}}: apart from
    detection efficiency and dark count, the detectors are ideal threshold
    detectors, without dead time, afterpulsing or timing jitter.
\end{itemize}
Each of these assumptions appears in the key rate report every time the receiver module is used.
\end{examplebox}

For a concrete example, \cref{fig:demo-keyrate} shows key rates for BBM92 (entanglement-based QKD). To calculate key rates for BBM92, the BBM92 \emph{instance}, containing everything specific to the protocol, is specified as input to CERTIQS-KEY: an
untrusted source emits photon pairs, and each party measures one photon in a
passive receiver of four threshold detectors.

With every run, CERTIQS-KEY creates a run record and a key rate report (\cref{fig:report-excerpts}). The key rate report lists the assumptions beneath the result, computed from
the declared dependencies of the claims used in the run
(\cref{sec:workflow}, \cref{fig:claim-anatomy}). In addition, the report documents the device model (including the receiver and transmitter, but also the protocol's processing steps) and all input parameters for the run.
The key rate report also differentiates what the user inputs from engine-derived results, and links each statement to
its place in the module contracts.
It thereby states what the user is responsible for: vouching that the
listed assumptions hold for the actual devices.

\paragraph{Numerical rigour \captionbackend{}}
Our aim is a reported key rate that remains a lower bound regardless of how well the optimiser performs or how the floating-point arithmetic rounds.
Our approach to numerical key rates is based on that of \textcite[Fig.~1]{winick2018reliable}, following ideas established by \textcite{frank1956algorithm}. It splits
the calculation into two steps. An optimiser first attempts to find a near-\enquote{optimal attack} over all adversaries allowed by quantum physics. The convex objective which bounds the entropic quantity in \cref{sec:why-numerical} is then linearised at that attack. In exact arithmetic, the dual
of the linearised problem turns the result into a reliable lower bound,
however good or poor the first step was.

While these methods, in theory, guarantee that the reported key rates are lower bounds of the true key rate, this is not necessarily the case in practice as the optimisation itself is computed in floating point.
Worse, small deviations (such as from rounding) in the device model can have a large impact on the key rate, which may be hard to bound without additional assumptions on the correspondence between the device model and acceptance statistics.
CERTIQS-KEY labels every reported number with one of three tiers, in increasing strength:
\begin{itemize}[nosep]
  \item An \emph{estimate} is the optimiser's value, which claims neither
    optimality nor a bound (\enquote{minimise and hope for the best}).
  \item A \emph{floating-point bound} is a lower bound given by the formulas proven in the contracts, but evaluated in floating point, so no claim bounds its
    rounding errors. In our view, while some prior work partially accounted
    for numerical imprecision \parencite{winick2018reliable,hu2022robust},
    it remained at this tier, or bounded the rounding errors of only the asymptotic
    entropy bound \parencite[Sec.~2.4]{temesi2026certified}.
  \item A \emph{reliable bound} is that same bound computed again with
    every arithmetic step, from the declared data to the key length, in exact
    rational arithmetic where possible and otherwise enclosed (in a
    ball with a rigorous error radius).
    This is the tier that CERTIQS-KEY computes by default, although we stress again that it has only been partially reviewed at this point and rests on the AI-written contracts and code being correct.
    This recomputation of a reliable bound follows the idea of a posteriori
    certification \parencite{rump2010verification}, i.e.,
    \emph{search fast (but without guarantees), certify after}.
\end{itemize}
Concretely, the optimiser
runs in fast floating point, and only a few points that determine the key
length are recomputed in interval arithmetic so that the recomputation takes only a small fraction of the run's computational cost.

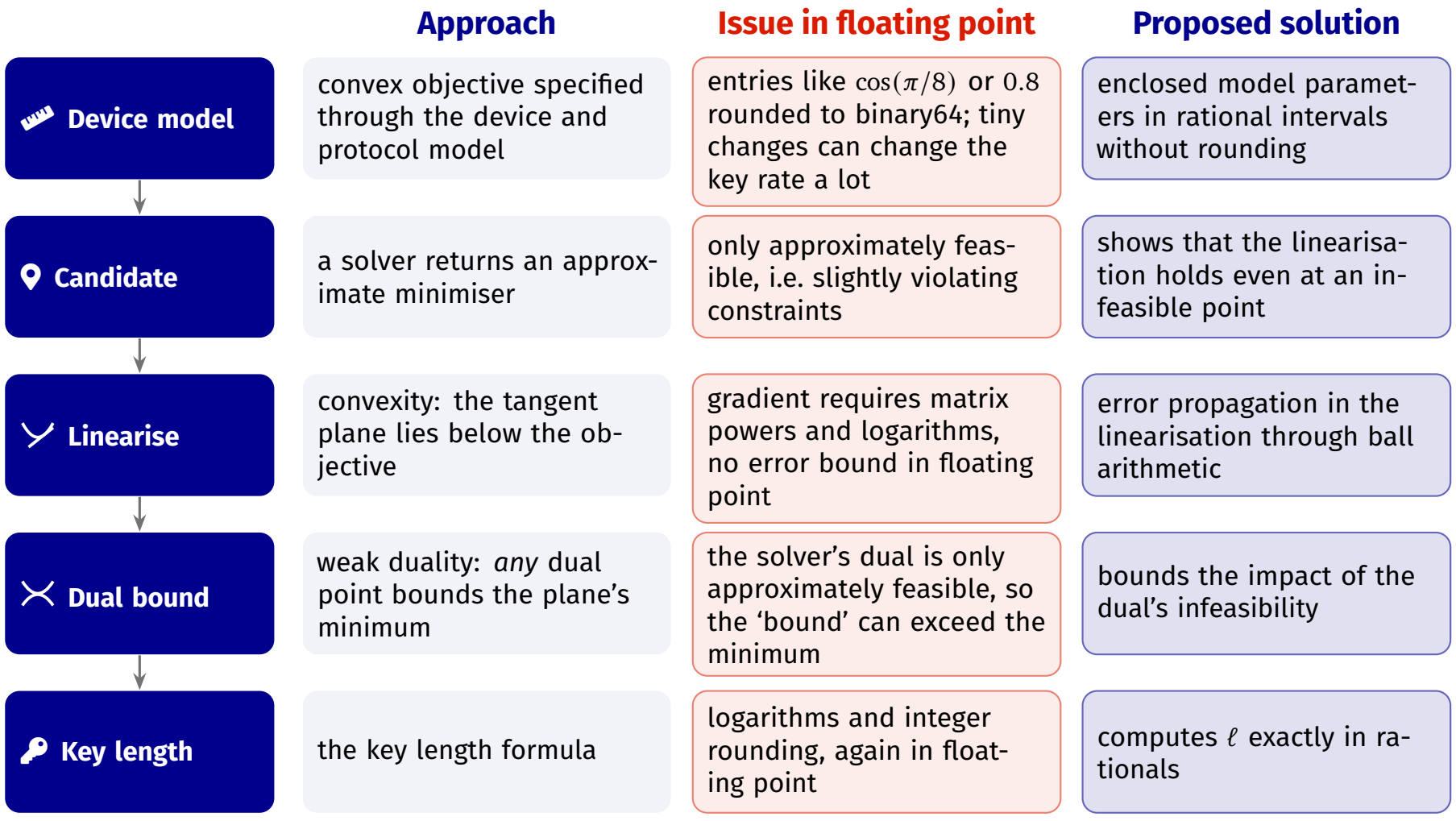
\begin{figure}[!htb]
  \centering
  \newsavebox{\cptangentbox}
\sbox{\cptangentbox}{\tikz[scale=0.3, baseline=-0.3em, line width=0.7pt, white]{
  \draw[domain=-0.42:0.42, samples=30] plot (\x, {2.2*\x*\x-0.15});
  \draw (-0.25,-0.42) -- (0.42,0.11); \fill (0.18,-0.079) circle (1pt);}}
\newsavebox{\cpdualbox}
\sbox{\cpdualbox}{\tikz[scale=0.3, baseline=-0.3em, line width=0.7pt, white]{
  \draw (-0.42,0.32) .. controls (-0.15,-0.12) and (0.15,-0.12) .. (0.42,0.32);
  \draw (-0.42,-0.34) .. controls (-0.15,0.06) and (0.15,0.06) .. (0.42,-0.34);
  \fill (0,-0.03) circle (1pt);}}
\begin{tikzpicture}[
    font=\sffamily\figsmall,
    hd/.style={fill=figAccent, text=white, rounded corners=\figradius, font=\sffamily\figsmall\bfseries,
      minimum height=1.0cm, text width=1.95cm, align=left, inner xsep=1.3mm, anchor=north},
    card/.style={rounded corners=\figradius, text width=2.78cm, align=left, inner xsep=1.2mm,
      inner ysep=1mm, minimum height=1.0cm, anchor=north},
    app/.style={card, fill=figAccent!5},
    iss/.style={card, fill=figVouchSoft, draw=figVouch!55, fig hair},
    sol/.style={card, fill=figAccentTint, draw=figAccent!60, fig hair},
    col/.style={font=\sffamily\figmain\bfseries, anchor=south, inner sep=0pt},
  ]
  \def\dy{1.3}\def\xa{3.95}\def\xi{7.15}\def\xs{10.35}
  \foreach \ic/\t [count=\i] in {\faRuler/Device model, \faMapMarker*/Candidate,
      \usebox{\cptangentbox}/Linearise, \usebox{\cpdualbox}/Dual bound, \faKey/Key length}
    {\node[hd] (h\i) at (1.1,{-(\i-1)*\dy}) {\ic\enspace\t};}
  \foreach \i [evaluate=\i as \j using int(\i+1)] in {1,...,4}
    {\draw[fig use] (h\i.south) -- (h\j.north);}
  \foreach \t [count=\i] in {
      {convex objective specified through the device and protocol model},
      {a solver returns an approximate minimiser},
      {convexity: the tangent plane lies below the objective},
      {weak duality: \emph{any} dual point bounds the plane's minimum},
      {the key length formula}}
    {\node[app] (a\i) at (\xa,{-(\i-1)*\dy}) {\t};}
  \foreach \t [count=\i] in {
      {entries like $\cos(\pi/8)$ or $0.8$ rounded to binary64; tiny changes can change the key rate a lot},
      {only approximately feasible, i.e.\ slightly violating constraints},
      {gradient requires matrix powers and logarithms, no error bound in floating point},
      {the solver's dual is only approximately feasible, so the \enquote{bound} can exceed the minimum},
      {logarithms and integer rounding, again in floating point}}
    {\node[iss] (i\i) at (\xi,{-(\i-1)*\dy}) {\t};}
  \foreach \t [count=\i] in {
      {enclosed model parameters in rational intervals without rounding},
      {shows that the linearisation holds even at an infeasible point},
      {error propagation in the linearisation through ball arithmetic},
      {bounds the impact of the dual's infeasibility},
      {computes $\ell$ exactly in rationals}}
    {\node[sol] (s\i) at (\xs,{-(\i-1)*\dy}) {\t};}
  \node[col, text=figAccent] at ([yshift=0.12cm]a1.north) {Approach};
  \node[col, text=figVouch] at ([yshift=0.12cm]i1.north) {Issue in floating point};
  \node[col, text=figAccent] at ([yshift=0.12cm]s1.north) {Proposed solution};
\end{tikzpicture}
  \caption{\captionbackend{}Sketch of the interval recomputation. Approach: the steps of
  \textcite{winick2018reliable}. Issue: where floating point can push each
  step above the true key rate. Proposed solution: how the interval recomputation of CERTIQS-KEY attempts to address each issue. The reliable bound covers
  the arithmetic only: the modelling assumptions remain, and so does the code implementation review, including that of the ball-arithmetic library used \parencite{johansson2017arb}.}
  \label{fig:certified-path}
\end{figure}

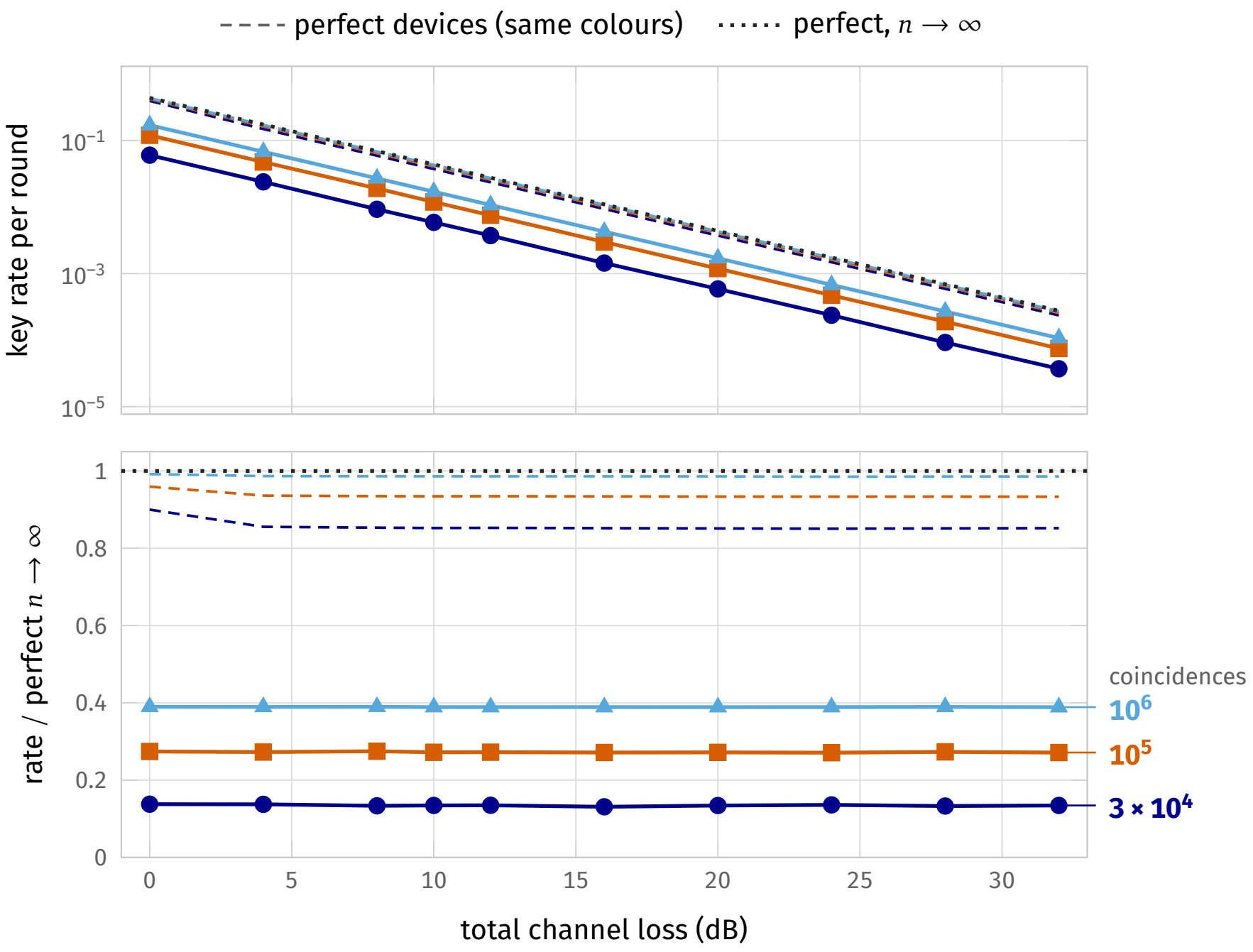
\begin{figure}[!htb]
  \centering
  \begin{tikzpicture}[font=\sffamily\figplot]
\begin{axis}[name=p0, scale only axis, fig axis, clip=false, fig log y, xlabel={}, ylabel={key rate per round}, width=9.0cm, height=3.24cm, xmin=-1.0, xmax=33.0, ymode=log, ymin=7.734053497942388e-06, ymajorgrids, xmajorgrids, xticklabels={}, legend columns=2, legend style={at={(0.5,1.03)}, anchor=south, /tikz/every even column/.append style={column sep=7pt}}, legend cell align=left]
\addplot[cqSeries1, solid, line width=1.0pt, mark=*, mark size=1.8pt, mark options={solid}, forget plot] table[row sep=newline] {
x y
0.0 0.06027450980392157
4.0 0.02393076923076923
8.0 0.009265625
10.0 0.005888235294117647
12.0 0.0037246913580246915
16.0 0.00144
20.0 0.0005876470588235294
24.0 0.00023676923076923077
28.0 9.221875e-05
32.0 3.712345679012346e-05
};
\addplot[cqSeries2, solid, line width=1.0pt, mark=square*, mark size=1.8pt, mark options={solid}, forget plot] table[row sep=newline] {
x y
0.0 0.1199470588235294
4.0 0.0474953488372093
8.0 0.019054545454545456
10.0 0.011904117647058824
12.0 0.007518888888888889
16.0 0.002983529411764706
20.0 0.001189235294117647
24.0 0.000472046511627907
28.0 0.00018939090909090908
32.0 7.49074074074074e-05
};
\addplot[cqSeries3, solid, line width=1.0pt, mark=triangle*, mark size=1.8pt, mark options={solid}, forget plot] table[row sep=newline] {
x y
0.0 0.17052235294117646
4.0 0.06785116279069768
8.0 0.027025727272727274
10.0 0.01702164705882353
12.0 0.010739
16.0 0.004275426470588236
20.0 0.0017016117647058824
24.0 0.0006776627906976744
28.0 0.0002701045454545455
32.0 0.0001073362962962963
};
\addplot[cqSeries1, densely dashed, line width=0.7pt, forget plot] table[row sep=newline] {
x y
0.0 0.3937333333333333
4.0 0.149
8.0 0.05916842105263158
10.0 0.03729
12.0 0.023541666666666666
16.0 0.0093625
20.0 0.0037243333333333334
24.0 0.0014816
28.0 0.0005903684210526315
32.0 0.00023520833333333334
};
\addplot[cqSeries2, densely dashed, line width=0.7pt, forget plot] table[row sep=newline] {
x y
0.0 0.41979
4.0 0.163064
8.0 0.06481428571428571
10.0 0.040881
12.0 0.025800625
16.0 0.010266
20.0 0.0040848
24.0 0.00162596
28.0 0.0006473968253968254
32.0 0.00025764375
};
\addplot[cqSeries3, densely dashed, line width=0.7pt, forget plot] table[row sep=newline] {
x y
0.0 0.433993
4.0 0.1718676
8.0 0.06838746031746032
10.0 0.0431441
12.0 0.0272218125
16.0 0.010836225
20.0 0.00431367
24.0 0.00171572
28.0 0.0006834539682539682
32.0 0.000272129375
};
\addplot[cqInk, dotted, line width=1.0pt, forget plot] table[row sep=newline] {
x y
0.0 0.4375
1.0 0.3475186026918732
2.0 0.27604383821008455
3.0 0.21926941471193162
4.0 0.17417188711715503
5.0 0.1383496476323666
6.0 0.10989503137854413
7.0 0.08729272627988849
8.0 0.06933907717017371
9.0 0.05507798676599482
10.0 0.043750000000000004
11.0 0.03475186026918731
12.0 0.02760438382100846
13.0 0.02192694147119316
14.0 0.01741718871171551
15.0 0.01383496476323666
16.0 0.01098950313785441
17.0 0.00872927262798885
18.0 0.006933907717017371
19.0 0.0055077986765994826
20.0 0.004375
21.0 0.003475186026918731
22.0 0.0027604383821008445
23.0 0.002192694147119317
24.0 0.0017417188711715509
25.0 0.001383496476323666
26.0 0.001098950313785441
27.0 0.0008729272627988846
28.0 0.0006933907717017375
29.0 0.0005507798676599483
30.0 0.0004375
31.0 0.0003475186026918731
32.0 0.0002760438382100844
};
\addlegendimage{cqMuted, densely dashed, line width=0.7pt}
\addlegendentry{perfect devices (same colours)}
\addlegendimage{cqInk, dotted, line width=1.0pt}
\addlegendentry{perfect{,} $n \rightarrow \infty$}
\end{axis}
\begin{axis}[name=p1, at={(p0.south west)}, anchor=north west, yshift=-0.35cm, scale only axis, fig axis, clip=false, xlabel={total channel loss (dB)}, ylabel={rate $/$ perfect $n \rightarrow \infty$}, width=9.0cm, height=3.78cm, xmin=-1.0, xmax=33.0, ymin=0, ymax=1.05, ytick={0,0.2,0.4,0.6,0.8,1}, ymajorgrids, xmajorgrids]
\addplot[cqSeries1, densely dashed, line width=0.7pt, forget plot] table[row sep=newline] {
x y
0.0 0.8999619047619047
4.0 0.8554767503884056
8.0 0.8533199959875288
10.0 0.852342857142857
12.0 0.8528234797528847
16.0 0.8519493449844843
20.0 0.8512761904761904
24.0 0.850653928439907
28.0 0.8514223799139037
32.0 0.8520687687088562
};
\addplot[cqSeries2, densely dashed, line width=0.7pt, forget plot] table[row sep=newline] {
x y
0.0 0.95952
4.0 0.9362245692975502
8.0 0.934743990826657
10.0 0.9344228571428571
12.0 0.9346567982569602
16.0 0.9341641629490752
20.0 0.9336685714285714
24.0 0.9335375684976722
28.0 0.9336680726338014
32.0 0.9333436010403501
};
\addplot[cqSeries3, densely dashed, line width=0.7pt, forget plot] table[row sep=newline] {
x y
0.0 0.9919840000000001
4.0 0.9867700398996937
8.0 0.9862758938891283
10.0 0.986150857142857
12.0 0.9861409215474934
16.0 0.9860523141099593
20.0 0.9859817142857142
24.0 0.9850728658901979
28.0 0.9856692591633689
32.0 0.9858194146427376
};
\addplot[cqSeries1, solid, line width=1.0pt, mark=*, mark size=1.8pt, mark options={solid}, forget plot] table[row sep=newline] {
x y
0.0 0.1377703081232493
4.0 0.13739742748881414
8.0 0.13362775188455522
10.0 0.13458823529411765
12.0 0.13493115376804737
16.0 0.13103413156503685
20.0 0.13431932773109242
24.0 0.13593998129558657
28.0 0.13299679454007496
32.0 0.13448391759380798
};
\addplot[cqSeries2, solid, line width=1.0pt, mark=square*, mark size=1.8pt, mark options={solid}, forget plot] table[row sep=newline] {
x y
0.0 0.2741647058823529
4.0 0.27269239383771515
8.0 0.27480240914919174
10.0 0.2720941176470588
12.0 0.27238024719706294
16.0 0.27148901768703715
20.0 0.27182521008403354
24.0 0.2710233663084728
28.0 0.273137337299862
32.0 0.2713605487197971
};
\addplot[cqSeries3, solid, line width=1.0pt, mark=triangle*, mark size=1.8pt, mark options={solid}, forget plot] table[row sep=newline] {
x y
0.0 0.3897653781512605
4.0 0.3895643775453742
8.0 0.38976185400333574
10.0 0.3890662184873949
12.0 0.38903241128776905
16.0 0.3890463851692361
20.0 0.3889398319327731
24.0 0.3890770215068353
28.0 0.38954159253035336
32.0 0.38883786355197514
};
\addplot[cqInk, dotted, line width=1.0pt, forget plot] coordinates {(-1.0,1) (33.0,1)};
\draw[cqSeries1, line width=0.5pt] (axis cs:32.0,0.13448391759380798) -- (axis cs:33.0,0.13448391759380798) -- ++(0.08cm,0pt);
\node[anchor=west, inner sep=1pt, font=\sffamily\figplot\bfseries, text=cqSeries1] at ([xshift=0.16cm]axis cs:33.0,0.13448391759380798) {3\,\texttimes\,10\textsuperscript{4}};
\draw[cqSeries2, line width=0.5pt] (axis cs:32.0,0.2713605487197971) -- (axis cs:33.0,0.2713605487197971) -- ++(0.08cm,0pt);
\node[anchor=west, inner sep=1pt, font=\sffamily\figplot\bfseries, text=cqSeries2] at ([xshift=0.16cm]axis cs:33.0,0.2713605487197971) {10\textsuperscript{5}};
\draw[cqSeries3, line width=0.5pt] (axis cs:32.0,0.38883786355197514) -- (axis cs:33.0,0.38883786355197514) -- ++(0.08cm,0pt);
\node[anchor=west, inner sep=1pt, font=\sffamily\figplot\bfseries, text=cqSeries3] at ([xshift=0.16cm]axis cs:33.0,0.38883786355197514) {10\textsuperscript{6}};
\node[anchor=south west, inner sep=1pt, font=\sffamily\figsmall, text=cqMuted] at ([xshift=0.16cm, yshift=0.17cm]axis cs:33.0,0.38883786355197514) {coincidences};
\end{axis}
\end{tikzpicture}
  \caption{\captioninterface{}Key rate of BBM92 against channel loss, from the
  example setup of \cref{sec:use}. Each colour is a block size, the number of
  rounds chosen so that $3\times10^{4}$, $10^{5}$ or $10^{6}$ coincidences are
  expected (as in \cref{fig:receiver-ladder}). Solid lines are
  realistic devices, dashed lines perfect ones at the same channel, and the
  dotted line the perfect devices' rate for infinitely many rounds. Bottom:
  each rate relative to that limit. The share reached hardly changes with the
  loss. The asymptotic rate per round is
  $(1-\gamma)\,\eta\,\tfrac{1}{2}\,\bigl[1-(1+f_{\mathrm{EC}})\,h(Q)\bigr]$, with
  test fraction $\gamma=1/8$, transmittance $\eta$, $\tfrac{1}{2}$ for matching
  bases, error-correction efficiency $f_{\mathrm{EC}}$, binary entropy $h$ and
  bit error rate $Q$ (zero for perfect devices).}
  \label{fig:demo-keyrate}
\end{figure}

While a posteriori certification has been used for numerical optimisation in other fields\footnote{For example, for rigorous bounds on the optimal values of semidefinite programs \parencite{jansson2007rigorous} and, recently, to turn floating-point bounds from the NPA hierarchy into exact rational ones \parencite[Sec.~3]{naceur2025certified}.} and fundamentally uses the same ideas as the existing framework by \Textcite{winick2018reliable}, we highlight it in this section for two reasons:
\begin{enumerate}
    \item As far as we are aware, CERTIQS-KEY is the first finite-size QKD key rate calculation engine designed to bound the effect of floating-point imprecision on its key length end to end.
    \item Connecting to the subsequent \cref{sec:workflow} on the workflow and agentic harness, the interval recomputation is an example of the work AI-driven workflows can take on: writing code that carries interval arithmetic and error propagation through every step is well specified but laborious, and would be time-intensive for human experts, even though it matters for QKD security assurance.
\end{enumerate}
For readers familiar with \Textcite{winick2018reliable}, \cref{fig:certified-path} gives a high-level overview of the steps involved in CERTIQS-KEY's interval recomputation.

Because the bound holds however good the optimiser was, the convex solver does not need to be trusted. It proposes candidate points, and by design a
poor solver can loosen the bound but cannot raise it above the true value.
As a consequence, the solver can be
replaced or aggressively optimised, including by AI agents, without touching
the security argument.\footnote{In principle, this step, since it is not trusted, could even call sandboxed LLMs at runtime, e.g.\ to choose a suitable input-dependent solver. CERTIQS-KEY does not currently implement such an approach; its default runs several solvers in turn and keeps
the best bound. In the BBM92 example of \cref{sec:use}, that default runs in seconds, while plain Frank--Wolfe
\parencite{frank1956algorithm} stalls
and, after about 8 to 9 minutes, still falls short of the default run's key by a large margin. We note that the agents' choice and usage of solvers here appears to be somewhat nonstandard, for instance in terms of the way it applied QICS~\cite{he2025qicsquantuminformationconic}. It seems worth investigating whether it was finding improvements over existing approaches, or whether it simply found the minimal viable option.}

\subsection[Workflow and agentic harness]{Workflow and agentic harness\backendpill}\label{sec:workflow}

We propose handling the mathematics of a security proof the way software is handled. A QKD security proof is usually written as a paper, with the code that
evaluates its key rate written afterwards as a companion.
CERTIQS-KEY instead keeps mathematics and code in one
repository: each definition,
assumption, lemma, theorem or requirement on the implementation is a short file
of its own, a \emph{claim}, whose header declares the claims it uses, the
assumptions it rests on, its sources with locators, and the code that
implements it (\cref{fig:claim-anatomy}). The module contract documents are assembled
from these files. Because every dependency is declared, tools (scripts) compute what a
reader of a paper tracks in their head: the assumptions beneath a result, the claims to re-review when one changes,
and whether code exists for each claim marked as implemented. A claim is only as reviewed as the least-reviewed claim beneath it. Deriving thus
takes on the habits of software development: version control, dependency
tracking, automated checks and tests.

The development of the repository proceeds in draft-and-verify loops using various AI sub-agents with distinct instructions:
\begin{itemize}[nosep]
  \item A \emph{drafter agent} writes or amends a batch of claims and proofs.
  \item A \emph{verifier agent} reviews the batch adversarially. It sees only the
    resulting files of the drafter. It can neither edit the files nor see the drafter's reasoning. It grades its findings in the files by severity.
  \item An \emph{orchestrating agent} runs loops of drafter and verifier agents until only
    minor findings remain. The orchestrating agent judges which minor findings are acceptable, and escalates what it cannot resolve to the
    human operator. If convergence to minor findings is not reached after three
    iterations of verifier and drafter, the orchestrator escalates to the human operator.
  \item The same draft-and-verify loop then runs for the code: an \emph{implementer agent} writes code and tests from the claims, and an \emph{implementation reviewer agent} checks them
    against the claims.
  \item The \emph{human operator} accepts each batch, first of claims and then of
    code, and makes the judgement calls escalated to them.
\end{itemize}

To support the LLMs, tools (scripts) check form (e.g. cross-references resolve), generate views and contract documents, and help with mechanical tasks such as checking dependencies or showing version changes.
This design grew out of trial and error.
It was inspired by works such as the blueprints of formalisation projects \parencite{massot2021leanblueprint}, the workflow of the agent-driven formalisation of Fermat's Last Theorem \parencite{anthropic2026flt} and the Prove2Me platform it used \parencite{chen2026prove2me}, and the rapidly evolving capabilities of coding agents.
Many of the lessons learned are documented in CERTIQS-KEY's
\repolink{PRINCIPLES.md}{guiding principles} in an attempt to align the implementing agents.

The human acceptance steps are intended to keep some human review and control over the direction. In practice, acceptance relied heavily on AI-written summaries and spot checks rather than a line-by-line reading of the derivations and code (\cref{sec:trust}).
We experimented with different review surfaces, including dashboards of open decisions and graph representations of claim dependencies (similar to \cref{fig:claim-graph}) to get hold of the large amount of AI-generated derivations and code. However, we consider it an open question what the human review surface \emph{should} be for work such as this (\cref{sec:expertise}).
We note, with some discomfort, that the file
management and tool calling underlying this workflow structurally exclude the
human from the drafting process itself: every mathematical claim in the contracts was drafted by
an AI agent, and the human role is to set the intent and direction, accept and decide.

In our experience, AI agents did quickly and cheaply work that is laborious for people:
bookkeeping, repeated adversarial review, extensive tests (over 8,900 at the
time of writing) and the accounting of numerical imprecision (\cref{fig:certified-path}). Where AI agents still showed significant limits is in restraint and judgement. Process and output can grow quickly if not kept in check, and judgement calls made by AI can easily miss the human intent behind the project.
We discuss this further in \cref{sec:expertise} and also raise the issue of correctness and trust in the result in \cref{sec:trust}.

\subsection[Reviewing and extending the backend]{Reviewing and extending the backend\backendpill}\label{sec:backend}

A protocol within the scope of the existing modules needs no change to the
CERTIQS-KEY backend: it is an input (instance and run parameters). A proof
expert may wish to work on the backend itself, to review it, to extend it to protocols not yet in scope, or to change
claims or code that affect the security claim.

\begin{figure}[!htb]
  \centering
  \def\cgl#1{\edef\cgid{#1}\expandafter\claimlink\expandafter{\cgid}}%
\makebox[\textwidth][c]{%
\begin{tikzpicture}[
    font=\sffamily\figsmall, y=1.12cm,
    box/.style={line width=0.5pt, rounded corners=\figradius, text width=5.0cm,
      align=flush left, inner sep=2pt, minimum height=0.42cm},
    use/.style={box, draw=figAccent, fill=white},
    ass/.style={box, draw=figVouch, fill=figVouch!6},
    eng/.style={box, draw=figInk!53, fill=figInk!5},
    centre/.style={draw=figAccent, line width=0.9pt, fill=figAccent!8, rounded corners=\figradius,
      text width=3.1cm, align=flush center, inner sep=4pt, font=\sffamily\figmain},
    dep/.style={draw=figAccent!60, line width=0.5pt, fill=white, rounded corners=\figradius,
      text width=3.6cm, align=flush center, inner sep=3pt},
    group/.style={font=\sffamily\figsmall\itshape, text=figMuted, anchor=south west,
      inner sep=1pt},
    head/.style={font=\sffamily\figsmall\bfseries, anchor=south west, inner sep=1pt},
    tip/.style={-{Stealth[length=4pt]}},
    trunk/.style={line width=0.5pt, figAccent!70},
    atrunk/.style={line width=0.5pt, figVouch!80, densely dashed},
    u/.style={tip, trunk},
    a/.style={tip, atrunk},
    hid/.style={tip, line width=0.4pt, figInk!41, densely dotted},
    hidn/.style={font=\sffamily\figsmall, text=figMuted, anchor=east, inner sep=1pt},
  ]
  \def\xl{-2.15}%
  \def\xr{2.15}%
  \node[centre] (k) at (0,0)
    {\claimlink{meat-core/thm:keylength}{\textbf{\mbox{meat-core/thm:keylength}}\\[1pt]
     Secrecy of the key from the accumulated entropy}};

  \foreach \y/\m/\l/\t/\h in {
      3.25/meat-core/thm:accumulated-entropy/{Accumulated entropy bound under adaptive attacks}/{32\,\textperiodcentered\,2A},
      2.69/meat-core/thm:constrained-accumulation/{Constrained accumulation under the attack-set licence}/{32\,\textperiodcentered\,2A},
      2.13/meat-core/lem:memory-lift/{Approximating an attack by all-at-once attacks with finite memory}/19,
      1.13/meat-core/thm:reduction/{Reduction of the rate to the convex program}/20,
      0.57/meat-core/cor:reduction-constrained/{The reduction for arbitrary constraint lists}/21,
      0.01/meat-core/def:feasible/{Feasible set and computable objective}/12,
      -0.99/meat-core/def:roundmodel/{Round model and licensed attack sets}/16,
      -1.55/meat-core/def:postprocessing-model/{Fixed-length post-processing model}/16,
      -2.11/meat-core/def:homog/{Licensed constraint list and its two classes}/10,
      -2.67/meat-core/def:admissible-declaration/{Admissible declaration}/10}
  {
    \node[use, anchor=east] (n) at (\xl-0.25, \y) {\cgl{\m/\l}{\t}};
    \draw[u] (\xl, \y) -- (n.east);
    \draw[hid] (n.west) -- ++(-0.42,0) node[hidn] {\h};
  }
  \node[use, anchor=east] (renyi) at (\xl-0.25, -3.23)
    {\claimlink{foundations/def:renyi}{\textcolor{figMuted}{foundations:} Sandwiched R\'enyi divergence and conditional entropies}};
  \draw[u] (\xl, -3.23) -- (renyi.east);
  \draw[trunk] (\xl, 3.25) -- (\xl, -3.23);
  \draw[trunk] (k.west) -- (\xl, 0 |- k.west);
  \node[group] at (\xl-0.25-5.14, 3.50) {entropy accumulation};
  \node[group] at (\xl-0.25-5.14, 1.38) {reduction to the convex program};
  \node[group] at (\xl-0.25-5.14, -0.74) {model and definitions};
  \node[head, text=figAccent] at (\xl-0.25-5.14, 3.82) {USES (11 claims)};

  \foreach \y/\m/\l/\s/\t in {
      3.25/meat-core/ass:lab/A-LAB/{Each party's laboratory is sealed},
      2.69/meat-core/ass:seed/A-SEED/{Private, independent and fresh local randomness},
      2.13/meat-core/ass:conform/A-CONFORM/{The implementation runs the analysed post-processing},
      1.57/meat-core/ass:hash/A-HASH/{Ideal two-universal privacy amplification},
      1.01/meat-core/ass:keyreg/A-KEYREG/{Dedicated key register and one-way reconciliation},
      0.45/meat-core/ass:fixed/A-FIXED/{Protocol parameters fixed before the run},
      -0.11/transmitter/ass:seq/A-SEQ/{Sequential round structure},
      -0.67/protocol-compiler/ass:spec/A-SPEC/{Specification faithful to the apparatus},
      -1.23/protocol-compiler/ass:alice-meas/A-ALICE-MEAS/{Alice's declared measurement where no source certificate is demanded},
      -1.79/transmitter/ass:ens/A-ENS/{Emission of the specified ensemble}}
  {
    \node[ass, anchor=west] (n) at (\xr+0.25, \y) {\cgl{\m/\l}{\textbf{\s}\enspace\t}};
    \draw[a] (\xr, \y) -- (n.west);
  }
  \foreach \y/\m/\l/\s/\t in {
      -2.67/protocol-compiler/ass:atk/A-ATK/{Attack-set licence},
      -3.23/protocol-compiler/ass:link/A-LINK/{Soundness of every reduction link}}
  {
    \node[eng, anchor=west] (n) at (\xr+0.25, \y) {\cgl{\m/\l}{\textbf{\s}\enspace\t}};
    \draw[a] (\xr, \y) -- (n.west);
  }
  \draw[atrunk] (\xr, 3.25) -- (\xr, -3.23);
  \draw[atrunk] (k.east) -- (\xr, 0 |- k.east);
  \node[group] at (\xr+0.25, 3.50) {the user vouches for, in the key rate report};
  \node[group] at (\xr+0.25, -2.42) {about inputs supplied to the engine};
  \node[head, text=figVouch] at (\xr+0.25, 3.82) {ASSUMES (12 assumptions)};

  \node[dep, anchor=south] (d) at (0, 1.35)
    {\textbf{USED BY} 17 claims directly,\\ 36 in all, for example\\[1pt]
     \claimlink{meat-core/req:reported-key-length}{Reported key length};\\
     \claimlink{meat-core/cor:composed-security}{Security of the protocol and its net key}};
  \draw[u] (d.south) -- (k.north);

  \node[font=\sffamily\figsmall, text=figMuted, align=center, anchor=north, text width=12cm]
    at (0,-3.72)
    {followed to the end: rests on \textbf{56 claims} and \textbf{14 assumptions}.\\
     \tikz[baseline=-0.6ex]\draw[hid] (0,0) -- (0.42,0);\;$n$\,\textperiodcentered\,$m$A:
     claims and assumptions beneath a box that are not drawn here (they overlap)};
\end{tikzpicture}}
  \caption{\captionbackend{}One level of the claim graph around the key length
  theorem of \cref{fig:claim-anatomy}: the claims it uses (solid arrows) and
  the assumptions it names (dashed). Followed to the end, the graph shows what
  a reviewer (agent or human) of this theorem would have to read, and what is affected by any changes to it.}
  \label{fig:claim-graph}
\end{figure}
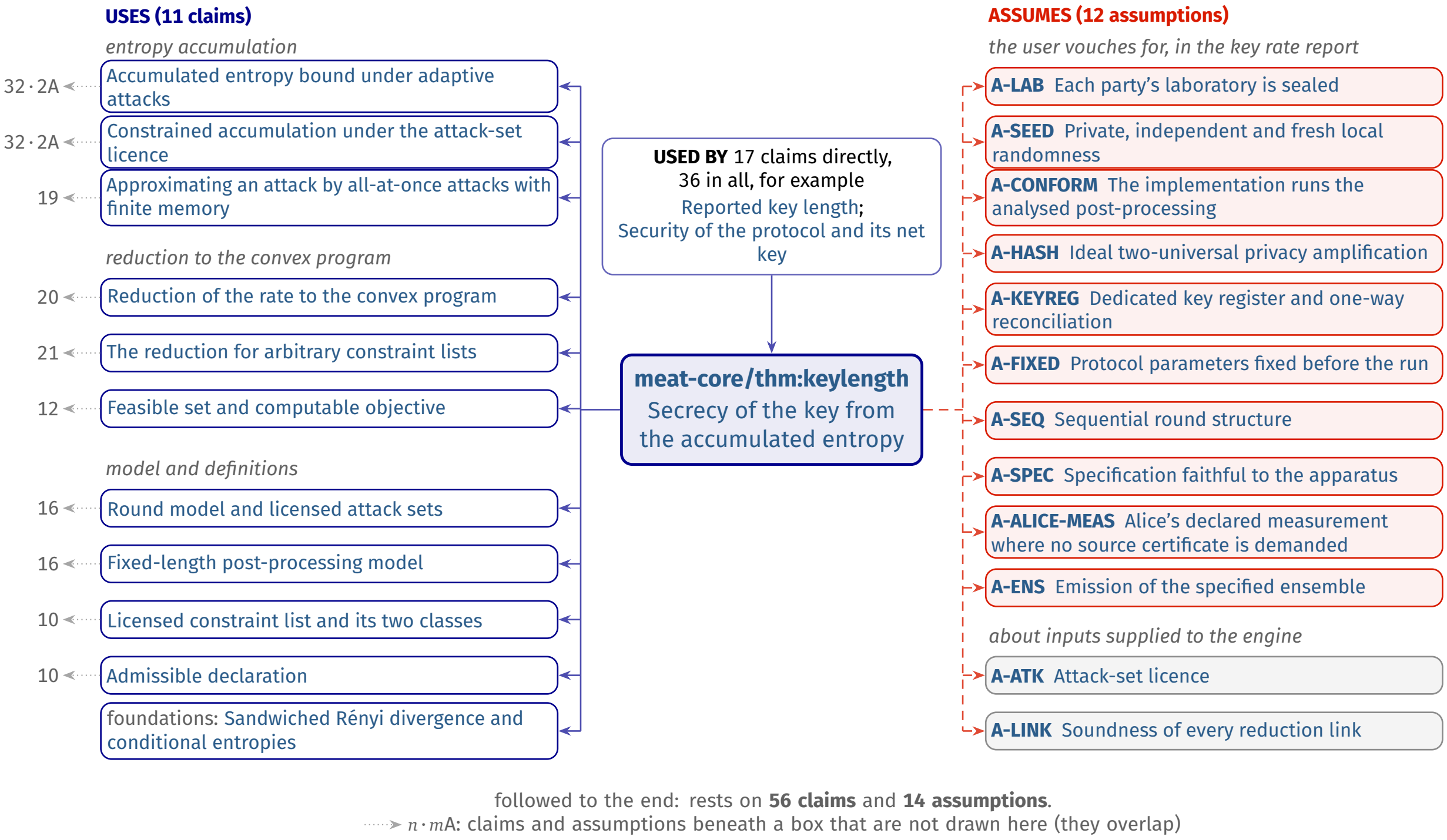

\paragraph{Reviewing a module}
Each module has a contract. The contract contains every claim used in the module with its accompanying proofs. The module contracts can be found in
\repolink{spec/modules/}{\texttt{spec/modules/}}. A claim lists all of its dependencies and assumptions (\cref{fig:claim-anatomy}). In addition, the repository contains a script that creates dependency graphs for any claim (similar to \cref{fig:claim-graph}). Each claim also carries
its review status (draft, verified by an independent agent, accepted by a
human, or implemented with reviewed code).

\paragraph{Extending the backend}
Adding a new proof reduction, device model or protocol class to the existing modules requires introducing new claims and code that implements them. This is done through the draft-and-verify loop of \Cref{sec:workflow}.
The harness that runs such extensions
is included in the open-sourced repository: the project's instructions (\texttt{AGENTS.md}),
one file per agent role (such as drafter, verifier and implementer), the
specified file formats (of claims, instances and run records), and the tools
(Python scripts) for mechanical checks.

For example, a new feature is planned to allow for error
bars on the detector efficiencies. This could likely be done through a characterisation submodule of
the receiver and a new kind of reduction step, such as the combination of a
flag-state squasher with a noise channel that
\textcite[Lemmas~4--5]{wiesemann2026security} use for imperfectly
characterised detectors.
Likewise, a new squasher or source map cannot be supplied as an input to CERTIQS-KEY, it
needs new claims in the backend.

We welcome anyone to clone the \repolink{}{repository}, make
modifications or add features, and reach out to the authors about
collaborations or pull requests.

\section[Using CERTIQS-KEY]{Using CERTIQS-KEY\interfacepill}\label{sec:use}

Ideally, a QKD engineer obtains a key rate and its report from a plain description of their setup, without having to learn the software-specific input format or the proof itself. This section describes how CERTIQS-KEY attempts this today. Whether the key rates it returns are secure depends on its contracts and code being correct, that is, on the trust premise (\cref{sec:intro,sec:trust}).

CERTIQS-KEY provides a Python interface that calculates the key rate of a
protocol instance for given run parameters (\cref{sec:software}). However,
this requires formalising the user's protocol in the input format
CERTIQS-KEY accepts. We instead propose a different way to use CERTIQS-KEY, through coding agents: CERTIQS-KEY ships a Model Context Protocol (MCP) server,
through which an agent such as Claude Code, Cursor or Codex can list the
existing protocol instances, check and prepare a configuration, start a run
and read its key rate report (setup instructions in its \repolink{runs/mcp/README.md}{README}).
Like the Python interface, it is a thin layer over the run interface of
\cref{sec:software}: it passes inputs and results through. It only acts on
the interfaces, and does not touch any of the security-critical backend code
and mathematics.
The agent in this section is the user's own coding agent, which prepares the input, distinct from the development agents that wrote the backend (\cref{sec:workflow}). The key rate is then computed by deterministic code, and no LLM is called while the key rate and its report are produced.

\begin{figure}[!htb]
  \centering
  \begin{tikzpicture}[
    font=\sffamily\figmain,
    every node/.style={align=center},
    execute at begin node={\hyphenpenalty=10000 \exhyphenpenalty=10000 },
    stage/.style={draw=figInk!76, line width=0.6pt, fill=white, rounded corners=\figradius,
      text width=1.8cm, minimum height=2.25cm, inner xsep=3pt, inner ysep=2.5pt},
    human/.style={stage, draw=figVouch, fill=figVouch!7},
    agent/.style={stage, draw=figInk!59, dash pattern=on 2pt off 1.5pt, fill=figInk!7},
    engine/.style={stage, draw=figAccent, fill=figAccent, text=white},
    flow/.style={fig flow},
    zone/.style={rounded corners=1.5*\figradius, line width=0.6pt},
    zonehead/.style={font=\sffamily\figsmall, anchor=south, inner sep=0pt},
  ]
  \node[human] (you) at (0,0) {{\color{figVouch}\faUser}\enspace\textbf{You}\\describe your setup in plain words};
  \node[agent, anchor=west] (ag) at ([xshift=0.62cm]you.east) {\textbf{Your AI coding agent}\\sets an
    instance's parameters or writes a new instance};
  \node[engine, anchor=west] (en) at ([xshift=1.05cm]ag.east) {{\faCogs}\\\textbf{CERTIQS-KEY}\\checks,
    prepares and runs it, or refuses with a reason};
  \node[stage, anchor=west] (rep) at ([xshift=0.42cm]en.east) {\textbf{Key rate and report}\\every
    assumption in plain language};
  \node[human, anchor=west] (chk) at ([xshift=0.62cm]rep.east) {{\color{figVouch}\faUser}\enspace\textbf{You}\\check that each
    assumption holds for your devices};
  \draw[flow] (you) -- (ag);
  \draw[flow, {Stealth[length=5pt]}-{Stealth[length=5pt]}]
    (ag) -- node[above, font=\sffamily\figsmall\bfseries, text=figMuted] {MCP} (en);
  \draw[flow] (en) -- (rep);
  \draw[flow] (rep) -- (chk);
  \coordinate (aiL) at ([xshift=-0.2cm]ag.west);
  \coordinate (aiR) at ([xshift=0.2cm]ag.east);
  \coordinate (detL) at ([xshift=-0.2cm]en.west);
  \coordinate (detR) at ([xshift=0.2cm]rep.east);
  \begin{scope}[on background layer]
    \draw[zone, draw=figInk!50, dash pattern=on 2pt off 1.5pt, fill=figInk!2]
      (aiL |- 0,1.3) rectangle (aiR |- 0,-1.3);
    \draw[zone, draw=figAccent!55, fill=figAccentSoft]
      (detL |- 0,1.3) rectangle (detR |- 0,-1.3);
  \end{scope}
  \node[zonehead, text=figInk!80, text width=2.3cm] at ($(aiL |- 0,1.3)!0.5!(aiR |- 0,1.3) + (0,0.08)$)
    {\textbf{AI at runtime}\\an LLM of your choice};
  \node[zonehead, text=figAccent, text width=4.4cm] at ($(detL |- 0,1.3)!0.5!(detR |- 0,1.3) + (0,0.08)$)
    {\textbf{No AI at runtime}\\ deterministic code, i.e.\ no LLM is called};
  \node[font=\sffamily\figsmall, text=figMuted, anchor=north, text width=3.4cm]
    (alt) at ([yshift=-0.42cm]en.south)
    {also from Python, without an agent \\ (+ a planned web frontend)};
  \draw[flow, densely dotted, line width=0.6pt] (alt.north) -- (en.south);
\end{tikzpicture}
  \caption{\captioninterface{}Intended use flow. Through the MCP server, an AI coding agent turns the user's plain-language description and provided documents into an instance. This instance is corrected through iteration with CERTIQS-KEY's acceptance criteria. Once an instance is accepted, CERTIQS-KEY calculates the key length and generates the key rate report for the user.}
  \label{fig:use-flow}
\end{figure}
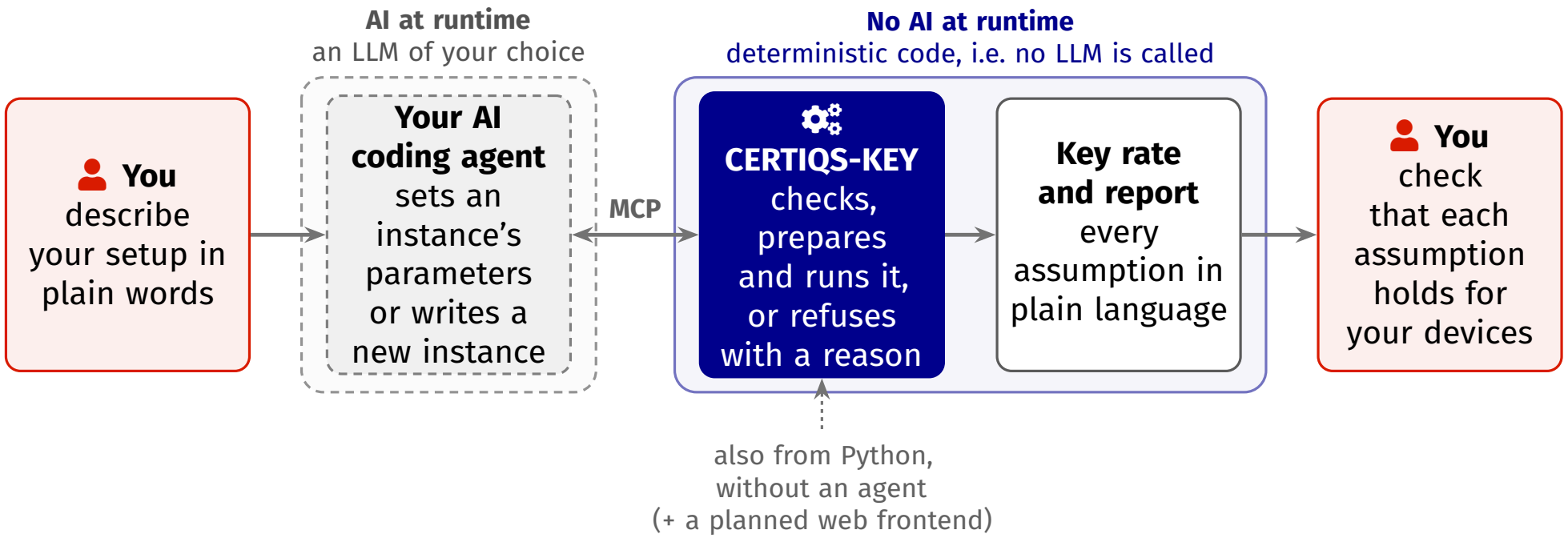

\Cref{fig:use-flow} shows the intended use flow. You describe your setup in plain
words, pointing the AI agent to additional context as needed (such as
documentation on the protocol and implementation, characterisation results,
and click statistics). The agent maps the description onto one of the
existing instances (ideal qubit BB84, BB84 with an optical receiver,
decoy-state BB84 and BBM92) by setting its parameters or, when none fits,
writes a protocol instance itself: a file that declares the protocol's
parameters, source, receivers, public announcements, key map and honest
model, starting from the nearest instance as a template.
CERTIQS-KEY checks the instance provided by the agent. If anything violates a checkable assumption or the input format, CERTIQS-KEY rejects the instance and provides a reason and the place of the offending entry so that the agent can correct it.
CERTIQS-KEY then prepares the run (compiling the
devices, building the acceptance test), runs it in the background and returns the key length with its key rate report.

Importantly, the agent's mapping is not trusted. All assumptions and everything the user or agent
declared rather than CERTIQS-KEY derived, such as a measurement POVM written
down directly instead of compiled through the receiver module, is marked as declared in the key rate
report. The setup the run used is summarised at the top of the key rate report. With this design, the
user's security-critical responsibility is to check that the assumptions and
models the report lists hold for the actual devices.

One may ask why to check the agent's mapping when the backend itself is agent-written and has not been fully reviewed either. In our view, the two call for different checks. The backend is a fixed artefact: it went through the draft-and-verify loop, with a separate verifier agent, tests and a human acceptance step for each batch (\cref{sec:workflow}), and any further review of it, by human experts or in the future by formal verification, is done once for all users. The mapping of a setup is new on every use with a new setup, comes from a single pass of the user's agent with none of that process, and can only be checked by someone who knows the device. The report serves the check of the mapping; it does not establish the correctness of the backend (rather, it depends on it).

\begin{examplebox}{Example: BBM92 from a plain description}
\begin{userprompt}
Polarisation BBM92 with $10$\,dB loss, evenly split between both arms. Each
receiver chooses its basis with a $56{:}44$ beamsplitter; its polarising
beamsplitters leak $0.1\,\%$ and $1\,\%$ into the wrong output; the H and D
detectors have efficiency $0.8$, V and A $0.7322$; dark counts are $1$\,kHz
with a $130$\,ps coincidence window; Bob's half-wave plate is misaligned by
$\sin^2\theta=0.004$; the source visibility is $0.98$; we collect about
$10^{6}$ coincidences. Our post-processing steps are described in
\texttt{post-processing-steps.pdf}.
\end{userprompt}
\smallskip
The agent finds BBM92 among the existing instances, reads its parameters and
sets them per receiver, for example turning the dark-count rate and
coincidence window into a dark-click probability per round. Such conversions
are the agent's, and the report shows the values it used, for you to check. It also sets the number of rounds,
e.g.\ $n=1.7\times10^{7}$ emitted pairs for about $10^{6}$ coincidences at
this loss, and the leakage $\lambda_{\mathrm{EC}}$ of your error correction,
which CERTIQS-KEY takes as an input.\footnotemark{}

\medskip
A run of this setup is used for the key rate plots in
\cref{fig:demo-keyrate}. Its key rate is $0.017$
bits per emitted pair, or about $0.29$ bits per expected coincidence, with
security parameter $\varepsilon\approx1.9\times10^{-9}$. Error-correction
leakage is deducted, taken as $1.1$ times the Shannon limit of the expected statistics.
The report of this run on the current engine lists $26$
assumptions, $25$ of which can break security if they fail. For example, the assumptions include that each receiver is
trusted and exactly characterised, that each laboratory is sealed, and that
the implementation runs the specified post-processing.

\Cref{fig:receiver-ladder}, from a series of runs that add the example's
realistic device values one at a time, shows the impact of various
imperfections on the key rate.
\end{examplebox}
\footnotetext{The device values are taken from published deployments:
the visibility and the efficiency mismatch (the ratio of two detector
efficiencies) from \textcite[p.~3]{wengerowsky2019submarine}, the H and D efficiency and the
misalignment from \textcite[pp.~5, 14]{neumann2022transnational}, and the dark
counts, coincidence window, basis split and leaks from
\textcite[pp.~2, 8]{joshi2020network}. The post-processing document is
illustrative.}

\begin{figure}[!tbp]
  \centering
  \input{figures/report-excerpts}
  \caption{\captioninterface{}Excerpts from the key rate report of the
  example run. (1)~The summary at its top: the setup, the key
  length and rate, the security parameter, and how many assumptions the user
  vouches for, with links to the detailed sections. (2)~The assumptions, classified by whether their failure can
  break security. (3)~An overview of the
  report's section on the setup the run used, from the round definition and the source to
  each receiver's optics, detectors and measurement, for the user to compare
  with the device. Each panel's header links to its section of the
  \repopage{runs/bbm92_study/data/headline-report/report.html}{full report}
  in the repository.}\label{fig:report-excerpts}
\end{figure}

\begin{figure}[!htb]
  \centering
  \colorlet{ladderA}{figSeries1}
\colorlet{ladderB}{figSeries2}
\colorlet{ladderC}{figSeries3}
\colorlet{ladderref}{figReference}
\begin{tikzpicture}[font=\sffamily\figsmall]
\begin{axis}[scale only axis, width=5.6cm, height=5.4cm, fig axis,
  clip=false, xmajorgrids,
  xlabel={key rate per round (bits), no channel loss},
  xmin=0, xmax=0.56, ymin=-7.7, ymax=1.4,
  ytick={0,-1,-2,-3,-4,-5,-6,-7},
  yticklabels={
    {perfect devices},
    {\color{figMuted}\itshape + source visibility $V=0.98$ (the source)},
    {+ detector efficiency $\eta=0.8$},
    {+ dark clicks $p_{\mathrm{dc}}=1.3\times10^{-7}$},
    {+ efficiency mismatch $\eta_{V,A}=0.7322$},
    {+ basis-choice bias $T=0.56$},
    {+ PBS leaks $\epsilon_{\mathrm{t}}=10^{-3}$, $\epsilon_{\mathrm{r}}=10^{-2}$},
    {+ misaligned half-wave plate (Bob) $\sin^2\theta=0.004$}},
  y tick label style={align=right, font=\sffamily\figsmall, text=figInk}, ytick style={draw=none},
  xtick={0,0.1,0.2,0.3,0.4,0.5},
  scaled x ticks=false, x tick label style={/pgf/number format/fixed}]
\fill[black!10] (axis cs:0,-1.45) rectangle (axis cs:0.56,-0.55);
\addplot[xbar, bar width=3pt, bar shift=5.1pt, fill=ladderA, draw=none] coordinates
  {(0.408510,0) (0.236020,-1) (0.116294,-2) (0.115824,-3) (0.099098,-4) (0.091843,-5) (0.066137,-6) (0.060275,-7)};
\addplot[xbar, bar width=3pt, bar shift=1.7pt, fill=ladderB, draw=none] coordinates
  {(0.426071,0) (0.298347,-1) (0.173247,-2) (0.173094,-3) (0.154435,-4) (0.152435,-5) (0.125624,-6) (0.119947,-7)};
\addplot[xbar, bar width=3pt, bar shift=-1.7pt, fill=ladderC, draw=none] coordinates
  {(0.434992,0) (0.344780,-1) (0.215588,-2) (0.215571,-3) (0.195467,-4) (0.197264,-5) (0.175538,-6) (0.170522,-7)};
\addplot[xbar, bar width=3pt, bar shift=-5.1pt, fill=ladderref, draw=none] coordinates
  {(0.437469,0) (0.363044,-1) (0.232288,-2) (0.232284,-3) (0.212189,-4) (0.215231,-5) (0.197572,-6) (0.195220,-7)};
\draw[ladderA, line width=0.5pt] ([yshift=5.1pt]axis cs:0.408510,0) -- ([xshift=6pt, yshift=17.5pt]axis cs:0.437469,0);
\draw[ladderB, line width=0.5pt] ([yshift=1.7pt]axis cs:0.426071,0) -- ([xshift=6pt, yshift=10.5pt]axis cs:0.437469,0);
\draw[ladderC, line width=0.5pt] ([yshift=-1.7pt]axis cs:0.434992,0) -- ([xshift=6pt, yshift=3.5pt]axis cs:0.437469,0);
\draw[ladderref, line width=0.5pt] ([yshift=-5.1pt]axis cs:0.437469,0) -- ([xshift=6pt, yshift=-3.5pt]axis cs:0.437469,0);
\node[anchor=west, inner sep=1pt, font=\sffamily\figsmall\bfseries, text=ladderA]
  at ([xshift=7pt, yshift=17.5pt]axis cs:0.437469,0) {3\,\texttimes\,10\textsuperscript{4}};
\node[anchor=west, inner sep=1pt, font=\sffamily\figsmall\bfseries, text=ladderB]
  at ([xshift=7pt, yshift=10.5pt]axis cs:0.437469,0) {10\textsuperscript{5}};
\node[anchor=west, inner sep=1pt, font=\sffamily\figsmall\bfseries, text=ladderC]
  at ([xshift=7pt, yshift=3.5pt]axis cs:0.437469,0) {10\textsuperscript{6}};
\node[anchor=west, inner sep=1pt, font=\sffamily\figsmall\bfseries, text=ladderref]
  at ([xshift=7pt, yshift=-3.5pt]axis cs:0.437469,0) {\textit{n}\,=\,10\textsuperscript{10}};
\end{axis}
\end{tikzpicture}
  \caption{\captioninterface{}What each imperfection costs at a given number of rounds. The key
  rate per round at zero channel loss as the realistic device parameters of
  the example are added one at a time, top to bottom (each row keeps
  every imperfection above it). The key rate mostly decreases as more imperfections are added, with the relative effect much stronger for few rounds.
  The coloured bars represent different numbers of rounds, where we report the expected number of coincidences (rather than the actual number of rounds modelled) as this is what experimentalists typically report ($3\times10^{4}$, $10^{5}$,
  $10^{6}$); the grey bar is a reference of $n=10^{10}$ rounds. The difference between the grey bar of the top row and the dark blue bar of the bottom row demonstrates how critical it is to include imperfections and finite-size effects in the key length calculation.
  The shaded row belongs to the source, not the receiver (and affects the key rate only through the acceptance statistics).}
  \label{fig:receiver-ladder}
\end{figure}
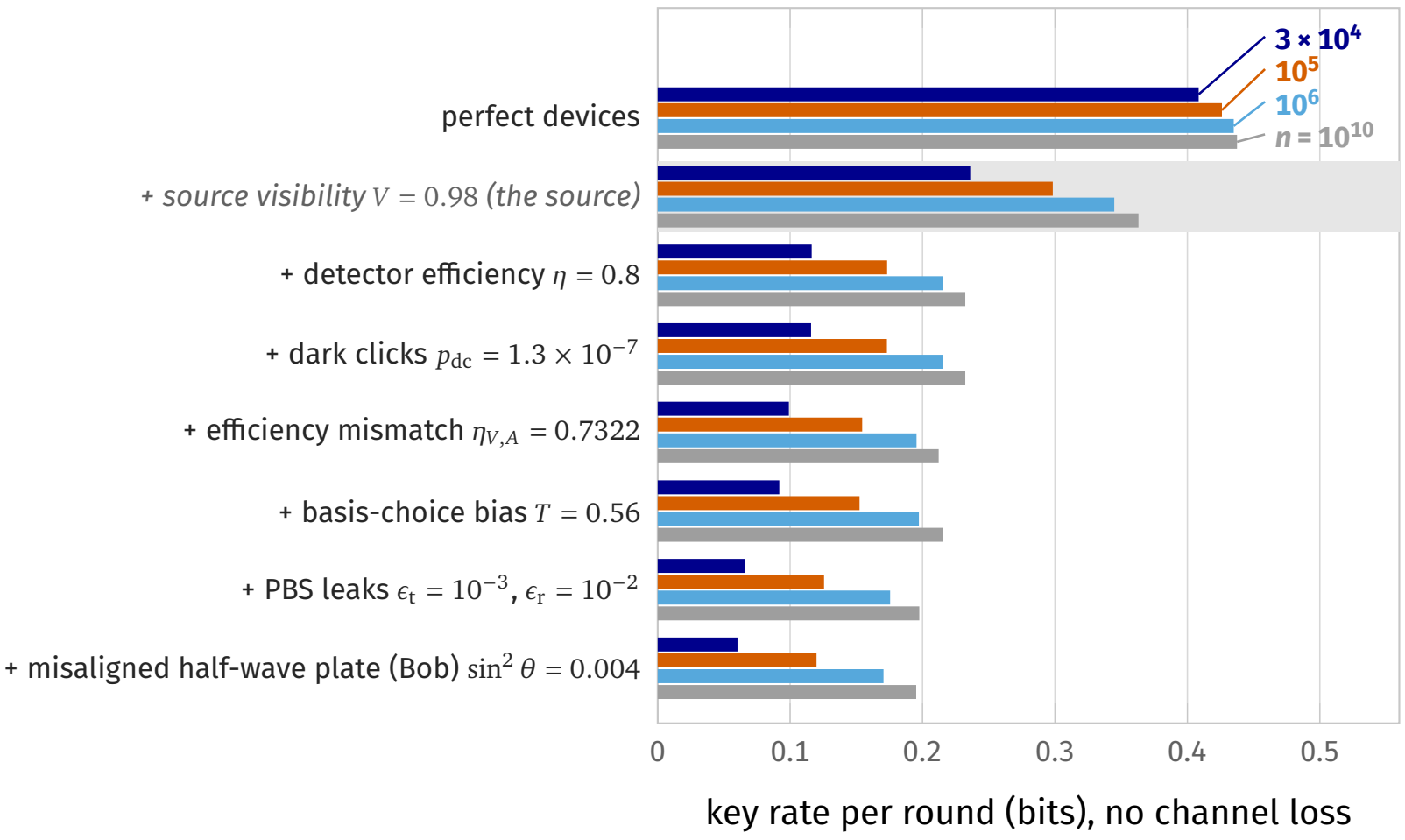

\section{Discussion and vision}\label{sec:discussion}

CERTIQS-KEY resulted from an experimental, AI-driven draft-and-verify workflow applied to QKD security proofs and numerical key rate calculation.
The security proof and code being fully written by AI under supervision has raised various questions among the authors. In particular, it has led to discussions about:
\begin{enumerate}
    \item What is required for security experts, industry partners, and certification authorities to trust AI-driven QKD security proofs? (\cref{sec:trust})
    \item If one accepts an AI-driven QKD security proof framework of some form, what is the role of human expertise in QKD security proofs? (\cref{sec:expertise})
    \item If AI makes writing key rate engines cheap(er), what should the community
  agree on to allow joint efforts rather than framework fragmentation?
  (\cref{sec:standards})
\end{enumerate}
These are not questions that can be answered by the authors of this work alone (indeed, the authors may not even be in complete agreement). As such, a motivation for this whitepaper and making CERTIQS-KEY public is to encourage the community to join these discussions. To that end, in the rest of this section, we present our current views on these topics.

We also believe that the ideas CERTIQS-KEY tries out in prototype form have implications for some of the key challenges in the secure deployment of QKD. This includes security certification (\cref{sec:certification}) and QKD standardisation (\cref{sec:standards}), for which we present some ideas below. Overall, we hope that CERTIQS-KEY and the discussion in this whitepaper can contribute towards addressing the significant remaining challenges facing the deployment of QKD in high-security environments.

\subsection{Trust and key rates}\label{sec:trust}
Key rates only matter if humans can trust that they are secure and applicable. The question then is how key rates are currently trusted, how we can (or cannot) trust the key rates produced by this framework, and what we can expect for the future.

\begin{phase}{quo}{Trust by human experts} %
A key rate has traditionally been trusted because experts wrote its proof and
its code, and other experts reviewed the paper. Thus, trust was based on relying on a small group of people to have a deep understanding of the subject and others, like experimentalists or vendors, having confidence in these experts' research.

This approach is not without criticism, especially since few such experts exist globally and proofs largely continue to be produced within academia (rather than industry), stringing together a dispersed body of research papers, with few links to many of the established practices and concepts in \enquote{classical} cybersecurity \parencite{bsi2024qkdposition}. This makes the proofs hard to understand for researchers outside the community and prevents the wider diffusion of \enquote{proof engineering} best practices. In addition, experimentalists trying to apply the results of these security proofs would have to sift through the proofs to find and map (implicit) assumptions and modelling choices to their specific setup. In practice, this creates a gap between theoretical proofs and real implementations, complicating certification.
\end{phase}

CERTIQS-KEY currently relies on trust \enquote{by process}, while trust by formal verification is a future outlook.

\begin{phase}{today}{Trust by process, relying on LLMs for correctness}
Trust by process depends on the trust premise of the introduction: that publicly
available frontier LLMs can derive correct proofs, find mistakes, and implement code to
specification at a level comparable to, or exceeding, that of human domain experts.
If the premise holds, then holding the agents to the workflow
of a responsible human expert should give results at least as trustworthy as
that expert's.

The premise is open to debate, and trust by process is not trust by
understanding. Many parts of CERTIQS-KEY have not been read, let alone
understood, by any of the authors of the whitepaper. Our own review has covered parts of the statements and assumptions along with some spot checks, and this has relied heavily on summaries written by AI. We therefore do not recommend CERTIQS-KEY for security-critical deployment at this stage.

The workflow the agents were held to comprises independent critical review,
cross-checks against published results and limiting cases, explicit assumptions, precise citations of every imported result, and tested code
(\cref{sec:workflow}).
It can be questioned whether adversarial review by AI truly constitutes \enquote{independent review} in the same way human review processes separate author and reviewer. The CERTIQS-KEY workflow intends different model families for drafting and review, but in practice we often paired Opus with Fable (both Anthropic) and used Opus 5.5 for both once it became available.
The review is not (yet) just a formality, with reviewing agents finding security-relevant issues during the development of CERTIQS-KEY. In one example, in September 2026, a contract claim
specified privacy amplification with an ordinary two-universal hash family,
whereas the Rényi leftover hashing lemma it used requires an ideal one. The
key length was one bit too long, an error in the unsafe direction \parencite[Rem.~6.1]{tupkary2026decoy}. An independent verifier agent found it during the development process. While the preceding example was caught in the draft-and-verify loop of the normal development process, a separate AI-assisted spot-check after development showed various examples of unclear and in some cases incorrect (while minor) statements in user-facing text. Most of these findings concerned protocol documentation and summary texts, which were outside the proof-critical backend and hence did not undergo the same draft-and-verify loop as mathematical claims and the key rate calculation itself. None of the findings resulted in an unsafe key rate, yet this example shows the (current) importance of properly instructed verifiers in fully agentic development.

Additionally, even if one trusts the top-level results of the workflow, the steps to get to the main results might be compressed and, in places, convoluted beyond what even experts in the field can comfortably parse. Thus, for a human reader looking at the code or mathematical contracts (totalling over a thousand pages for CERTIQS-KEY), the implementation might not be intuitive or optimal. This complicates any attempt at a complete human review aimed at \enquote{stacking} trust by human experts on top of trust by process.
\end{phase}

\begin{phase}{future}{Trust by formal verification}
In the future, the pinnacle of trust may increasingly rest on machine-checked proofs \parencite{anthropic2026formalverification, demoura2026verification}. A proof assistant such as Lean
checks every step of a proof against its stated hypotheses, so that trust no
longer depends on any reviewer, human or AI, following the argument.

In addition to formally verifying the proofs in Lean, code verification is essential: we need to trust that the code correctly implements the proof statements.
Especially if used for evaluation purposes (\cref{sec:certification}), it is also important to ensure that the code is secure in the sense that QKD vendors' proprietary data stays private and that there are no hidden exploits that can change the reported key rate.
Here too, formal verification is a promising solution, with several frameworks (Cedar by AWS \cite{cedar}, Aeneas/SymCrypt by Microsoft \cite{aeneas}, Veil \cite{pirlea_veil}) and benchmarks (CLEVER \cite{thakur2025clevercuratedbenchmarkformally}, VeriBench \cite{miranda2026veribench}).

For CERTIQS-KEY, formal verification of the MEAT core module would be the highest priority, and it should leverage the split between the floating-point search and the interval recomputation in \cref{sec:software}. The convex solver can remain untrusted: it merely searches for a candidate attack state, the point at which the
bound is evaluated, and hands it over with the data needed to check it. A smaller, formally verified checker recomputes the
bound at that candidate and either derives the key length or rejects. In addition, device reductions, mapping realistic device models to numerically tractable ones, should be formally verified. This split is shown in \cref{fig:certification-concept}.

Actually implementing such a formal verification for CERTIQS-KEY will require further research and planning and has, currently, only been preliminarily explored. CERTIQS-KEY's claim files are prepared for this
route (\cref{sec:software}), but no part of them has been formalised yet.
\end{phase}

Formal verification
does not remove trust completely. Rather (trusting the proof assistant itself), it confines it to three places: the definitions
and the top-level statement, the imported theorems such as MEAT \parencite{arqand2025meat}
cited in the contracts (taken as axioms until
they are themselves formalised), and the device model. The closest precedents
we know of are two recent machine-checked proofs of composable finite-key
security of qubit BB84, one in Lean \parencite{benshahar2026lean} and one in
Rocq \parencite{deng2026fvqkd}.

\subsection{The role of human expertise in QKD security proofs}\label{sec:expertise}

\begin{phase}{quo}{Expert derivation and review}
As mentioned above, deriving correct and practical QKD security proofs has so far been limited to a relatively small community. The derivation, careful write-up, and review of mathematical proofs for key rate expressions, as well as understanding the definitions, mathematical tools, and computational tools that go into them were what took the most expert work hours.  In the development of CERTIQS-KEY, it is exactly these steps that were largely handed over to agentic AI.
\end{phase}

\begin{phase}{today}{Design, guide and decide}
Prior to developing CERTIQS-KEY, we spent time building our human understanding of security proofs: understanding the structure of security proofs, the mathematical and numerical tools, device modelling and working through this process end to end for specific examples.
In the development of CERTIQS-KEY, this human expertise then played largely the role of providing initial designs, structural requirements on the workflow and presentation, and inputs on \emph{what} should be derived and implemented. For \emph{how} to implement it, human input sometimes took the form of internal notes, literature pointers, or was just left entirely up to the AI.
Agentic AI formulated all claims with their proofs. It then collected them with definitions, assumptions, and implementation requirements into contract documents. These contracts were then implemented into the numerics code. While this drafting was done by AI agents, prior work developed by the community without doubt provided the foundation for it, both implicitly, through the training of the LLMs used, and explicitly, as we tasked agents to perform literature searches and fetch existing GitHub repositories. For this reason, in \cref{sec:prior-work}, we give an explicit list of works cited repeatedly in the CERTIQS-KEY contracts (and consulted by agents through a local source registry within the repository) and the most important software dependencies.

Human approval and choices entered the development process continuously, but actual human review was uneven and often ad hoc. Currently, detailed understanding among the authors is largely limited to parts that closely follow results we previously derived ourselves. These results were special cases that were then generalised within CERTIQS-KEY.

\end{phase}

\begin{phase}{future}{What remains human}

Based on the experience developing CERTIQS-KEY, we expect the human role in applied security proofs to increasingly move towards
asserting that the stated assumptions and top-level claims map to the actual
protocol and devices. Derivations, helper lemmas and implementation would in this view be
delegated increasingly to AI agents and formal verification.

At a high level, at least three things remain for humans.  The first is
the top-level statement and its definitions, since even a formally verified proof that compiles can
still prove a weaker statement than intended. \Textcite[Secs.~I--II]{benshahar2026lean}
accordingly reviewed definitions and theorem statements rather than proof bodies, and that human review
caught an AI-written protocol whose key was a hash of both parties' strings,
despite neither party being able to hold both, and which was therefore not viable in practice.
The second is whether the declared model and its
assumptions fit the actual devices. For practical QKD, a proof is meaningless if it does not map to implemented hardware.
This includes finding good models in the first place (e.g. for source and receiver correlations between rounds or for attacks such as Trojan-horse attacks) and connecting them to practical tests on real QKD devices.
The third is judgement: knowing what the work
is for, how it is meant to be used and what trade-offs are acceptable.

These three points are not an exhaustive list.
For example, currently (December 2026), running agentic workflows itself may increasingly become a matter of expertise, as may developing human-friendly review surfaces (and methods to ensure their reliability).
Running AI-driven workflows requires carefully stating any intent that agents cannot infer, prioritising and navigating within an overwhelming amount of AI-generated output, and noticing when \enquote{process bloat} goes off track.

The question of where human expertise is necessary from a technical perspective must also be separated from the question of where human expertise should be required from a societal and accountability perspective. How much human review is enough to establish institutional and societal trust in the resulting key rates in production systems? This is a question the community has to answer over time.
As a starting point, we propose three layers.
\begin{itemize}
  \item \emph{Must be reviewed by humans in detail}: the security statement and its
    definitions and assumptions, the modelling of the devices, and every
    imported external result that affects the resulting key rate.
  \item \emph{High-level understanding by humans}: the overall logical flow of the argument, that is, important intermediate claims and how these claims chain into the security statement. A random sample of
    proofs and implementations fully read can complement this layer. It can reveal structural
    problems that statements alone hide and reveal issues in the workflow and design architecture itself.
  \item \emph{Delegated}: helper lemmas, proofs in full, resulting requirements on the
    implementation and the code, to independent AI review, tests and formal verification.
\end{itemize}

\end{phase}

\subsection{Implications for security certification}\label{sec:certification}
Security certification of QKD systems by national certification bodies for high-security use is one of the most critical contemporary challenges within the QKD community. European security agencies judge QKD \enquote{not yet sufficiently mature from a security perspective}, naming the lack of comprehensive security proofs for practically relevant protocols and of recognised evaluation criteria and methodologies among the reasons \parencite[1, 4--5]{bsi2024qkdposition}.

As set out in \cref{box:certification}, we use \enquote{certification} broadly, without mapping the ideas below onto any one assessment process.

\begin{phase}{quo}{Three layers to assess}
With respect to the security proof, there are three layers that we distinguish here, each with (partially) different responsible entities:
\begin{enumerate}
    \item \emph{The security proof and its key rate calculation.} Under the protection profile ETSI GS QKD 016, the evaluation of the product does not include evaluating the security proof itself: the developer delivers \enquote{the complete, correct, and comprehensible security proof}, which \enquote{shall be approved by the responsible certification body} (here the body that issues the Common Criteria certificate), possibly drawing on \enquote{the opinion of a reputable group, such as a standards developing organization} \parencite[Sec.~9.1]{etsi2024qkd016}. Evaluating such a proof by hand, and the numerical key rate computed from it, is a heavy task that needs scarce expertise in QKD security proofs, and to our knowledge it has rarely been carried out in practice.\footnote{Two recent efforts provide self-contained proofs of decoy-state BB84 with certification in view (\cref{box:recent-proofs}).}
    \item \emph{The QKD system against the proof.} An evaluation laboratory checks whether and how the implementation ensures the assumptions of the security proof, and whether and how limitations of the model or imperfections of the implementation impact the key \parencite[Sec.~9.1]{etsi2024qkd016}. This includes hardware as well as the post-processing (e.g.\ \parencite[FCS\_QKD.1.4--1.6]{etsi2024qkd016}). ISO/IEC 23837 sets out such an evaluation under Common Criteria, with test methods for the transmitter and receiver modules \parencite{iso2023qkdrequirements,iso2023qkdevaluation}.
    \item \emph{The QKD network.} In a network, each QKD link becomes part of a system of trusted nodes, key relay, key management, and control and management, each with security requirements of its own \parencite[Secs.~4--7]{imda2026secqkdn}. Security proofs give composable guarantees for a single QKD link, while assuming aspects that only the network, rather than the QKD module, can guarantee, such as sealed laboratories at the trusted nodes and an authenticated classical channel.
\end{enumerate}

A quantified connection between the first two layers is largely missing. Existing standards on evaluation activities output pass or fail decisions on whether a device meets its requirements, but do not provide actual quantified thresholds for these decisions \parencite{iso2023qkdevaluation}. The evaluation under \parencite[Sec.~9.1]{etsi2024qkd016} must determine whether such limitations and imperfections impact the key, but it is \enquote{not required to determine how such effects affect the security parameters}: the assessment may remain qualitative. It therefore largely remains open how to establish a link between quantitative characterisations subject to measurement uncertainty -- such as component characterisations (e.g. detection efficiencies) or system-level tests such as those in \parencite{iso2023qkdevaluation} -- to the secure key rate.
\end{phase}

\begin{phase}{today}{Where CERTIQS-KEY comes in}
CERTIQS-KEY touches the first two layers and tries one way to narrow the gap between them from the side of the proof: device properties such as detection efficiencies and dark-count probabilities enter the security proof as declared parameters, so the effect of a measured imperfection on the key rate is computed rather than judged qualitatively (\cref{fig:receiver-ladder} shows this for the receiver). Every run's report lists the assumptions its key rate depends on, which provides a starting point for the \enquote{detailed mapping of the assumptions of the security proof to the implementation} that the developer must deliver \parencite[Sec.~9.1]{etsi2024qkd016}. These assumptions include
\begin{enumerate}
    \item allowed values\footnote{In the future, instead of exact device values within the security proof, we believe the goal should be to move to ranges of characterised parameters, which a certification procedure can check by constructing confidence intervals \parencite[Secs.~1.2 and~3]{tan2026characterization}.} which a certification procedure can check through functional testing,
    \item idealised modelling assumptions (such as optical elements having no non-linear effects), which should be scrutinised through side-channel testing,
    \item and assumptions on the environment, which network operators must ensure.\footnote{In the terminology of Common Criteria certification, only the last are called \enquote{assumptions}, which can only be made on the operational environment \parencite[Sec.~7.1.4]{cc2022part1}; the other two become security (functional) requirements on the product.}
\end{enumerate}
The prototype presented in this whitepaper is still limited in this regard: parameters are taken as exact values, so a measurement's uncertainty does not yet enter the proof (\cref{sec:software}), the assumptions in the key rate report are not yet linked to concrete evaluation activities, and CERTIQS-KEY has not been reviewed or accepted by any independent body.
\end{phase}

\begin{figure}[!htb]
  \centering
  \begin{tikzpicture}[
    font=\sffamily\figmain,
    every node/.style={inner xsep=3pt, inner ysep=2.5pt, align=center},
    tag/.style={font=\sffamily\figsmall\bfseries, inner sep=0pt},
    data/.style={draw=figInk!76, line width=0.6pt, fill=white},
    verified/.style={draw=figAccent, line width=0.8pt, fill=figAccent!12, rounded corners=\figradius},
    untrusted/.style={draw=figInk!59, line width=0.6pt, dash pattern=on 2pt off 1.5pt,
      fill=figInk!7, rounded corners=\figradius},
    seam/.style={draw=figAccent, line width=0.6pt, fill=white, rounded corners=\figradius},
    review/.style={draw=figVouch, line width=1.1pt, dash pattern=on 3pt off 1.5pt,
      rounded corners=\figradius},
    flow/.style={fig flow},
    use/.style={fig use},
  ]
  \def\gap{0.42cm}

  \node[data, text width=7.0cm, anchor=north] (inst) at (3.9,0)
    {\textbf{Instance}: protocol, device model $M$ with parameters $\Theta$, run parameters};
  \node[verified, text width=7.0cm, anchor=north] (red) at ([yshift=-0.75cm]inst.south)
    {\textbf{Device reductions} as theorems: device fits $M$ with parameters in
     $\Theta$ $\Rightarrow$ conservative declaration};
  \node[seam, text width=7.0cm, anchor=north] (decl) at ([yshift=-\gap]red.south)
    {\textbf{Protocol declaration}: standardised interface};
  \node[untrusted, text width=1.7cm, minimum height=1.05cm, anchor=north west] (sol)
    at ([yshift=-\gap]decl.south west)
    {\textbf{Solver}\\untrusted};
  \node[verified, text width=4.1cm, minimum height=1.05cm, anchor=north east] (chk)
    at ([yshift=-\gap]decl.south east)
    {\textbf{MEAT core and checker}\\checks the bound at the candidate:\\length $\ell$ or reject};
  \node[data, text width=7.0cm, anchor=north] (stmt) at ([yshift=-\gap]chk.south -| decl.south)
    {\textbf{Imported theorems, not yet formalised}\\taken as axioms, e.g.\ MEAT};

  \node[tag, anchor=south west, text=trackuser] at ([shift={(-0.05,0.14)}]inst.north west)
    {\interfacelayer\enspace\textmd{\textit{user input}}};
  \draw[figAccent, densely dotted, line width=0.9pt, rounded corners=\figradius]
    ([shift={(-0.22,0.22)}]red.north west) rectangle ([shift={(0.22,-0.5)}]stmt.south east);
  \node[tag, anchor=south west, text=trackexpert] at ([shift={(-0.1,-0.45)}]stmt.south west)
    {\proofbackend};

  \node[data, text width=3.8cm, anchor=north] (rate) at (10.45,0 |- decl.north)
    {\textbf{Key rate}\\length $\ell$, security parameter $\varepsilon$};
  \node[data, text width=3.8cm, anchor=north] (rep) at ([yshift=-\gap]rate.south)
    {\textbf{Key rate report}\\security statement and definitions, inputs,
     assumptions to vouch for, versions};

  \draw[use] (inst.south) -- (red.north);
  \draw[flow] (red.south) -- (decl.north);
  \draw[flow] (decl.south -| chk.north) -- (chk.north);
  \draw[flow] (sol.east) -- node[above, font=\sffamily\figsmall, text=figMuted] {candidate} (sol.east -| chk.west);
  \draw[flow] (stmt.north -| chk.south) -- (chk.south);
  \coordinate (j) at ([xshift=0.45cm]chk.east);
  \draw[use] (chk.east) -- (j) |- (rate.west);
  \draw[use] (j) |- (rep.west);
  \fill[figInk!76] (j) circle (0.9pt);

  \foreach \n in {inst, decl, stmt}
    \draw[review] ([shift={(-0.1,0.1)}]\n.north west) rectangle ([shift={(0.1,-0.1)}]\n.south east);
  \draw[review] ([shift={(-0.12,0.12)}]rate.north west) rectangle ([shift={(0.12,-0.12)}]rep.south east);

  \node[rotate=6, draw=figVouch!85, line width=1pt, rounded corners=\figradius, double=white,
    double distance=0.8pt, text=figVouch!85, font=\sffamily\figsmall\bfseries,
    inner sep=1.5mm, fill=white, anchor=south] at ([yshift=0.3cm]rate.north) {\begin{tabular}{@{}c@{}}ACCEPTABLE AS EVIDENCE\\[-1pt]{\mdseries for a product's certification}\end{tabular}};
  \node[tag, anchor=south east, text=figAccent] at ([shift={(0.1,-0.45)}]stmt.south east)
    {qualified once, then frozen};

  \begin{scope}[shift={([yshift=-0.95cm]stmt.south west)}, font=\sffamily\figsmall]
    \draw[review, line width=0.9pt] (0,0.12) rectangle (0.45,-0.12);
    \node[anchor=west] at (0.5,0) {human review surface};
    \draw[verified] (2.9,0.12) rectangle (3.35,-0.12);
    \node[anchor=west] at (3.4,0) {formally verified};
    \draw[untrusted] (5.35,0.12) rectangle (5.8,-0.12);
    \node[anchor=west] at (5.85,0) {untrusted, its output checked};
  \end{scope}
\end{tikzpicture}
  \caption{A future concept for a qualified key rate engine, built on the architecture of
  \cref{fig:architecture}. Standardised interfaces carry the protocol
  declaration in and the key rate and its report out. Everything between
  the device model and the key length, except the solver (which may remain untrusted) and the imported
  theorems not yet formalised, is formally verified. The solver only
  proposes a candidate, at which the bound is checked, so a poor solver can
  lower the key length but not make it insecure. The red dashed boxes are
  what humans still review: the device model and its parameters, the
  standard that defines the protocol declaration, the imported theorems not
  yet formalised, and the report with the security statement the key
  satisfies. The device model, its parameters and the report would be
  reviewed for each product, while the standard and the imported theorems would be reviewed only once,
  when the engine is qualified. Once the engine has been reviewed in a
  process that certification bodies recognise, the key rate and its report
  could be accepted as evidence for the proof side in a QKD product's
  certification or approval.}
  \label{fig:certification-concept}
\end{figure}
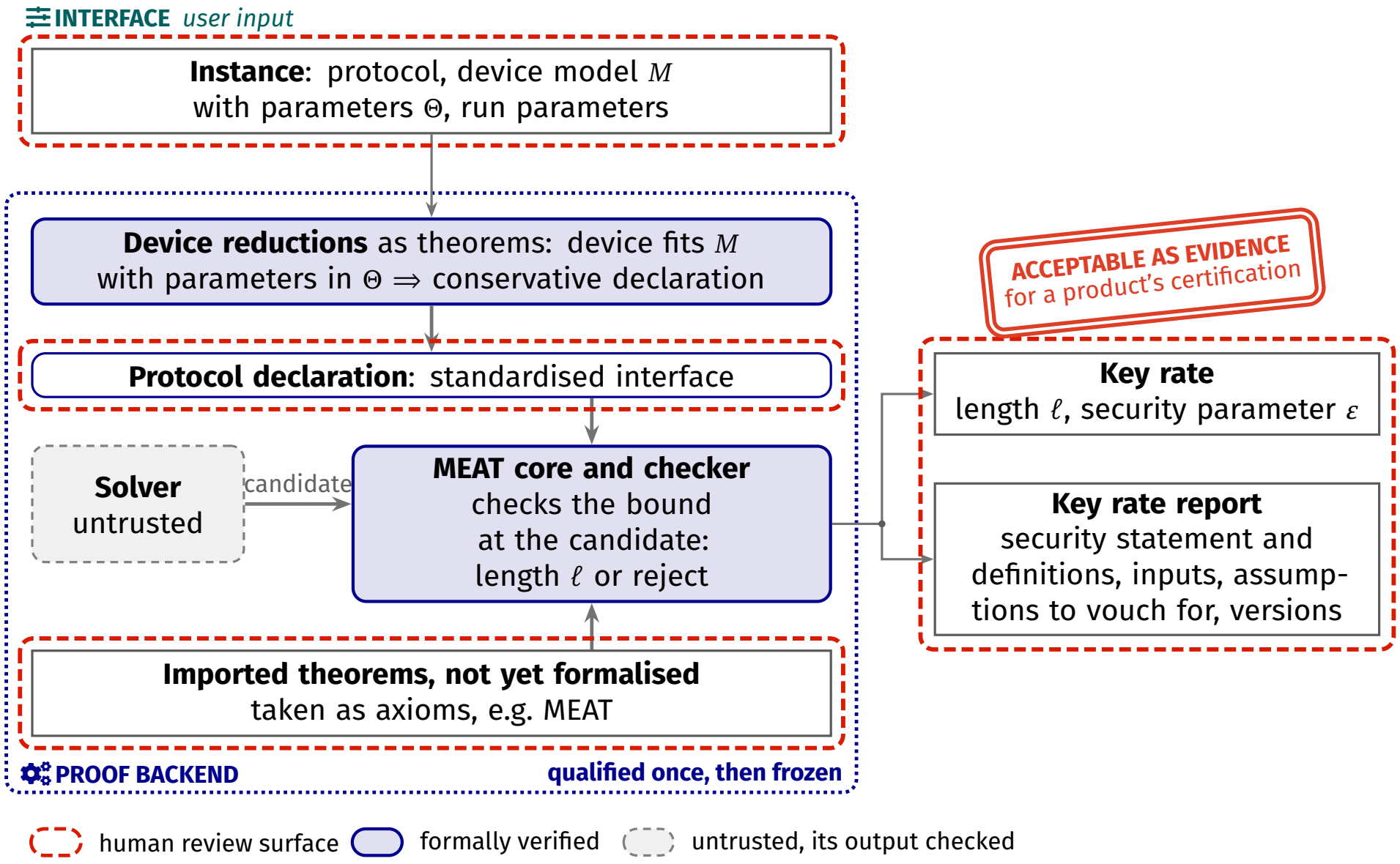

\begin{phase}{future}{A qualified key rate engine}
\Cref{fig:certification-concept} sketches how the architecture of
CERTIQS-KEY could lighten the proof side of certification for a key rate engine that supports generic entanglement-based and prepare-and-measure discrete-variable QKD protocols.
With the formal verification outlined in \cref{sec:trust}, the human review surface would shrink to the
red dashed boxes of \cref{fig:certification-concept}, cutting out what today are some of the largest but at the same time most inaccessible aspects of security proofs.
Following an independent review of the engine's security statement, the classes of device models it supports, the imported theorems and the protocol declaration standard, in a process that certification bodies recognise, the proof backend could be frozen at the reviewed version. The certification or approval of a product could then accept the key rate and report that such a qualified engine computes for that product's device model and parameters as evidence for the proof side, without reviewing the proof again for each product, each variant, or each re-evaluation after a change. What would remain for each product is the part of the review that depends on the product: whether the device model and its parameters describe the device, and whether the assumptions listed in the report hold.
Whether this review surface is indeed small enough, and what a recognised review process for a key rate engine would look like, are open questions that we hope to explore with certification bodies and standards developers.
\end{phase}

\subsection{Standardisation and shared interfaces}\label{sec:standards}

Closely linked to certification, internationally adopted standards form an important prerequisite to the commercial adoption of QKD. We believe this will be even more important as AI-generated content increases in prevalence.\footnote{When agents derive proofs and write code, standards agreed by humans can set the terms and limits within which they work. The quality and the choice of standards then matter more, and assessing them remains an important task for human experts. At the same time, AI makes standards easier to follow: complying with a standard by hand is tedious, whereas an agent given the standard in its context can easily be held to its terminology.}

\begin{phase}{quo}{No international protocol standard}
To date, no international standard specifies a QKD protocol together with a security proof for it. European security agencies note that, to the best of their knowledge, \enquote{no QKD protocol has undergone such a standardisation process} \parencite[4]{bsi2024qkdposition}. Many standardisation efforts have instead worked around the protocol, on networks, interfaces, components and the evaluation of QKD modules.

One can broadly distinguish two approaches to QKD protocol standards:

\begin{itemize}[leftmargin=2.4em, labelsep=0.8em, itemsep=0.8ex, topsep=0.8ex]
\item[\topdownglyph] \textbf{Top-down:} a framework that most protocols fit. ITU-T X.1711 divides a protocol into a quantum communication stage and a key distillation stage and describes the steps of each \parencite[\nopp Cl.~7]{itu2026x1711}. A framework fixes structure and vocabulary, but it is too general for a security proof.
\item[\bottomupglyph] \textbf{Bottom-up:} one concrete protocol with one self-contained proof. In Japan, the Quantum Forum published a protocol description and security proof of decoy-state BB84 as a reference for Common Criteria evaluation \parencite{qforum2025pspd,mizutani2025protocol}, together with a supporting document that maps the assumptions of security proofs to testable device characteristics \parencite[Table~3-1]{qforum2025sd}. \Textcite{tupkary2026decoy} wrote a complete proof of decoy-state BB84, another potential path to such bottom-up standardisation.
National standards have gone furthest in China, where GM/T 0108-2021 specifies decoy-state BB84 stage by stage, from the signal intensities and their tolerances to error verification and privacy amplification \parencite{gmt2021qkd0108}, and GM/T 0114-2021 and \mbox{YD/T 3835.1-2021} specify how products and systems are tested against such a specification \parencite{gmt2021qkd0114,ydt2021qkd38351}. However, these standards, while being specific in their implementation and test requirements, provide no security proof and state a key rate formula only in a non-normative annex (GM/T 0108, without proof).
In general, a bottom-up document binds its proof to one protocol and one device model, reducing vendor diversity and flexibility to future changes: every variant would need a new proof and a new review.
\end{itemize}
\end{phase}

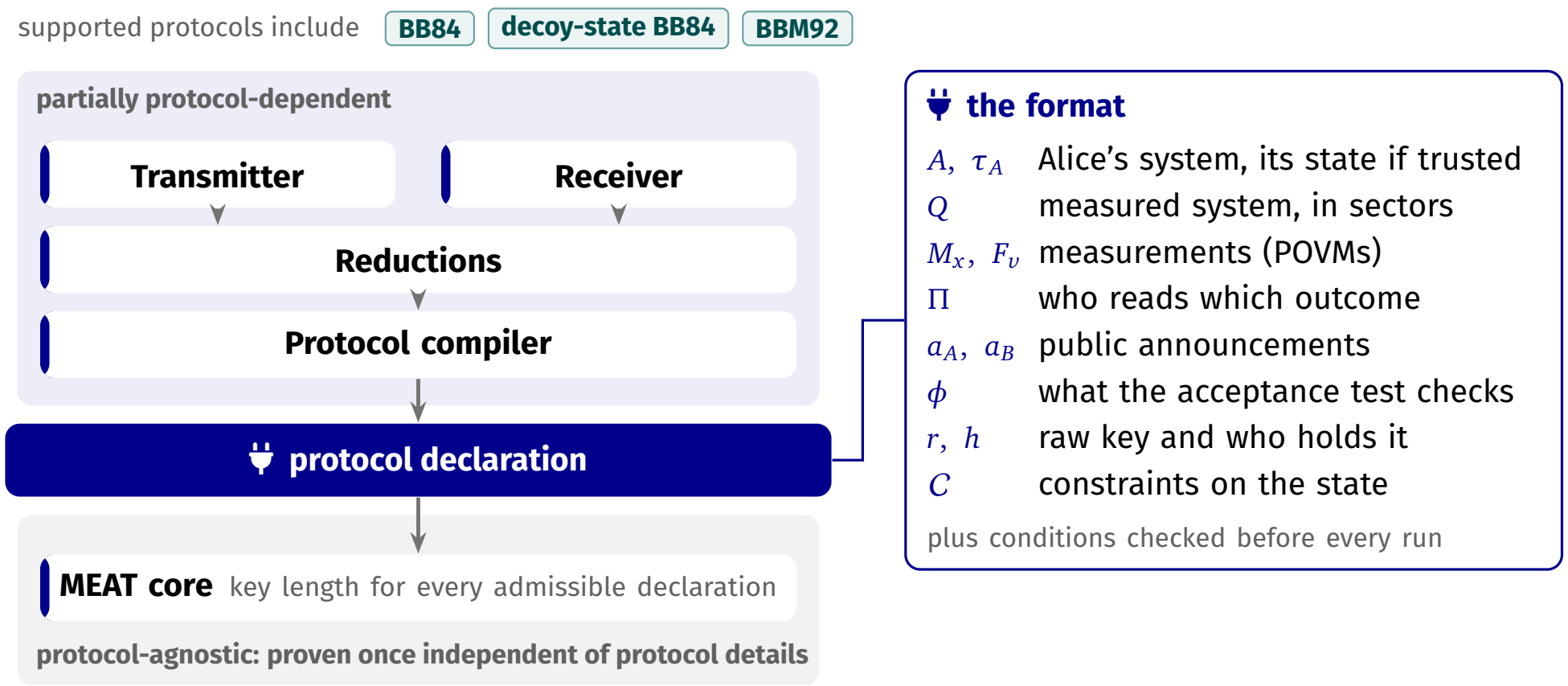
\begin{figure}[!htb]
  \centering
  \begin{tikzpicture}[
    font=\sffamily\figmain,
    every node/.style={inner xsep=2.5pt, inner ysep=2.5pt, align=center},
    bar/.style={path picture={\fill[#1] (path picture bounding box.north west)
      rectangle ([xshift=2.2pt]path picture bounding box.south west);}},
    mod/.style={fill=white, draw=none, rounded corners=\figradius, bar=figAccent,
      minimum height=0.55cm},
    proto/.style={fill=figUserSoft, draw=figUser!60, fig hair, text=figUser!80!black,
      rounded corners=1.5pt, inner xsep=3pt, inner ysep=1.6pt, font=\sffamily\figsmall\bfseries},
    tag/.style={font=\sffamily\figsmall\bfseries, inner sep=0pt, text=figMuted, anchor=north west},
    flow/.style={fig flow},
  ]
  \node[font=\sffamily\figsmall, text=figMuted, anchor=west, inner sep=0pt] (pl) at (0,0.35)
    {supported protocols include };
  \node[proto, anchor=west] (p1) at ([xshift=4pt]pl.east) {BB84};
  \node[proto, anchor=west] (p2) at ([xshift=3pt]p1.east) {decoy-state BB84};
  \node[proto, anchor=west] (p3) at ([xshift=3pt]p2.east) {BBM92};

  \fill[figAccent!7, rounded corners=\figradius] (0,0) rectangle (6.6,-2.75);
  \node[tag] at (0.15,-0.12) {partially protocol-dependent};
  \node[mod, text width=2.75cm] (tx) at (1.65,-0.85) {\textbf{Transmitter}};
  \node[mod, text width=2.75cm] (rx) at (4.95,-0.85) {\textbf{Receiver}};
  \node[mod, text width=6.05cm] (red) at (3.3,-1.55) {\textbf{Reductions}};
  \node[mod, text width=6.05cm] (pc) at (3.3,-2.25) {\textbf{Protocol compiler}};

  \node[fill=figAccent, text=white, rounded corners=\figradius, minimum width=6.8cm,
    minimum height=0.6cm, font=\sffamily\figmain\bfseries] (seam) at (3.3,-3.2)
    {\faPlug\enspace protocol declaration};

  \fill[black!5, rounded corners=\figradius] (0,-3.65) rectangle (6.6,-5.05);
  \node[tag, anchor=south west] at (0.15,-4.93) {protocol-agnostic: proven once independent of protocol details};
  \node[mod, text width=6.05cm] (meat) at (3.3,-4.25)
    {\textbf{MEAT core}\enspace{\figsmall\color{figMuted}key length for every admissible declaration}};

  \draw[flow] (tx.south) -- (tx.south |- red.north);
  \draw[flow] (rx.south) -- (rx.south |- red.north);
  \draw[flow] (red) -- (pc);
  \draw[flow] (pc) -- (seam);
  \draw[flow] (seam) -- (meat);

  \node[draw=figAccent, fig line, fill=white, rounded corners=\figradius, anchor=west,
    text width=5.05cm, align=left, inner xsep=5pt, inner ysep=4pt] (fmt) at (7.3,-2.05)
    {{\color{figAccent}\faPlug\enspace\bfseries the format}\par\smallskip
     \renewcommand{\arraystretch}{1.18}%
     \begin{tabular}{@{}>{\color{figAccent}}l@{\enspace}l@{}}
       $A,\ \tau_A$ & Alice's system, its state if trusted\\
       $Q$ & measured system, in sectors\\
       $M_x,\ F_v$ & measurements (POVMs)\\
       $\Pi$ & who reads which outcome\\
       $a_A,\ a_B$ & public announcements\\
       $\phi$ & what the acceptance test checks\\
       $r,\ h$ & raw key and who holds it\\
       $\mathcal{C}$ & constraints on the state
     \end{tabular}\par\smallskip
     {\figsmall\color{figMuted}plus conditions checked before every run}};
  \draw[figAccent, fig line] (seam.east) -- ++(0.25,0) |- (fmt.west);
\end{tikzpicture}
  \caption{The protocol declaration, the interface CERTIQS-KEY's architecture
  forced. The partially protocol- and device-specific modules turn a protocol and its devices into
  one declaration format (right side). The MEAT core module turns any
  declaration that meets the format's conditions into a key length, so its
  proof, done once, covers every protocol written in the format.}
  \label{fig:protocol-declaration}
\end{figure}

\begin{phase}{today}{A protocol format by necessity}
The modular architecture of CERTIQS-KEY combined with treating protocol structure and device specifications as inputs forced a protocol format: the protocol declaration, processed by protocol-specific modules, and then handed to the protocol-agnostic MEAT core (\cref{sec:software}, \cref{fig:protocol-declaration}).
Its structure is that of the generic QKD protocol of \textcite[Sec.~4.1]{tupkary2026decoy}. CERTIQS-KEY's round model and its fixed-length post-processing are taken from that protocol. The protocol declaration itself is a machine-readable format with some checkable conditions (e.g. format and logic checks on declared states, measurement operators and classical maps). The declaration admits both prepare-and-measure and entanglement-based protocols. Its rounds and its post-processing correspond to the quantum communication and key distillation stages of ITU-T X.1711 (\cref{fig:protocol-model}).
\end{phase}

\begin{phase}{future}{Shared formats: protocols, interfaces and reports}
Below we share some ideas for standardisation directions we believe are promising following the development of CERTIQS-KEY.

\emph{A generic protocol format.} Between a framework too general for a proof and a proof bound to one protocol, a standard could fix a protocol format for a class of protocols: as general as possible, and as specific as needed to serve as the input of numerical key rate engines. A protocol written in the format would then be covered by an engine's proof, under that engine's assumptions, and a new variant would only need a new declaration rather than a new proof. In the certification concept of \cref{fig:certification-concept}, such a standard defines the protocol declaration box: it is one of the pieces humans would still review, and every protocol written in it reaches the formally verified core through it. CERTIQS-KEY makes one attempt at such a protocol format. CERTIQS-KEY includes protocol instances for ideal and optical BB84, decoy-state BB84 and the entanglement-based BBM92, all compatible with its protocol declaration format (\cref{sec:software}). Based on this we believe the format is promising for discrete-variable entanglement-based and prepare-and-measure protocols more broadly. How far such a format extends, for instance to measurement-assisted or continuous-variable protocols, and how much could and should be specified in standards, remains an open question.

\emph{Shared interfaces to counter framework fragmentation.} Beyond the question of the \emph{viability} of a generic protocol format and of generic module interfaces more broadly (declared inputs, outputs with stated guarantees, and assumptions, as for the receiver module in \cref{sec:software}), we believe the \emph{need} for community discussion on these interfaces grows as AI agents lower the cost and time of writing a key rate engine. Going forward, the scarce resource may not be the availability of key rate engines but the human review they require (\cref{sec:expertise}). Agreed interfaces would let that review be shared, all the more if they are stated formally in a proof assistant such as Lean as well as in natural language: a formally stated interface lets one engine's verified result be used by another without being reviewed again (\cref{sec:trust}). In an optimistic vision of the future, rather than an AI-driven upsurge of incompatible frameworks and duplicate implementations, this would make independent engines comparable and allow composing different specialised modules -- from QKD key rate solvers to proprietary digital twins of QKD systems developed by vendors to simulate realistic statistics.
We would welcome discussion with the developers of existing frameworks on the potential form (and viability) of such interfaces.

\emph{A common language between proofs and tests.} The gap described in \cref{sec:certification} is also one of language. A security proof states assumptions and parameters, a test laboratory measures devices and reports pass or fail, and a quantitative connection between the two is largely missing. Today's evaluation documents do not require this connection \parencite[Sec.~9.1]{etsi2024qkd016}, although ETSI GS QKD 005 envisaged it early on \parencite[\nopp Cl.~4.3]{etsi2010qkd005}. A reporting standard could fix what must accompany a key rate: the security claim with its $\varepsilon$, the assumptions, the modelling choices, and the parameters. It could also standardise requirements on how assumptions are tested and how parameters are measured. With a qualified key rate engine (\cref{sec:certification}), measured values could then be turned directly into a key length, without new proof work for each new device or protocol logic the engine can model. CERTIQS-KEY's key rate report provides a concrete attempt in this direction. It lists for every run the security claim, the assumptions the key rate rests on, the device model and the values used (\cref{sec:use}), but it does not link assumptions or values to practical tests. The current key rate report likely leaves much to be desired, but we hope it can serve as a starting point for a concrete discussion between security proof experts and test laboratories on what such a report should contain.

\end{phase}

\subsection{Limitations}\label{sec:limitations}

CERTIQS-KEY and the results in this whitepaper are preliminary (see status box after the abstract). Significant
human review of the contracts and code is still outstanding, the contracts are
not yet written for human readers, and no proof has (yet) undergone formal verification
(\cref{sec:trust}). On the device side, parameters such as detection
efficiencies and dark-count probabilities are taken as exact values rather than ranges. This is listed as an explicit assumption in every key rate report and a limitation we plan
to address. The same device model applies in every round, so correlations
between rounds, such as detector dead time or afterpulsing, are not covered,
and the receiver module is currently limited to passive linear optics with threshold detectors.
On the protocol side, CERTIQS-KEY computes fixed-length key rates for
discrete-variable entanglement-based and prepare-and-measure protocols.
Variable-length key rates and measurement-device-independent, twin-field and continuous-variable protocols
have so far not been investigated.

\subsection{Acknowledgement of prior work}\label{sec:prior-work}
As mentioned in \cref{sec:expertise}, the AI agents which built CERTIQS-KEY explicitly referenced (and were requested to add to a local source registry) many existing works of the QKD security community. We would therefore like to credit the most heavily referenced works explicitly here. At the same time, we must acknowledge that there will be other, possibly equally critical, intellectual foundations that went into CERTIQS-KEY (through the LLMs' training data or otherwise) which we are simply not aware of at time of writing. Among the authors themselves there is no consensus on how to responsibly handle this issue.

The security argument of CERTIQS-KEY rests on the
marginal-constrained entropy accumulation theorem of
\textcite{arqand2025meat}, first applied to the security of decoy-state BB84 by \textcite{kamin2025renyi}, and on the composable security definitions of
\textcite{portmann2022security}, with the security criterion and its standard
assumptions in the form surveyed by \textcite{tupkary2025survey}. Its Rényi
entropies, and the data-processing inequality and chain rule it applies to
them, are those of \textcite{tomamichel2016finite}. The protocol structure, from the
post-processing steps to source replacement and decoy-state tagging, and the application of MEAT to it follow
the decoy-state BB84 proof of \textcite{tupkary2026decoy}. Privacy amplification is analysed with the Rényi leftover-hashing lemma of \textcite[Thm.~9]{dupuis2023privacy}. The receiver
module's description of passive optics builds on \textcite{kamin2024improved},
and the reductions on the flag-state squasher of \textcite{zhang2021security},
its weight-preserving variant by \textcite{nahar2024postselection}, and the
noise channel of \textcite{nahar2025imperfect}. The
numerical approach, a near-optimal attack turned into a reliable lower bound,
is that of \textcite{winick2018reliable}, following ideas established by \textcite{frank1956algorithm}, as extended to Rényi entropies by \textcite[Sec.~V, Thm.~8]{kamin2025renyi}. Beyond individual results, CERTIQS-KEY in many ways builds on the
structure and approach of OpenQKDSecurity \parencite{burniston2024openqkd}. The published rates of
\textcite{navarro2025conic} served as cross-checks at a shared parameter
point.

CERTIQS-KEY also relies on open-source software. QICS
\parencite{he2025qicsquantuminformationconic} is used as a semidefinite program solver and its quantum key distribution cone is used in one stage of CERTIQS-KEY's convex solver. Local optimisers of SciPy \parencite{virtanen2020scipy} also drive two of the implemented solver paths.
The ball arithmetic of Arb, through python-flint
\parencite{johansson2017arb,pythonflint}, implements the interval recomputation. NumPy
\parencite{harris2020numpy} implements the floating-point linear algebra.

\section*{AI assistance}
AI agents built on, among others, Claude Opus 5, Claude Opus 5.5 and Claude Fable (Anthropic), and on
GPT-5.6 Sol, GPT-6 Astra and GPT-6.1 Sol (OpenAI) drafted, reviewed and
implemented the contracts, code and tests of CERTIQS-KEY in the workflow of
\cref{sec:workflow}, and assisted in drafting this whitepaper. The authors have
fully reviewed and take responsibility for the content of this whitepaper. (The review status of CERTIQS-KEY itself is described in \cref{sec:trust}.)

\section*{Acknowledgements}
We thank Natalie Jung (TÜVIT) and Tobias Hemmert (BSI) for valuable discussions on certification-related aspects. Further, we thank the organisers and participants of the \href{https://uwaterloo.ca/institute-for-quantum-computing/events/workshops/qkd-security-proof-workshop}{2026 QKD Security Proof Workshop} for stimulating discussions on QKD key rate numerics, formal verification, and AI-driven security proofs, especially Norbert Lütkenhaus and John Burniston (both Waterloo) for their inputs on QKD key rate frameworks and interface requirements. These discussions shaped our perspective and outlook on this work. We thank Hao Qin (NUS) for helpful discussions and feedback, especially on standardisation-related aspects and practical perspectives. We thank Devashish Tupkary (Montréal), John Burniston and Tobias Hemmert for feedback on this draft.
As part of the Quantum Security and Resilience for Emerging Technologies
(QUASAR-CREATE) project, this research is supported by the National Research
Foundation, Prime Minister's Office, Singapore under its Campus for Research
Excellence and Technological Enterprise (CREATE) programme. This project is supported by the National Research Foundation, Singapore under the NRF Postdoctoral award. E.~Y.-Z.~T.~acknowledges support for this project by the Ministry of Education, Singapore, under the Academic Research Fund Tier 1 (FY2026).

{\sloppy\printbibliography}

\end{document}